\documentclass[a4paper,11pt]{article}
\usepackage{jheppub}
\usepackage{bvrshorthand}
\usepackage{tikz}
\usepackage{bbm}
\usepackage{siunitx}
\usepackage{adjustbox}
\usepackage{bbold}
\usepackage{marvosym}
\usepackage{multirow}
\usetikzlibrary{shapes.misc}
\usetikzlibrary{decorations.markings,arrows.meta}
\usetikzlibrary{decorations.pathmorphing, patterns,shapes}
\usetikzlibrary{calc,shapes.geometric}
\usepackage[most]{tcolorbox}
\definecolor{lightgray}{gray}{0.9}
\usepackage{graphicx}
\usepackage{subcaption}
\usepackage{amsmath,amssymb}
\usepackage{arydshln}

\tikzset{cross/.style={cross out, draw=black, minimum size=2*(#1-\pgflinewidth), inner sep=0pt, outer sep=0pt},
	cross/.default={1pt}}

\begin{document}
	
	\title{Searching for non-rational Virasoro CFTs\\ with the modular bootstrap}

	\author{Maddalena Ferragatta,}
	\author{Francesco Russo}
	\author{and Balt C. van Rees}

\affiliation{CPHT, CNRS, École Polytechnique, Institut Polytechnique de Paris, 91120 Palaiseau, France}

\emailAdd{maddalena.ferragatta@polytechnique.edu}
\emailAdd{francesco.russo@polytechnique.edu}
\emailAdd{balt.van-rees@polytechnique.edu}

	\abstract{
		We use the numerical modular bootstrap to study \emph{non-rational Virasoro} conformal field theories (CFTs), which are compact, unitary two-dimensional CFTs with $c>1$ and no conserved currents beyond the Virasoro identity module.
		A key obstacle in this program is the presence of \emph{vacuumless solutions}, modular-invariant functions without a vacuum that enter the numerics.
		No functional with a finite number of derivatives can exclude them whenever they satisfy the gap assumptions.
		We overcome this obstacle in two ways, by imposing a scalar gap independently of the twist gap on spinning operators and by minimizing the partition function.
		Separating the scalar gap carves out a clean region free of vacuumless solutions.
		Part of its boundary is already well converged and points to a possible smooth deformation of known solutions with conserved currents.
		Minimizing the partition function automatically removes vacuumless solutions and drives the numerics straight to this boundary.
		We extend our analysis to theories with $\mathbb{Z}_2$ and Fibonacci symmetries.
	}

	\maketitle

\section{Introduction}
Two-dimensional conformal field theories (CFTs) have been studied intensively for over forty years \cite{Belavin:1984vu}, and many compact, unitary examples are now well understood \cite{Ginsparg:1988ui,DiFrancesco:1997nk}. A natural way to organize these theories is according to whether they are \emph{rational} with respect to a given chiral algebra, meaning that their spectrum is built from finitely many primaries of that algebra \cite{Moore:1988qv,Vafa:1988ag,Verlinde:1988sn}. For example, minimal models are rational with respect to the Virasoro algebra, while Wess--Zumino--Witten (WZW) models are rational with respect to a larger current algebra. Non-rational CFTs are also well known, such as the compact boson at a generic radius or supersymmetric sigma models on Calabi--Yau manifolds \cite{DiFrancesco:1997nk,Polchinski:1998rr}, yet all these examples still have conserved currents beyond the stress tensor. Much less is known about compact, unitary theories with $c>1$ and no conserved currents outside the Virasoro identity module. Such theories necessarily have infinitely many Virasoro primaries, and we call them \emph{non-rational Virasoro CFTs}. Although they are often expected to be generic among two-dimensional CFTs, and candidates have been proposed using perturbation theory \cite{Dotsenko:1995dy,Dotsenko:1998gyp,Dotsenko:2001zb,Antunes:2022vtb,Antunes:2024mfb,Antunes:2025tax} and numerical simulations \cite{Antunes:2025huk}, no non-perturbative example has been constructed so far. At large central charge, holography provides strong indirect evidence for their
existence, since generic non-supersymmetric AdS$_3$ vacua of quantum gravity are
expected to be dual to non-rational Virasoro CFTs \cite{Brown:1986nw,Witten:2007kt,DiUbaldo:2023hkc,Benjamin:2019stq}, and the modular
bootstrap has been used to constrain the spectrum of such theories \cite{Afkhami-Jeddi:2019zci,Hartman:2019pcd}. At small central charge, instead, no such argument is available, and whether
non-rational Virasoro CFTs exist close to $c=1$ remains an open question. In this
paper we develop new numerical modular bootstrap tools to carve out the space
where they can live in this regime.

Even without an explicit non-perturbative construction, consistency conditions alone can strongly constrain what the spectrum of a non-rational Virasoro CFT could look like. A basic requirement on any two-dimensional CFT is that its torus partition function must be invariant under the modular group \cite{Cardy:1986ie}, a condition that, together with unitarity, led to the classification of the minimal models at $c<1$ \cite{Cappelli:1987xt,DiFrancesco:1997nk}. In higher dimensions, the numerical conformal bootstrap has turned crossing symmetry and unitarity into a powerful way to rule out inconsistent spectra through numerical optimization \cite{Rattazzi:2008pe,Poland:2018epd, Rychkov:2023wsd}. In two dimensions, the same logic can be applied directly to modular invariance, which plays the role of crossing symmetry for the torus partition function \cite{Hellerman:2009bu,Collier:2016cls,Afkhami-Jeddi:2019zci,Hartman:2019pcd,Benjamin:2026lbj,Fitzpatrick:2023lvh,hexagon:2611.00174v1}. This numerical modular bootstrap, pioneered in \cite{Hellerman:2009bu}, has been used to search for non-rational Virasoro CFTs by imposing a positive gap in the twist of all non-identity primaries, which excludes conserved currents \cite{Collier:2016cls,Benjamin:2019stq,Benjamin:2020swg,Chiang:2023qgo,Benjamin:2026qyi}. However, because the standard numerical set-up only enforces modular invariance, integer spins, and non-negative degeneracies, it also admits modular invariant functions without a vacuum that do not correspond to non-rational Virasoro CFTs \cite{Benjamin:2019stq}. Such \emph{vacuumless solutions}, including Liouville theory and shifted partition functions of theories with currents, end up saturating the uniform twist-gap bounds. In this paper we give a rigorous characterization of how vacuumless solutions obstruct the numerics and introduce two effective strategies that successfully overcome them.

To constrain the space of theories further, another powerful ingredient is global symmetry, which organizes the spectrum into representations and has been essential in the higher-dimensional bootstrap for isolating theories such as the Ising and $O(N)$ models \cite{Kos:2016ysd,Poland:2018epd,Rychkov:2023wsd}. In two dimensions, finite global symmetries are described by topological defect lines, which may be either invertible or non-invertible \cite{Chang:2018iay}. Inserting these lines along the cycles of the torus splits the untwisted and twisted Hilbert spaces into symmetry sectors with fixed spin selection rules, turning modular invariance into a system of equations relating their partition functions. This refined set-up was implemented in the numerical modular bootstrap for invertible symmetries in \cite{Lin:2019kpn,Lin:2021udi}, and later applied to non-invertible symmetries, such as the Fibonacci category, in \cite{Lin:2023uvm,Albert:2025umy}. Non-invertible symmetries are especially relevant for our search, since promising candidates for non-rational Virasoro CFTs are expected to have them. A notable example is the putative fixed point at $c\approx 1.77$ found in a recent numerical study of two coupled golden anyon chains, which preserves $(\mathrm{Fib}\boxtimes\mathrm{Fib})\rtimes S_2$ symmetry \cite{Antunes:2025huk,Ferragatta:2026ejs}. In this work, as a first step toward analyzing
more complicated fusion categories \cite{toappear}, we take $\mathbb{Z}_2$ and the Fibonacci category as the simplest
invertible and non-invertible examples and study how imposing these symmetries affects
both the bounds and the role of vacuumless solutions.

\paragraph{Summary.} In section \ref{sec:Numerical modular bootstrap} we study the numerical modular bootstrap without symmetry. In subsection \ref{subsec:Numerical_implementation} we first revisit the upper bound of \cite{Collier:2016cls} on the twist gap $\tau_{\rm gap}$, the lowest twist among all non-identity Virasoro primaries, at higher derivative order and with a finer scan in $c$, which reveals a kink near $c\approx 1.1$. Extrapolating the bound to an infinite number of derivatives suggests that this kink is a finite-derivative artifact and that the curve approaches the line $\tau_{\rm gap}=\frac{c-1}{12}$ for all $c>1$. We then systematically analyze the vacuumless solutions of \cite{Benjamin:2019stq} in subsection \ref{subsec:fake}, proving that their twist gap can never exceed $\frac{c-1}{12}$, a value saturated by both the compact boson and Liouville theory. We discuss a general way to construct vacuumless solutions by interpreting partition functions of unitary CFTs with central charge $c_0$ at a central charge $c > c_0$. Next, in subsection \ref{subsec:numerics}, we prove that no finite-derivative functional can exclude a vacuumless solution that satisfies the gap assumptions and has sufficiently many scalars, so the uniform twist-gap bound can never drop below $\frac{c-1}{12}$. To avoid vacuumless solutions we introduce two strategies in subsection \ref{subsec:3dplots}, namely imposing a scalar gap $\Delta_{\rm gap}$ independently of the twist gap $\tau_{\rm gap}$ of the spinning operators, and minimizing the partition function. For $c<13$, no vacuumless solution is allowed once $\Delta_{\rm gap}>\frac{c-1}{12}$. In this region, we find that the maximal scalar gap equals $\frac{c+2}{6}$ at $\tau_{\rm gap}=0$, where it is saturated by the two-character Mathur--Mukhi--Sen (MMS) \cite{Mathur:1988gt} family. Remarkably, around this point our bounds indicate that there may exist a smooth deformation of the MMS family with a non-zero twist gap. Moreover, minimizing the partition function tends to avoid vacuumless solutions and appears to produce these MMS deformed spectra directly.

In section \ref{sec:symmetries} we extend our analysis to theories with $\mathbb{Z}_2$ and Fibonacci symmetries. After setting up the modular equations for the symmetry sectors in subsection \ref{subsec:modeq}, in subsection \ref{subsec:numerics-sym} we compare the full system with the reduced system obtained by grouping sectors as in \cite{Lin:2019kpn,Lin:2021udi}. Although the two systems are equivalent in the infinite-derivative limit, we show that the full system gives strictly stronger bounds at finite derivative order. In subsection \ref{subsec:fake-sym} we explain that vacuumless solutions can also be built for the symmetry-refined modular equations, and we show that they still cannot be excluded by any finite-derivative functional. Finally, in subsection \ref{subsec:scalargap-sym}, we vary the scalar gaps in various (charged, twisted) sectors and show how this again allows us to explore regions where no vacuumless solutions exist. For $\mathbb{Z}_2$, depending on the choice of sectors, the maximal scalar gap is set either by the MMS family or, for $c\ge\frac{1+\sqrt{17}}{4}$, by a continuation of free Majorana fermions to a non-integer number of species. For the Fibonacci category, when the scalar gap is imposed only on the vacuum sector, the maximal scalar gap at $\tau_{\rm gap}=0$ lies above the MMS value and, for $c\ge 8/5$, is almost saturated by a four-character family containing the $SU(2)_3$ WZW model. With these symmetries as well, our bounds extend smoothly from $\tau_{\rm gap}=0$ to positive twist gap, suggesting that these $\tau_{\rm gap}=0$ solutions may likewise admit smooth deformations. We conclude with an outlook in section \ref{sec:conclusions} and collect several technical details in appendices \ref{app:numerics}, \ref{app:Extrapol} and \ref{app:no-functional}.

\section{Modular bootstrap}\label{sec:Numerical modular bootstrap}
In this section we introduce the modular bootstrap of \cite{Hellerman:2009bu,Collier:2016cls} and its numerical implementation with no symmetry refinement. After the main definitions in subsection \ref{subsec:Definition}, we describe the method in subsection \ref{subsec:Numerical_implementation} and revisit the bound on a uniform twist gap obtained in \cite{Collier:2016cls}. In subsection \ref{subsec:fake} we describe some undesired families of solutions, including examples discussed in \cite{Benjamin:2019stq}. We call these \emph{vacuumless solutions}. In subsection~\ref{subsec:numerics} we show why finite-derivative functionals cannot exclude them under the assumptions stated there. Finally, in subsection \ref{subsec:3dplots} we discuss strategies to avoid them.

\subsection{Definitions}\label{subsec:Definition}
A  \emph{non-rational Virasoro CFT} is a  unitary two-dimensional CFT with central charge $c > 1$, a discrete spectrum, a unique vacuum and no conserved currents outside those of the Virasoro identity module. Its torus partition function is
\begin{equation*}
	Z(\tau,\bar\tau) = \mathrm{Tr}_{\mathcal{H}}\, e^{2\pi i\tau\left(L_0-\frac{c}{24}\right)}\, e^{-2\pi i\bar\tau\left(\bar L_0-\frac{c}{24}\right)}\,,
\end{equation*}
where $\mathcal{H}$ is the Hilbert space on the circle and $\tau$ is the modulus of the torus. It decomposes into Virasoro characters as
\begin{equation}\label{eq:Z-characters}
\begin{gathered}
	Z(\tau, \bar{\tau}) = \chi_{0}(\tau) \bar{\chi}_{0}(\bar{\tau}) + \sum_{h,\bar h> 0} n_{h,\bar h}\, \chi_{h}(\tau) \bar{\chi}_{\bar{h}}(\bar{\tau})\,,\\
	\chi_{h>0}(\tau) = \frac{e^{2\pi i\tau\left(h-\frac{c-1}{24}\right)}}{\eta(\tau)}\,,\qquad \chi_{0}(\tau) = \frac{e^{-2\pi i\tau\frac{c-1}{24}}\left(1-e^{2\pi i\tau}\right)}{\eta(\tau)}\,,
\end{gathered}
\end{equation}
where $n_{h,\bar h} \in \mathbb{N}$ counts the Virasoro primaries of weights $(h,\bar h)$, and the characters are those for $c>1$. The prefactor $|\tau|^{\frac12}|\eta(\tau)|^2$, with $\eta(\tau)$ the Dedekind eta function, is invariant under the $S$-transformation $(\tau,\bar \tau)\to(-1/\tau,-1/\bar \tau)$. It is therefore convenient to work with
\begin{equation}\label{eq:Ztilde}
	\tilde Z(\tau,\bar\tau)\colonequals|\tau|^{\frac12}|\eta(\tau)|^2\,Z(\tau,\bar\tau)\,,
\end{equation}
which is invariant under $S$ if and only if $Z$ is. Each primary contributes to $\tilde Z$ through $|\tau|^{\frac12}|\eta(\tau)|^2\chi_h\bar\chi_{\bar h}$, and we define the crossing (anti)symmetric combination
\begin{equation}\label{eq:F-def}
	\mathcal{F}^{\pm}_{h, \bar{h}}(\tau, \bar{\tau}) \colonequals |\tau|^{\frac12}|\eta(\tau)|^2\, \chi_h(\tau) \bar{\chi}_{\bar{h}}(\bar{\tau}) \pm \left(\tau \to -\tfrac{1}{\tau}, \bar\tau \to -\tfrac{1}{\bar\tau}\right) \,.
\end{equation}
Here and in the following, $\tau$ and $\bar\tau$ are treated as independent variables and the modulus signs are only a shorthand: $|\eta(\tau)|^2$ stands for $\eta(\tau)\bar\eta(\bar\tau)$ and $|\tau|^{2}$ for $\tau\bar\tau$, where $\bar\eta(\bar\tau)$, like $\bar\chi_{\bar h}(\bar\tau)$, is the complex conjugate function written as a function of $\bar\tau$. These expressions are actual moduli only when $\bar\tau$ is the complex conjugate of $\tau$.

Invariance of $\tilde Z$ under $S$, and hence of $Z$, is then equivalent to the modular crossing equation
\begin{equation}\label{eq:modular crossing}
	\mathcal{F}^{-}_{0, 0}(\tau, \bar{\tau}) + \sum_{h,\bar h> 0} n_{h, \bar{h}}\, \mathcal{F}^{-}_{h, \bar{h}}(\tau, \bar{\tau}) = 0 \,.
\end{equation}
It is convenient to parametrize $\tau = i e^{z}$ and $\bar\tau=-ie^{\bar z}$, so that $S$ acts as $(z, \zb)\to (-z, - \zb)$ and $\mathcal{F}^{\pm}_{h,\bar h}$ are respectively even and odd under $(z,\bar z)\to(-z,-\bar z)$.
Invariance of the partition function under the $T$-transformation $\tau\to\tau+1$ requires in addition that $h-\bar h\in\mathbb{Z}$ for all states in the spectrum. In what follows we label primaries by their scaling dimension $\Delta = h + \bar h$ and spin $\ell = h - \bar h$, so that $\mathcal{F}^{\pm}_{\Delta,\ell}\colonequals \mathcal{F}^{\pm}_{h,\bar h}$. The twist of the primary is defined as $\Delta-|\ell|$. We do not need to assume that the spectrum is parity invariant, $n_{h,\bar h}=n_{\bar h,h}$, since for all the gap assumptions we consider, imposing parity and not imposing it yield the same numerical bounds, as we explain in appendix \ref{app:spin-sym}.

\subsection{Numerical implementation}\label{subsec:Numerical_implementation}
Equation \eqref{eq:modular crossing} is turned into constraints on the spectrum with the standard numerical bootstrap approach \cite{Rattazzi:2008pe,Hellerman:2009bu,Collier:2016cls}. Since the degeneracies $n_{h,\bar h}$  are non-negative, a putative spectrum $\mathcal{S}$ is ruled out if there exists a linear functional $\alpha$ such that
\begin{equation}\label{eq:functional}
\begin{aligned}
	&\alpha[\mathcal{F}^{-}_{0,0}]>0 \,, \qquad \text{and} \\
	&\alpha[\mathcal{F}^{-}_{\Delta,\ell}]\geq 0 \,, \qquad \forall (\Delta,\ell)\in\mathcal{S} \,.
\end{aligned}
\end{equation}
We take $\alpha$ to be a linear combination of derivatives evaluated at the self-dual point $z=\bar z=0$,
\begin{equation}\label{eq:functional-derivatives}
	\alpha[\mathcal{F}] = \sum_{m+n\leq\Lambda} a_{mn}\, \partial_z^m\partial_{\bar z}^n \mathcal{F}\big|_{z=\bar z=0}\,,
\end{equation}
where $\Lambda$ is the maximal number of derivatives. We then search for coefficients $a_{mn}$ satisfying \eqref{eq:functional} with the semidefinite program solver SDPB \cite{Simmons-Duffin:2015qma}. In this work we consider several finite values of $\Lambda$, typically between $23$ and $71$. Varying $\mathcal{S}$, the boundary between the spectra excluded by \eqref{eq:functional} and those that are not gives a bound obeyed by any CFT satisfying the assumptions of subsection \ref{subsec:Definition}. Increasing $\Lambda$ enlarges the space of functionals we search over, so it can only strengthen such bounds. Since $\mathcal{F}^{\pm}_{\Delta,\ell}$ are respectively even and odd under the $S$ transformation, only derivatives of definite parity of $m+n$ act non-trivially on them. We refer the reader to \cite{Collier:2016cls} for a detailed account of the numerical implementation, and to appendix \ref{app:numerics} for the technical details of our numerical set-up.

\medskip

To exclude conserved currents outside the Virasoro identity module, we impose a positive twist gap $\tau_{\text{gap}}$ on all Virasoro primaries apart from the identity\footnote{The twist is labeled by $\tau$ for historical reasons and it should not be confused with the modular parameter.}, which is precisely the assumption made in \cite{Collier:2016cls}.
As a first step, we impose a uniform twist gap for all spins. This means asking
\begin{equation}\label{eq:uniform-gap}
    \alpha[ \mathcal{F}^{-}_{\Delta, \ell} ]  \geq 0 \,, \qquad \forall \Delta \geq \tau_{\text{gap}}+|\ell| \,, \, \ell\in \, \mathbb{Z} \,.
\end{equation}
Because \eqref{eq:uniform-gap} is invariant under $\ell\to-\ell$, in the numerics we can impose parity and restrict to $\ell\ge 0$ without changing the bound (see appendix \ref{app:spin-sym}).
In figure \ref{fig:Generic_tGapvsC} we show the resulting upper bound on $\tau_{\text{gap}}$ as a function of the central charge, for $\Lambda$ ranging from $23$ to $55$.
This bound was first obtained in \cite{Collier:2016cls} and we reproduce it in the left plot of figure \ref{fig:Generic_tGapvsC} for $1\le c\le 40$.
Revisiting it with a larger number of derivatives and a finer scan in $c$ reveals a kink at $c \approx 1.1$, visible in the right plot. 
\begin{figure}[h]
	\centering
			\includegraphics[width=0.47\textwidth]{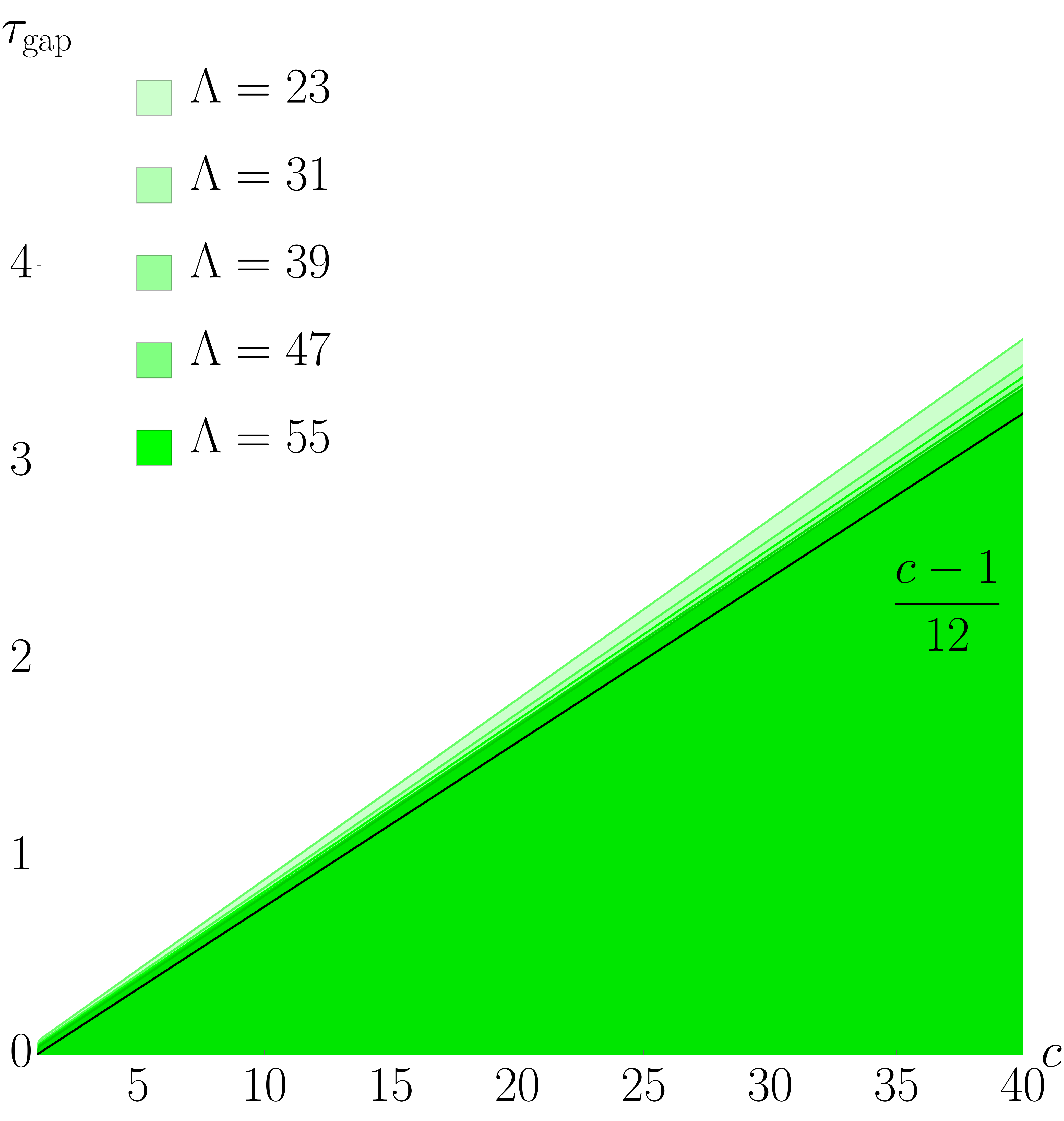}
			\hfill
	\includegraphics[width=0.47\textwidth]{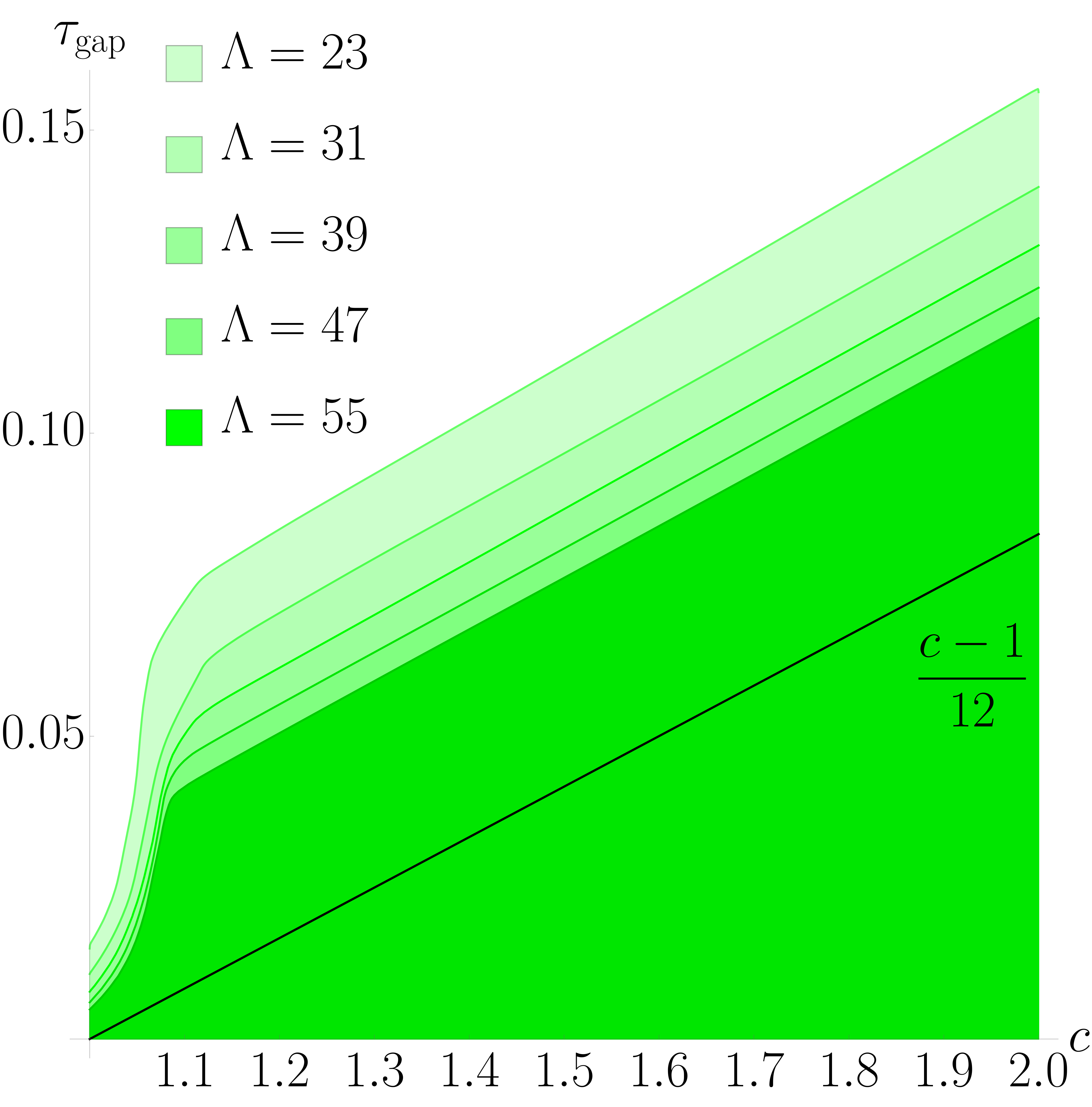}
	\caption{Upper bound on the twist gap $\tau_{\text{gap}}$ as a function of the central charge $c$ under the uniform-gap assumption \eqref{eq:uniform-gap}. Different shades of green correspond to different numbers of derivatives $\Lambda$ in the functional $\alpha$. The allowed region lies below each curve. The black line is $\tau_{\text{gap}}=\frac{c-1}{12}$, which is the expected limit of the bound as $\Lambda\to\infty$. The left plot shows the bound for $1\le c\le 40$, and the right plot is a zoom of it for $1 \le c \le 2$, where the kink at $c\approx1.1$ is visible.}
	\label{fig:Generic_tGapvsC}
\end{figure}
Below the kink the bound rises steeply with $c$, while above it the bound grows approximately linearly, and the kink sharpens as $\Lambda$ increases.
The bound is far from converged, since it still decreases appreciably as $\Lambda$ increases. The black line is the analytic bound of the lightcone modular bootstrap, which states that the twist gap of every unitary CFT with $c>1$ obeys $\tau_{\rm gap}\le\frac{c-1}{12}$ \cite{Collier:2016cls,Pal:2022vqc,Pal:2025yvz}. At every $c$ our curves lie above it, so the region between the line and the curves contains no actual theory.

\begin{figure}[h]
	\centering
	\begin{subfigure}[t]{0.48\textwidth}
		\centering
		\includegraphics[width=\textwidth]{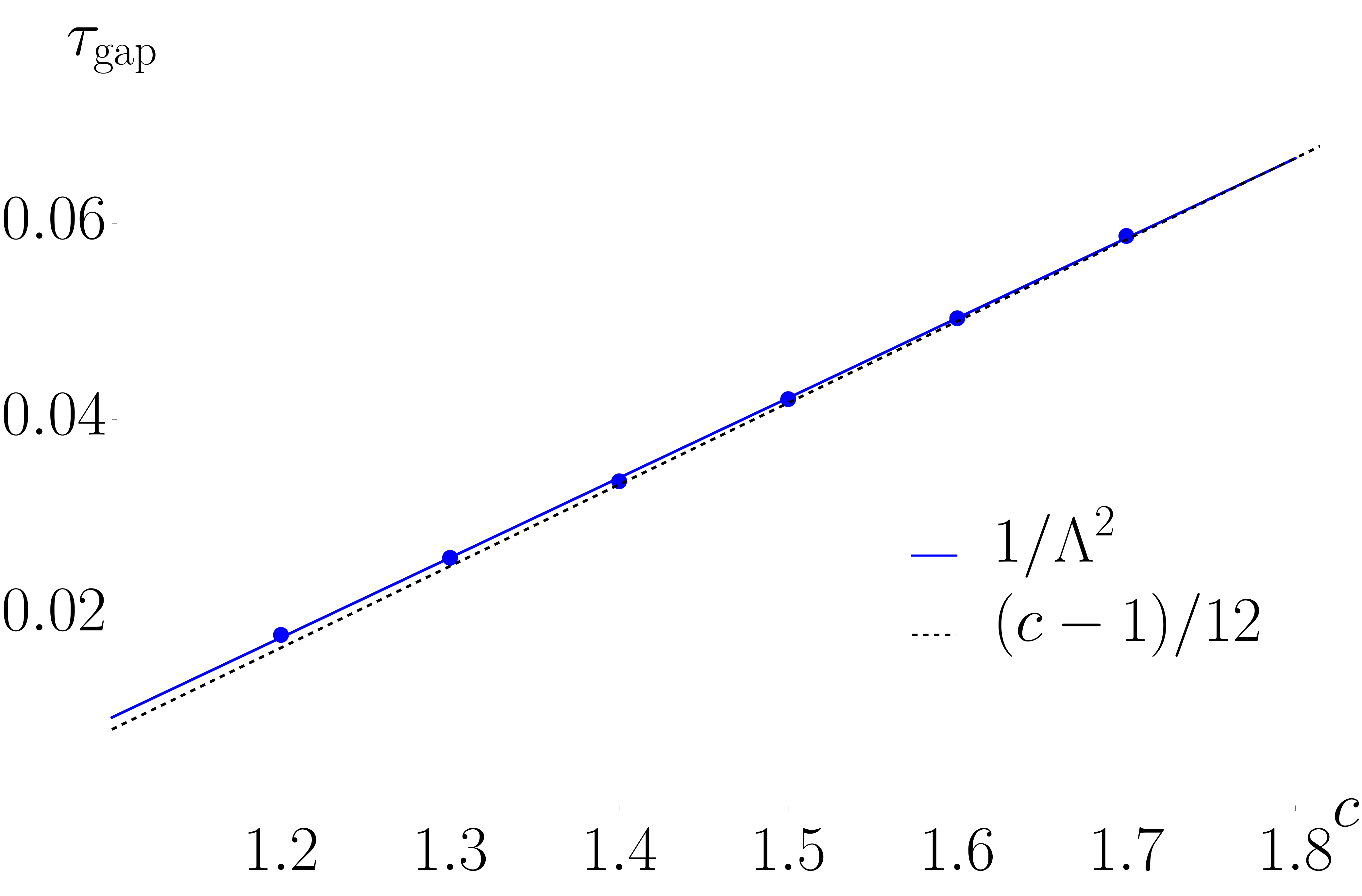}
		\caption{Above the kink, $1.2\le c\le1.7$.}
		\label{fig:ExtrapolationHighc}
	\end{subfigure}
	\hfill
	\begin{subfigure}[t]{0.48\textwidth}
		\centering
		\includegraphics[width=\textwidth]{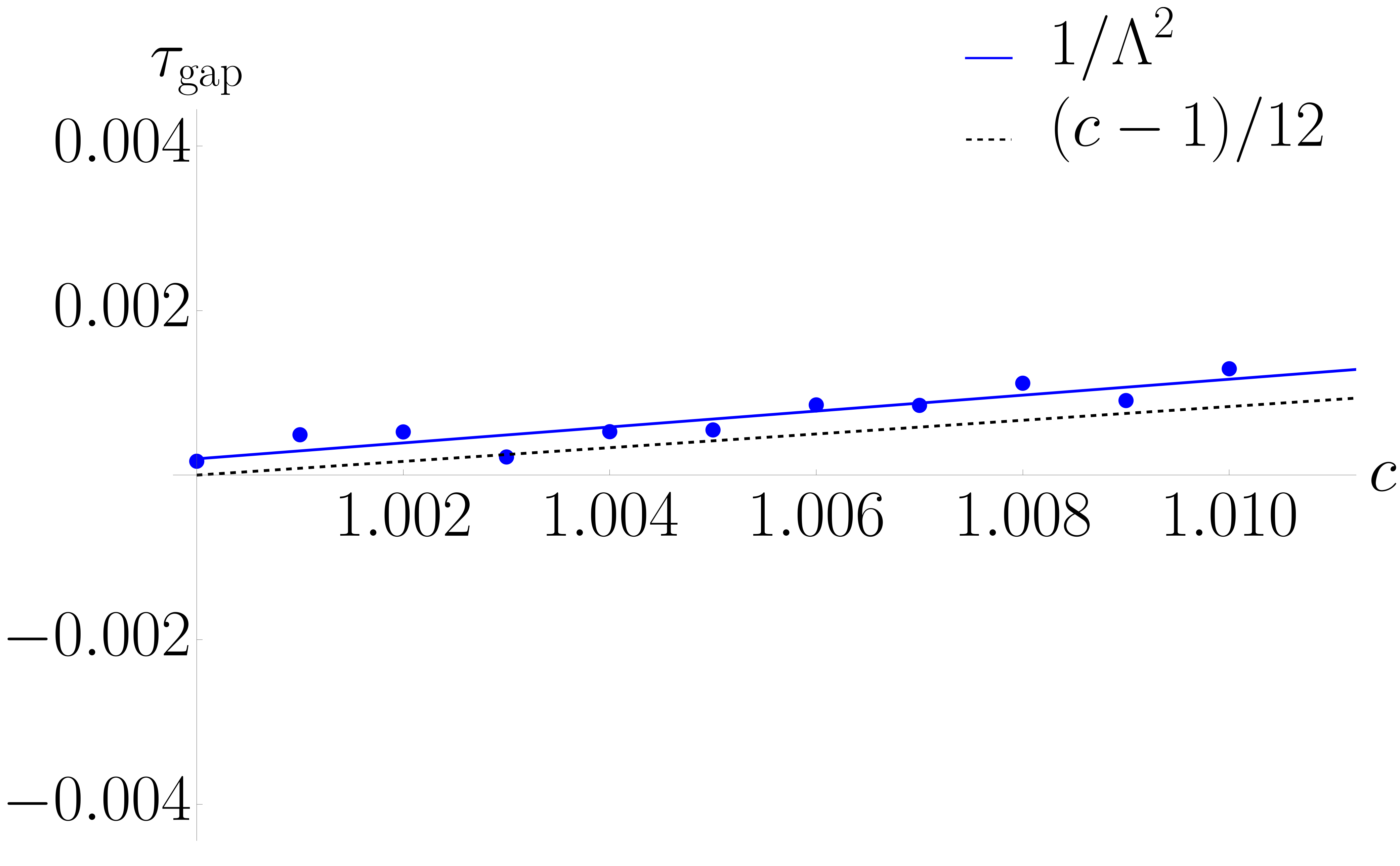}
		\caption{Below the kink, $1\le c\le1.01$.}
		\label{fig:ExtrapolationLowc}
	\end{subfigure}
	\caption{Extrapolation to $\Lambda\to\infty$ of the uniform-gap bound of figure \ref{fig:Generic_tGapvsC}, on the two sides of the kink. Each dot is the bound at fixed $c$ extrapolated with a quadratic fit in $1/\Lambda$ (see appendix \ref{app:Extrapol}), and the blue line is a straight-line fit through the dots. The dashed line is $\tau_{\rm gap}=\frac{c-1}{12}$.}
	\label{fig:Extrapolation}
\end{figure}

Since the bound has not converged yet, we extrapolate it to $\Lambda\to\infty$ at fixed $c$, on both sides of the kink. The results are shown in figure \ref{fig:Extrapolation}. Above the kink, $c\ge1.2$, the extrapolations are consistent with the bound converging to $\frac{c-1}{12}$. The interesting region is below the kink, and the right plot shows the extrapolated values for $1\le c\le1.01$. From it we can see that the steep rise of the bound below $c\approx1.1$, and with it the kink, seems to be an artifact of the finite number of derivatives. It indeed suggests that as $\Lambda\to\infty$ the bound converges to the straight line $\tau_{\rm gap}=\frac{c-1}{12}$ for every $c>1$, so that the bound itself has no feature at $c\approx1.1$. More details on the extrapolation can be found in appendix \ref{app:Extrapol}.

\medskip

Independently of the extrapolation, there is an analytic reason why the numerical bound can never go below the line $\tau_{\rm gap}=\frac{c-1}{12}$, because for $\tau_{\rm gap}\le\frac{c-1}{12}$ there are solutions such as the $c=1$ compact boson partition function reinterpreted at central charge $c$. These are not non-rational Virasoro CFTs, and they have no vacuum, but they satisfy the homogeneous part of the crossing equation \eqref{eq:modular crossing}. We discuss these vacuumless solutions in the next subsection, showing why and where they can appear. As we will see in subsection \ref{subsec:numerics}, no functional satisfying \eqref{eq:uniform-gap} can rule them out at any finite $\Lambda$, so the numerics can never reach $\tau_{\rm gap}\le\frac{c-1}{12}$. Together with the lightcone bound and the extrapolation of figure \ref{fig:Extrapolation}, this reaffirms the conclusion that the kink is an artifact of the finite number of derivatives and does not survive as $\Lambda\to\infty$.

The absence of a kink, however, does not exclude that the solutions close to the bound change qualitatively around $c\approx 1.1$, which would still signal an interesting feature at this point. We return to this question in subsection \ref{subsec:minimiseZ}, where we comment on the extremal spectra selected by minimizing the partition function (which avoids vacuumless solutions). 

\subsection{Vacuumless solutions}\label{subsec:fake}

The numerics only imposes modular invariance, non-negative degeneracies and integer spins. The numerical bounds are however also affected by modular invariant functions with no vacuum, which satisfy the homogeneous part of \eqref{eq:modular crossing} and are therefore not partition functions of any non-rational Virasoro CFT. We call any such function a \emph{vacuumless solution}. Concretely, it is a modular invariant function of the form
\begin{equation}\label{eq:fake-form}
	Z_{\mathrm{nv}}(\tau, \bar \tau)=\sum_{\ell\in\mathbb{Z}}\int_{|\ell|}^{\infty}\! d\Delta\,\rho_\ell(\Delta)\,\chi_{\frac{\Delta+\ell}{2}}(\tau)\,\bar\chi_{\frac{\Delta-\ell}{2}}(\bar \tau)\,,\qquad \rho_\ell(\Delta)\ge0\,,
\end{equation}
where the subscript stands for ``no vacuum'' and $\rho_\ell(\Delta)$ is a non-negative density of primaries of spin $\ell$ and dimension $\Delta$, supported on $\Delta>|\ell|$ so that $h,\bar h>0$. This is a non-negative combination of non-degenerate characters with integer spins and no vacuum. The density can be an ordinary function, describing a continuous spectrum as in Liouville theory, or a linear combination of delta functions with positive coefficients. In the latter case the spectrum is discrete and \eqref{eq:fake-form} reduces to
\begin{equation}\label{eq:fake-form-discrete}
	Z_{\mathrm{nv}}(\tau, \bar \tau)=\sum_{h,\bar h>0} n_{h,\bar h}\,\chi_{h}(\tau)\bar\chi_{\bar h}(\bar \tau)\,,\qquad n_{h,\bar h}\ge0\,,\quad h-\bar h\in\mathbb{Z}\,,
\end{equation}
where the degeneracies $n_{h,\bar h}$ do not need to be integers, since we never impose integrality. 

 In subsection \ref{subsec:fake-examples} we discuss the compact boson and Liouville theory, two examples of vacuumless solutions identified in \cite{Benjamin:2019stq}. We denote by $\tau_{\mathrm{nv}}$ the infimum of the twists of the states of a vacuumless solution. In subsection \ref{sec:general_construction} we construct a larger class of vacuumless solutions starting from unitary CFTs with left- and right-moving $U(1)$ currents. Finally, in subsection \ref{subsec:fake-bound} we show that every vacuumless solution satisfies $\tau_{\mathrm{nv}}\le\frac{c-1}{12}$.

\subsubsection{The compact boson and Liouville theory}\label{subsec:fake-examples}
Following \cite{Benjamin:2019stq}, we begin by explaining how the partition functions of the compact boson and Liouville theory can be interpreted as vacuumless solutions of the form \eqref{eq:fake-form}.  

 Consider the compact boson at radius $R$. Its partition function is a sum over momentum $m$ and winding $w$, and it is well known \cite{Ginsparg:1988ui} that it can be expressed as
\begin{equation}\label{eq:ZB}
	Z_B(\tau,\bar\tau)=\frac{1}{|\eta(\tau)|^2}\sum_{m,w\in\mathbb{Z}} e^{2\pi i\tau\,\frac14\left(\frac mR+wR\right)^2}\,e^{-2\pi i\bar\tau\,\frac14\left(\frac mR-wR\right)^2}\,,
\end{equation}
where $\eta(\tau)$ is the Dedekind eta function, $R$ is normalized so that T-duality acts as $R\to1/R$, $m\leftrightarrow w$, the self-dual radius is $R=1$ and the spin of the $(m,w)$ term is $mw$. Each term is a product of exponentials in $\tau$ and $\bar\tau$ divided by $|\eta(\tau)|^2$, which is exactly what a product of non-degenerate characters looks like at any central charge $c>1$, with the weights read off from the exponents. Hence we can write
\begin{equation}\label{eq:ZB-shifted}
	Z_B(\tau,\bar\tau)=\sum_{m,w\in\mathbb{Z}}\chi^{(c)}_{h_{m,w}}(\tau)\,\bar\chi^{(c)}_{\hb_{m,w}}(\bar\tau)\,, \qquad \chi^{(c)}_{h_{m,w}}(\tau) = \frac{e^{2\pi i\tau\left(h_{m,w}-\frac{c-1}{24}\right)}}{\eta(\tau)} = \frac{e^{2\pi i\tau\,\frac14\left(\frac mR+wR\right)^2}}{\eta(\tau)}\,,
\end{equation}
where we indicate the central charge of the characters as a superscript. Crucially, the $\chi^{(c)}_h$ are not the Virasoro characters of the compact boson at $c=1$, but non-degenerate characters at an arbitrary central charge $c>1$.

The function $Z_B$ is unchanged, and only its decomposition is different, with weights
\begin{equation}
	h_{m,w}=\tfrac{c-1}{24}+\tfrac14\Big(\tfrac mR+wR\Big)^2\,,\;\; \hb_{m,w}=\tfrac{c-1}{24}+\tfrac14\Big(\tfrac mR-wR\Big)^2\,,
\end{equation}
for every $c>1$. As proposed in \cite{Benjamin:2019stq}, the compact boson partition function can thus be interpreted as a vacuumless solution with $\tau_{\mathrm{nv}} = \frac{c-1}{12}$.

Liouville theory provides a second example with the same twist gap and a continuous spectrum. It is a non-compact CFT at $c=1+6Q^2>1$ with only Virasoro symmetry, a continuum of scalar primaries at $h=\bar h=\frac{Q^2}{4}+p^2$ with $p\geq 0$, no spinning primaries and no normalizable vacuum. Its torus partition function, with the flat measure in $p$ \cite{Bershadsky:1990xb,Sakai:1990ag},
\begin{equation}\label{eq:ZL}
	Z_{\rm L}(\tau,\bar\tau)=\int_0^\infty dp\,\chi^{(c)}_{\frac{c-1}{24}+p^2}(\tau)\,\bar\chi^{(c)}_{\frac{c-1}{24}+p^2}(\bar\tau)=\frac{1}{4\sqrt{\Im\tau}\,|\eta(\tau)|^2}\,,
\end{equation}
is modular invariant and independent of $c$. It is of the form \eqref{eq:fake-form} with a continuous, non-negative density of states, and it is not the partition function of a compact non-rational Virasoro CFT because its spectrum is continuous and has no vacuum. It has states at every dimension above $\frac{c-1}{12}$ and its twist gap is again $\tau_{\mathrm{nv}}=\frac{c-1}{12}$. The compact boson and Liouville thus provide two vacuumless solutions for $c > 1$ with the same twist gap but very different spectra.

\subsubsection{Vacuumless solutions from CFTs with currents}
\label{sec:general_construction}
The compact boson example of \cite{Benjamin:2019stq} suggests a more general construction. In this subsection we construct vacuumless solutions starting from genuine unitary CFTs with a vacuum, by reading their partition functions at a different central charge $c$. As in the previous subsection, we indicate the central charge as a superscript on characters, and likewise on degeneracies, as in $\chi_h^{(c)}$ and $n_{h,\bar h}^{(c)}$. 

Let $\mathcal{T}$ be a unitary CFT with central charge $c_0>1$, a discrete spectrum and a unique vacuum, whose partition function decomposes as
\begin{equation}
Z_\cT(\tau,\bar\tau)=\chi^{(c_0)}_0(\tau)\,\bar\chi^{(c_0)}_0(\bar\tau)+\sum_{(h,\bar h)\neq(0,0)} n^{(c_0)}_{h,\bar h}\,\chi^{(c_0)}_h(\tau)\,\bar\chi^{(c_0)}_{\bar h}(\bar\tau)\,,
	\label{eq:ZT}
\end{equation}
where, unlike in \eqref{eq:Z-characters}, the sum includes states with $h=0$ or $\bar h=0$, i.e. the conserved currents of $\mathcal{T}$. 

 In the rest of this subsection we show that $Z_{\mathcal{T}}$, read at central charge $c$, is a vacuumless solution of the form \eqref{eq:fake-form-discrete} if and only if $c>c_0$ and $\mathcal{T}$ has at least one $U(1)$ current on each side. Otherwise, either some weights are non-positive or some of the degeneracies at central charge $c$ are negative. 

For $c > 1$ a non-degenerate character at $c_0$ is also a non-degenerate character at any other central charge $c$, with the weight shifted,
\begin{equation}
	\chi^{(c_0)}_h(\tau) = \chi_{h + \sigma}^{(c)}(\tau) \,, \qquad \sigma \colonequals \frac{c - c_0}{24} \,.
	\label{eq:shift}
\end{equation}
This means that all the terms with $h, \hb > 0$ in equation \eqref{eq:ZT} can trivially be re-interpreted at $c > c_0$.

This leaves the degenerate characters. Since $c_0 > 1$, the only degenerate characters appear at $h = 0$ (or $\bar h = 0$), which have a null state at level one. Re-interpreting this character at $c > c_0$ yields a difference:
\begin{equation}
	\chi^{(c_0)}_0(\tau) = \chi_\sigma^{(c)}(\tau) - \chi_{1+\sigma}^{(c)}(\tau) \,.
	\label{eq:vacshift}
\end{equation}
Substituting \eqref{eq:shift} and \eqref{eq:vacshift} in \eqref{eq:ZT}, the same function $Z_{\mathcal{T}}$ is a combination of non-degenerate characters at central charge $c$. Modular invariance is a property of the function and is untouched, and spins are unchanged. $Z_\cT$ read at $c$ is thus a vacuumless solution of the form \eqref{eq:fake-form-discrete} if and only if all its weights (at $c$) are strictly positive and all its coefficients are non-negative.

Negative coefficients can only come from the term $-\chi^{(c)}_{1+\sigma}$ in \eqref{eq:vacshift}, i.e. from the primaries of $\cT$ with $h=0$ or $\bar h=0$. For the vacuum,
\begin{equation}\label{eq:vacexp} 
	\chi^{(c_0)}_0\bar\chi^{(c_0)}_0
	=\chi^{(c)}_\sigma\bar\chi^{(c)}_\sigma
	-\chi^{(c)}_{1+\sigma}\bar\chi^{(c)}_\sigma
	-\chi^{(c)}_\sigma\bar\chi^{(c)}_{1+\sigma}
	+\chi^{(c)}_{1+\sigma}\bar\chi^{(c)}_{1+\sigma}\,.
\end{equation}
The first term is the old vacuum, which becomes a scalar of weights $(\sigma,\sigma)$. These are positive only if $\sigma>0$, which is why $c>c_0$ is a necessary condition. All weights are then shifted by $\sigma>0$, so $Z_\cT$ read at $c$ has no vacuum and no conserved currents. The two negative terms sit at weights $(1+\sigma,\sigma)$ and $(\sigma,1+\sigma)$, which only the primaries of $\cT$ at $(1,0)$ and $(0,1)$ can reach. They can therefore be canceled only if $\cT$ has a holomorphic current $J$ and an antiholomorphic current $\bar J$.
A theory with only Virasoro symmetry cannot give rise to a vacuumless solution in this way, since the absence of currents, which makes a theory a target of our search, is exactly what prevents it from appearing as a vacuumless solution at another central charge.

These two conditions are also sufficient. The characters of $J$ and $\bar J$ cancel the two negative terms of the vacuum, but each of them brings a new negative term $-\chi^{(c)}_{1+\sigma}\bar\chi^{(c)}_{1+\sigma}$. One is compensated by the last term of the vacuum, and the other by the primary $J\bar J$ at weights $(1,1)$. The same mechanism takes care of every other holomorphic current $W$, whose negative term is canceled by the primary $W\bar J$, and similarly of every antiholomorphic current $\bar W$, canceled by $J\bar W$. This includes the infinitely many Virasoro primaries that $J$ and $\bar J$ themselves generate, such as the one at $(2,0)$ built from $J^2$ and the stress tensor.\footnote{By $W\bar J$ we mean the Virasoro primary $W_{-h_W}\bar J_{-1}|0\rangle$. If $\cT$ has $N$ currents $J^i$ and $\bar N$ currents $\bar J^j$, the weights $(1,1)$ receive $N+\bar N$ negative terms from the currents and one positive term from the vacuum, which are compensated by the $N\bar N$ primaries $J^i\bar J^j$.}

We can now read off the twist gap of the vacuumless solutions obtained in this way. Since all weights are shifted by $\sigma > 0$ and the old vacuum becomes the scalar $\chi_\sigma^{(c)}\bar{\chi}_\sigma^{(c)}$, the twist gap of the vacuumless solution is
\begin{equation}
	\tau_{\mathrm{nv}} = 2\sigma = \frac{c - c_0}{12} \,,
\end{equation}
with a scalar at $\Delta = \tau_{\mathrm{nv}}$ and nothing below it. Since $c_0>1$,  this gap is strictly smaller than that of the compact boson, $\tau_{\mathrm{nv}}<\frac{c-1}{12}$.

At $c_0=1$ the construction needs to be refined because of the presence of additional degenerate characters. The unitary Virasoro representations with a null state at $c_0 = 1$ are those of weight $h = \frac{j^2}{4}$, $j = 0,1,2,\dots$, with the null state at level $j + 1$, so that
\begin{equation}
	\chi^{(1)}_{j^2/4}(\tau) = \chi^{(c)}_{\frac{j^2}{4} + \sigma_1}(\tau) - \chi^{(c)}_{\frac{(j+2)^2}{4} + \sigma_1}(\tau) \,, \qquad \sigma_1 \colonequals \frac{c-1}{24} \,.
	\label{eq:degchar-cone}
\end{equation}
The vacuum \eqref{eq:vacshift} is the $j = 0$ case, so its expansion \eqref{eq:vacexp} still holds with $\sigma \to \sigma_1$. As for $c_0>1$, its two negative terms can only be canceled by a $U(1)$ current on each side, since the other degenerate characters do not contribute at those weights. By the classification of $c = 1$ CFTs proposed in \cite{GINSPARG1988153} and recently proven in \cite{Eberhardt:2026qqm}, the only unitary CFT with discrete spectrum, a $U(1)$ current on each side and $c_0 = 1$ is the compact boson at some radius $R$, whose partition function was discussed in the previous subsection.

The compact boson also provides examples of this construction with $c_0>1$. In particular, the product of the compact boson with a unitary CFT $\mathcal{T}$ of central charge $c_{\mathcal{T}}$ has partition function $Z_{\mathcal T}Z_B$ and central charge $c_0=c_{\mathcal T}+1$,\footnote{Since $Z_{\mathcal T}Z_B$ depends only on $L_0^{\mathcal T}+L_0^B$, we decompose it under the diagonal
	Virasoro algebra $T=T_{\mathcal T}+T_B$, with $c_0=c_{\mathcal T}+1$, using
	$\chi^{(c_1)}_{h_1}\chi^{(c_2)}_{h_2}=\sum_{N\geq0}p(N)\,\chi^{(c_1+c_2)}_{h_1+h_2+N}$
	for non-degenerate characters. Its holomorphic primaries include the $U(1)$
	current $J$ at weight $1$ and $T_{\mathcal T}-c_{\mathcal T}\,T_B$ at weight $2$, whose negative terms
	at central charge $c$ are canceled by the same mechanism as above.} and gives a vacuumless solution with $\tau_{\mathrm{nv}} = \frac{c - c_{\mathcal{T}} - 1}{12}$, while the Narain theories of $n \ge 2$ compact bosons have $c_0 = n$ and give $\tau_{\mathrm{nv}} = \frac{c - n}{12}$. 

In summary, combining the cases $c_0=1$ and $c_0>1$, every vacuumless solution obtained from a unitary CFT with a $U(1)$ current on each side has $\tau_{\mathrm{nv}}=\frac{c-c_0}{12}$, with $c_0\ge 1$. Therefore
\begin{equation}\label{eq:twistgapU1}
	\tau_{\mathrm{nv}} \leq \frac{c-1}{12} \,,
\end{equation}
with equality within this class only for the compact boson.


\subsubsection{A bound on the twist gap of vacuumless solutions}\label{subsec:fake-bound}
We now show that the twist gap of any vacuumless solution of the type
\eqref{eq:fake-form} is at most $\frac{c-1}{12}$. The bound
\eqref{eq:twistgapU1} is therefore not specific to vacuumless solutions
obtained from CFTs with a $U(1)$ current on each side. We start by bounding the lightest state of a vacuumless solution with a Cardy-like argument. Concretely, we show that for every $\delta>0$ a function of the form \eqref{eq:fake-form} must contain at least one state of dimension $\Delta<\frac{c-1}{12}+\delta$. If the spectrum is discrete, this means that there is at least one state of dimension $\frac{c-1}{12}$ or below. If instead the spectrum is continuous, or accumulates, it is enough for the spectrum to accumulate at $\frac{c-1}{12}$ from above, as happens for Liouville theory in subsection \ref{subsec:fake-examples}. In both cases the infimum of the dimensions is at most $\frac{c-1}{12}$.

The lightest state of $Z_{\mathrm{nv}}$ plays the role of the vacuum in the high-temperature limit and its effective energy $\Delta_{\min}-\frac{c-1}{12}$ cannot be positive, just as the vacuum of a unitary CFT has negative energy $-\frac{c}{12}$. In all the discrete examples above this state is indeed a vacuum read at the wrong central charge. At the rectangular torus $\tau =i\beta/(2\pi)$, $\bar \tau = - i\beta/(2\pi)$ with $\beta>0$, the $S$-invariant combination \eqref{eq:Ztilde} of a vacuumless solution is
\begin{equation}
	\tilde Z_{\mathrm{nv}}(\beta)=\sqrt{\frac{\beta}{2\pi}}\sum_{\ell\in\mathbb{Z}}\int_{|\ell|}^{\infty}\! d\Delta\,\rho_\ell(\Delta)\,e^{-\beta\left(\Delta-\frac{c-1}{12}\right)}\,.
\end{equation}
Now suppose $\rho_\ell(\Delta)$ is supported at $\Delta \geq \frac{c-1}{12} + \delta$ for some $\delta > 0$. Then, as $\beta \to \infty$ we get an exponential falloff of the form $e^{-\delta \beta}$, with the $\sqrt{\beta}$ in the prefactor being subleading. On the other hand, $S$-invariance gives $\tilde Z_{\mathrm{nv}}(4 \pi^2 / \beta)=\tilde Z_{\mathrm{nv}}(\beta)$, and as $\beta \searrow 0$ we get at best a square-root falloff from the prefactor.\footnote{Since $\Delta - \frac{c-1}{12} \ge \delta > 0$, the sum-integral is a decreasing function of $\beta$, so as $\beta \searrow 0$ it either approaches a positive constant or diverges.} The two behaviors are contradictory, so we must have states with $\Delta$ arbitrarily close to, or below, $\frac{c-1}{12}$. In normal theories the vacuum provides such a state, but for the vacuumless solutions this is a real constraint.

Since the twist of a state is at most its dimension, we conclude that the twist gap $\tau_{\mathrm{nv}}$ of any vacuumless solution must satisfy $\tau_{\mathrm{nv}}\le\frac{c-1}{12}$.


\subsection{Vacuumless solutions in the numerics}
\label{subsec:numerics}
We now turn to the effect of the vacuumless solutions of subsection~\ref{subsec:fake} on the numerical twist-gap bound. To understand their role, we first recall what happens for a partition function with a vacuum. 

Suppose a partition function contains the vacuum, has non-negative degeneracies, and satisfies the crossing equation \eqref{eq:modular crossing}, with some twist gap $\tau_*$. If we impose an assumed spectrum $\mathcal S$ that contains all its non-identity primaries, which under the uniform-gap assumption \eqref{eq:uniform-gap} means $\tau_{\rm gap}\le\tau_*$, then no functional $\alpha$ satisfying \eqref{eq:functional} can exist, since it would rule out a valid solution. Indeed, applying such a functional to \eqref{eq:modular crossing} gives a strictly positive vacuum term plus a sum of non-negative contributions from the remaining primaries, which cannot vanish. Every $\tau_{\rm gap}\le\tau_*$ will therefore remain allowed by the numerics.

\begin{figure}[htbp]
\centering
\begin{tikzpicture}[x=1.12cm,y=0.85cm,>=stealth,font=\small,color=black]
\draw[->] (-.25,0)--(8,0) node[right] {$\Delta$};
\draw[->] (0,-.8)--(0,2.1) node[above] {$\alpha$};
\fill (0,1.55) circle (2pt) node[right] {vacuum};
\node[below left] at (0,0) {$0$};
\draw[thick] (0,1.55) .. controls (.30,1.17) and (.62,-.54) .. (1.05,-.54)
 .. controls (1.40,-.54) and (1.55,-.18) .. (1.75,0)
 .. controls (2.16,.47) and (2.28,.97) .. (2.69,.97)
 .. controls (3.15,.97) and (3.28,0) .. (3.75,0)
 .. controls (4.10,0) and (4.21,.83) .. (4.58,.83)
 .. controls (4.95,.83) and (5.06,0) .. (5.47,0)
 .. controls (5.85,0) and (6,.65) .. (6.34,.65)
 .. controls (6.7,.65) and (6.80,0) .. (7.14,0)
 .. controls (7.42,0) and (7.55,.46) .. (7.75,.51);
\draw[fill=white] (1.75,0) circle (2pt) node[below=4pt] at (2,-0.1) {$\tau_{\rm gap}$};
\foreach \x in {3.75,5.47,7.14}{\fill[red] (\x,0) circle (2.7pt);}
\node[below=4pt] at (3.9,-0.1) {$\tau_{\mathrm{nv}}$};
\end{tikzpicture}
\caption{Schematic action of a hypothetical functional on scalars. The curve starts at the positive vacuum value at $\Delta=0$. Red points mark states of a discrete vacuumless solution whose lightest scalar has dimension $\tau_{\mathrm{nv}}$. The curve vanishes at those states but is already non-negative to the right of the assumed $\tau_{\rm gap} < \tau_{\mathrm{nv}}$.}
\label{fig:fake-scalar-zeros}
\end{figure}
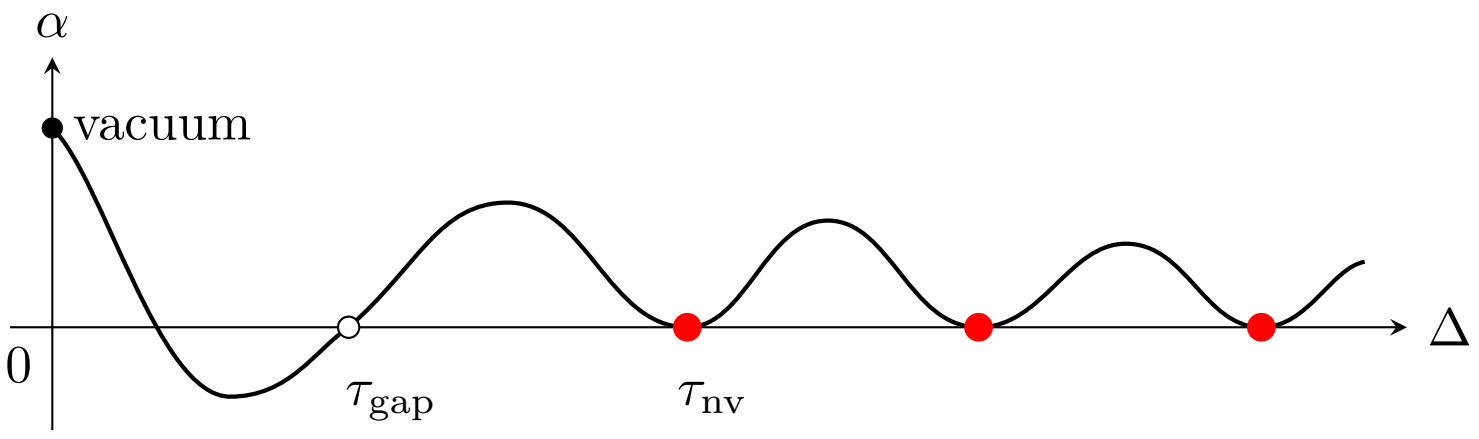

For a vacuumless solution the vacuum term is absent, so applying a linear functional $\alpha$ to the crossing equation of $Z_{\mathrm{nv}}$ gives instead
\begin{equation}\label{eq:fake-crossing}
	\sum_{\ell\in\mathbb Z}\int_{|\ell|}^{\infty}d\Delta\,\rho_\ell(\Delta)\,\alpha[\mathcal F^-_{\Delta,\ell}]=0\,,
\end{equation}
where, as in \eqref{eq:fake-form}, the density $\rho_\ell(\Delta)\ge 0$ is supported strictly on $\Delta>|\ell|$ and in particular vanishes at $\Delta=0$. If $Z_{\mathrm{nv}}$ satisfies the imposed gaps ($\tau_{\rm gap}\le\tau_{\mathrm{nv}}$) and $\alpha$ is non-negative on $\mathcal S$, every term in \eqref{eq:fake-crossing} is non-negative, so $\alpha$ must vanish on every state of $Z_{\mathrm{nv}}$. Note however that the vacuum term does not appear in \eqref{eq:fake-crossing}, so a functional that vanishes on the states of $Z_{\mathrm{nv}}$ while remaining positive on the vacuum is now not excluded \emph{a priori}. Figure \ref{fig:fake-scalar-zeros} illustrates such a hypothetical functional for $\tau_{\rm gap}<\tau_{\mathrm{nv}}$: it is positive on the vacuum, non-negative for $\Delta\ge\tau_{\rm gap}$, and simply vanishes at the states of $Z_{\mathrm{nv}}$. If such a functional existed (and were also non-negative on the spinning states in $\mathcal S$), the numerics would indicate that $\tau_{\rm gap}$ would be excluded despite the presence of $Z_{\mathrm{nv}}$.

For the compact boson we can see immediately why the curve in figure \ref{fig:fake-scalar-zeros} cannot occur. When $\tau_{\rm gap}\le\frac{c-1}{12}$, all the states of \eqref{eq:ZB-shifted} satisfy the uniform-gap condition \eqref{eq:uniform-gap} for every radius $R>0$. By \eqref{eq:fake-crossing}, the same functional $\alpha$ must therefore vanish on all of them at every $R$. From \eqref{eq:ZB-shifted}, a state of momentum $m$ and winding $w$ has spin $\ell=mw$ and dimension
\begin{equation*}
	\Delta_{m,w}(R) = \frac{c-1}{12} + |\ell| + \frac{1}{2}\left(\frac{|m|}{R}-|w|R\right)^2\,.
\end{equation*}
As $R$ varies over $(0,\infty)$, the states with $(m,w)=(1,0)$ (together with $(0,0)$) cover every scalar dimension $\Delta\ge\frac{c-1}{12}$, while those with $(m,w)=(\ell,1)$ cover every dimension $\Delta\ge\frac{c-1}{12}+|\ell|$ for each non-zero integer spin $\ell$. For a finite-derivative functional, the action on non-degenerate characters is a polynomial in $\Delta$ and $\ell$ times a positive factor. Since this polynomial vanishes for all $\Delta\ge\frac{c-1}{12}+|\ell|$ at every integer spin, it must vanish identically, so $\alpha=0$. At any finite derivative order, the twist-gap bound of subsection~\ref{subsec:Numerical_implementation} can therefore never fall below $\frac{c-1}{12}$ \cite{Benjamin:2019stq}.

More generally, $\alpha$ does not need to be a derivative functional, as long as its action on non-degenerate characters is real analytic in the weights. At each integer spin $\ell$, vanishing for all $\Delta\ge\frac{c-1}{12}+|\ell|$ then forces $\alpha$ to vanish for every $\Delta$ by analytic continuation. Since each vacuum character is a difference of two non-degenerate characters (at weights $0$ and $1$), the vacuum contribution $\mathcal{F}^-_{0,0}$ is a linear combination of non-degenerate contributions at spins $0$ and $\pm 1$, so $\alpha[\mathcal{F}^-_{0,0}]=0$. This conclusion is weaker than $\alpha=0$, but it is still enough to prevent the bound from dropping below $\frac{c-1}{12}$, because the numerics requires $\alpha[\mathcal{F}^-_{0,0}]>0$.

For subsection \ref{subsec:scalargap} it will be important that $\alpha$ also vanishes on the vacuum when Liouville theory satisfies the imposed gaps. There we impose separate gaps on scalar and spinning primaries, so Liouville can satisfy them even when the vacuumless solution associated to the compact boson does not. Liouville has only scalars, and its continuum of states forces $\alpha$ to vanish along the line $\ell=0$. These zeros alone tell us nothing about $\alpha$ at spins $\pm1$, so they do not determine its action on the vacuum. We therefore need a different argument that also uses positivity on some spinning states. For derivative functionals, this argument applies more generally to any vacuumless solution with sufficiently many distinct scalars that satisfies the imposed gaps. The precise statement, proved in appendix \ref{app:no-functional}, is the following. Let $\alpha$ be a functional with at most $\Lambda$ derivatives, as in \eqref{eq:functional-derivatives}, such that
\begin{enumerate}
	\item[(i)] $\alpha$ vanishes on at least $\Lambda+1$ distinct scalars, and
	\item[(ii)] $\alpha$ is non-negative on the spinning states with $\Delta-\frac{c-1}{12}$ within a window of order one around $\kappa\ell^2$, for every $\kappa>0$ and all large enough $|\ell|$, and on the half-lines $\Delta\ge\tau_{\rm gap}+|\ell|$ for more than $\Lambda$ values of $\ell$.
\end{enumerate}
Then $\alpha$ vanishes identically. In particular $\alpha[\mathcal{F}^-_{0,0}]=0$, so $\alpha$ cannot rule out any spectrum. 

In our set-ups, condition (i) holds whenever a vacuumless solution with at least
$\Lambda+1$ distinct scalars satisfies the imposed gaps, since $\alpha$ then
vanishes on all its states by \eqref{eq:fake-crossing}. Condition (ii) holds for
every functional generated by our numerics. Both the uniform gap
\eqref{eq:uniform-gap} and the scalar gap \eqref{eq:scalar-gap} of
subsection~\ref{subsec:scalargap} require $\alpha\ge0$ on the half-lines
$\Delta\ge\tau_{\rm gap}+|\ell|$ for every integer $\ell\neq0$, and for large
$|\ell|$ these half-lines contain the states with
$\Delta-\frac{c-1}{12}\simeq\kappa\ell^2$.

Therefore, we exclude the scenario of figure \ref{fig:fake-scalar-zeros} for any vacuumless solution with at least $\Lambda+1$ distinct scalars: in that case no non-zero functional satisfying \eqref{eq:functional} exists, so our numerics cannot pass the gaps corresponding to this solution at any finite derivative order $\Lambda$.

The vacuumless solution associated to the compact boson has infinitely many
distinct scalars, the states with $m=0$ or $w=0$ in \eqref{eq:ZB-shifted}, and
Liouville has a continuum of them, so for these two condition (i) holds at every
$\Lambda$. The same is true for all the vacuumless solutions constructed in
subsection \ref{sec:general_construction}. All the states of such a solution have
twist at least $\tau_{\mathrm{nv}}$, so they lie in the assumed spectrum
\eqref{eq:uniform-gap} whenever $\tau_{\rm gap}\le\tau_{\mathrm{nv}}$. Our numerics
will therefore never produce a bound on the $\tau_{\rm gap}$ which lies below
$\tau_{\mathrm{nv}}$ at any $\Lambda$.

A separate remark concerns the spectra one extracts from the zeros of the
functional at the boundary of the allowed region. There the solution is
generically unique, so the extracted spectrum is the same whatever quantity is
extremized. For any vacuumless solution $Z_{\mathrm{nv}}$ satisfying the imposed
gaps, $\chi_0\bar\chi_0+\lambda Z_{\mathrm{nv}}$ solves the crossing equation up
to a relative error of order $1/\lambda$, which for $\lambda$ large enough is
below the numerical accuracy. The spectra extracted at the boundary  by minimizing the partition
function indeed resemble vacuumless solutions, since their degeneracies appear to diverge relative to the vacuum. As we will see in subsection \ref{subsec:minimiseZ}, away from the boundary one can find with the same method spectra with finite degeneracies.

\subsection{Avoiding vacuumless solutions}\label{subsec:3dplots}
As discussed in subsection \ref{subsec:Numerical_implementation}, the bound with a uniform twist gap is expected to be saturated by vacuumless solutions, which, as shown in subsection \ref{subsec:numerics}, cannot be excluded at any $\Lambda$. Moreover, as we saw in subsection \ref{subsec:fake}, vacuumless solutions are ubiquitous and hard to avoid with such simple scans. We therefore introduce two strategies to explore the space of theories while preventing our bounds from being saturated by vacuumless solutions. In subsection \ref{subsec:scalargap} we impose a gap on the scalars independently of the twist gap and in subsection \ref{subsec:minimiseZ} we minimize the partition function.

\subsubsection{Adding a scalar gap}\label{subsec:scalargap}
In subsection \ref{subsec:Numerical_implementation} we formulated a semidefinite problem with two parameters, the central charge and a uniform twist gap for all spins. This choice is motivated by two facts. First, we want to exclude conserved currents, which have zero twist. Second, the lightcone modular bootstrap fixes the collective behavior of the spectrum at large spin, where the twists of the Virasoro primaries accumulate at $\frac{c-1}{12}$ \cite{Collier:2016cls, Pal:2022vqc,Pal:2025yvz}. On the other hand, the light part of the spectrum usually has a large impact on the numerics and does not follow any universal behavior. It is therefore important to refine the numerics by treating the low-lying spectrum separately from the operators at large spin. The drawback is that every new gap is an additional parameter to scan over, which is computationally costly. As a compromise, we separate only the scalar sector from the spinning ones. This results in a search over three parameters, namely the central charge, a scalar gap $\Delta_{\rm gap}$ and a uniform twist gap $\tau_{\rm gap}$ for all the spinning operators. As we show below, this choice also gives a region of the parameter space that is free of vacuumless solutions of the form \eqref{eq:fake-form}. Concretely, we impose
\begin{equation}\label{eq:scalar-gap}
	\begin{aligned}
		\alpha[\mathcal{F}^{-}_{\Delta,0}] &\geq 0\,, \qquad \forall\, \Delta\geq \Delta_{\text{gap}}\,,\\
		\alpha[\mathcal{F}^{-}_{\Delta,\ell}] &\geq 0\,, \qquad \forall\, \Delta\geq \tau_{\text{gap}}+|\ell|\,,\ \ |\ell|\geq 1\,.
	\end{aligned}
\end{equation}

Recall that we showed in subsection \ref{subsec:fake-bound} that any vacuumless solution must have operators with dimensions at or below, or infinitesimally close to, $(c-1)/12$. For $c < 13$ these must be scalar operators, because in a spectrum with positive twist there are no spinning operators of such a low dimension. Therefore, we exclude all the vacuumless solutions by assuming a scalar gap strictly greater than $(c-1)/12$.

\begin{figure}[h]
	\centering
	\includegraphics[width=0.49\textwidth]{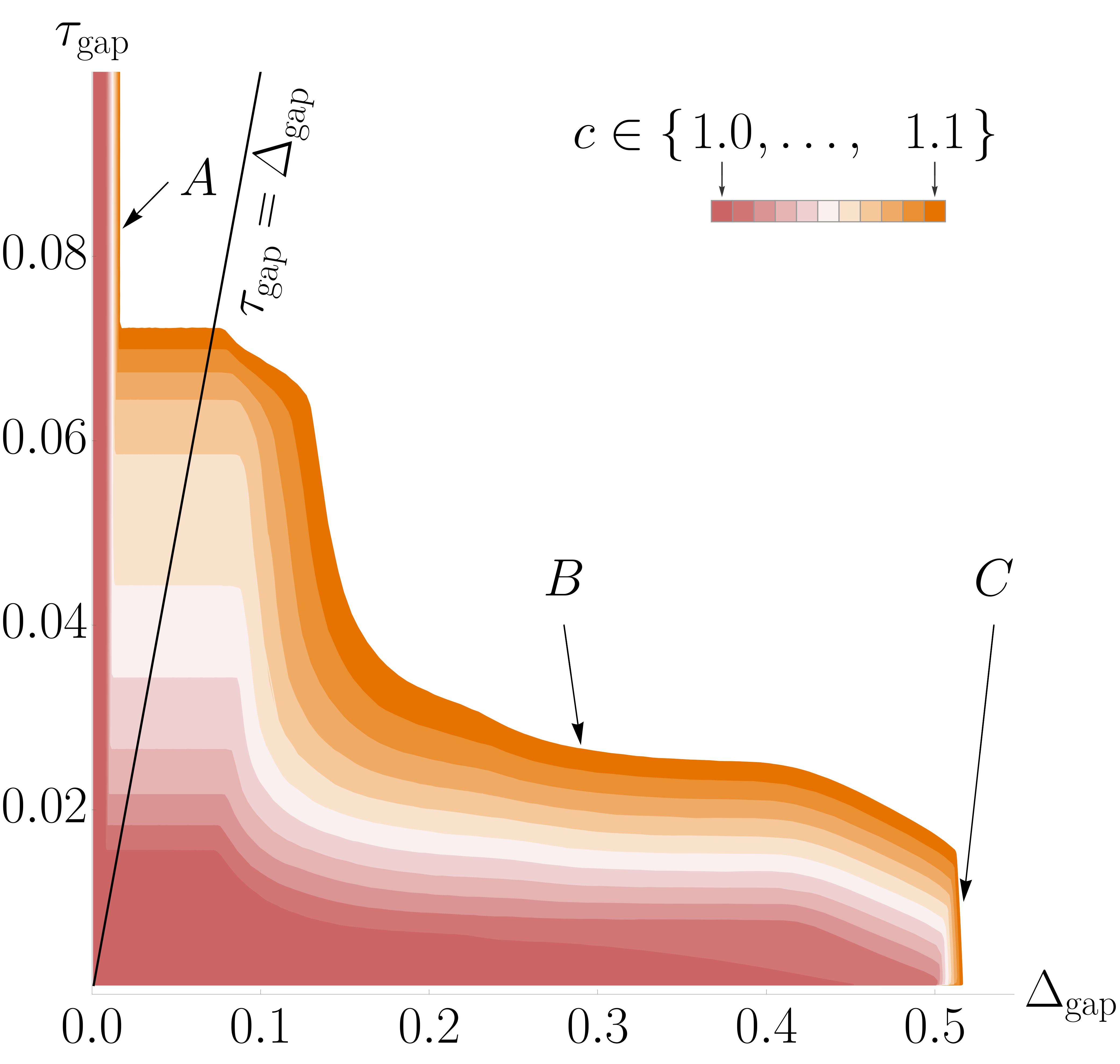}
	\hfill
	\includegraphics[width=0.49\textwidth]{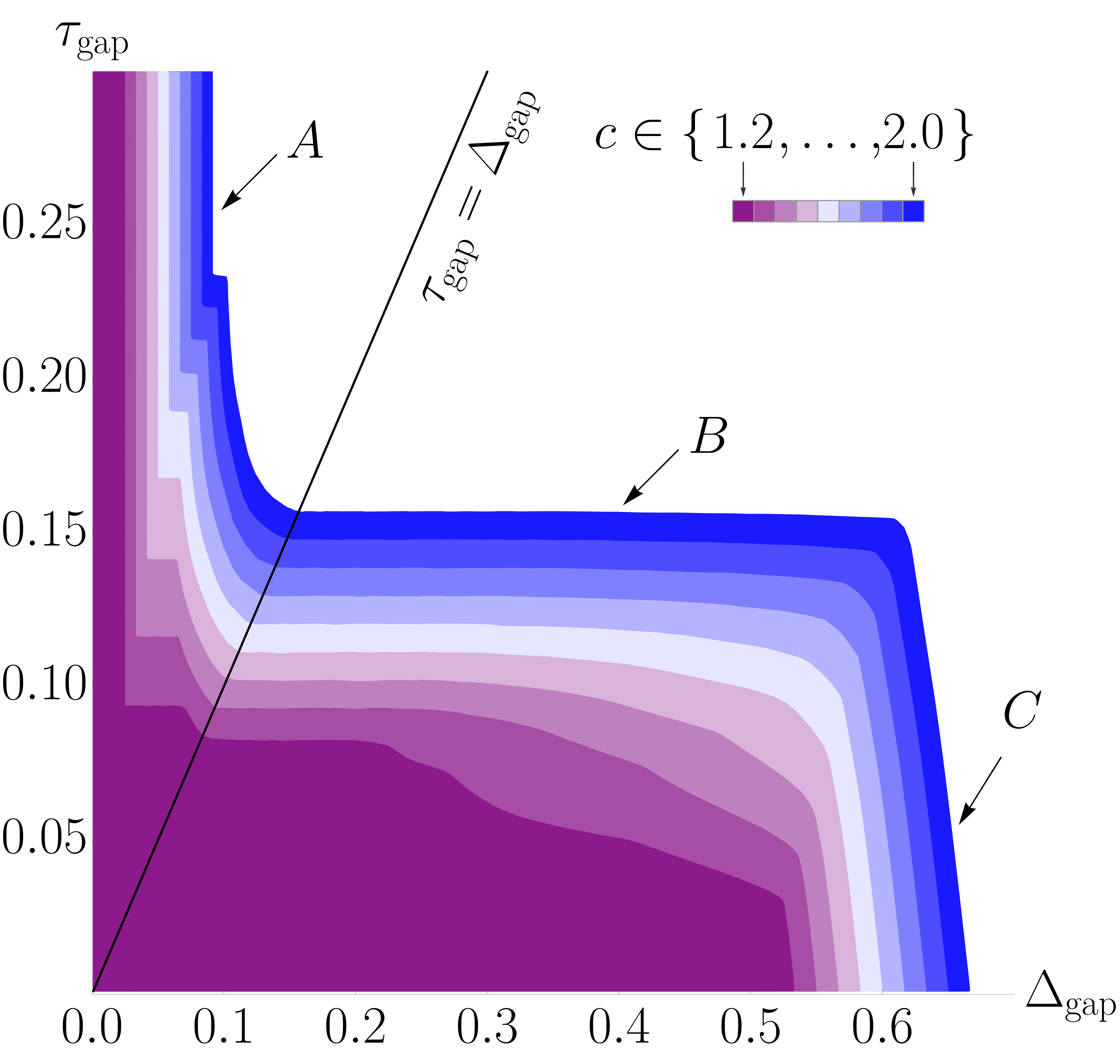}
	\caption{Allowed region at fixed central charge under the scalar gap assumption \eqref{eq:scalar-gap}, for $1\leq c \le 1.1$ (left) and $1.2\le c\le2$ (right). Different colors correspond to different central charges. The black diagonal is $\tau_{\text{gap}}=\Delta_{\text{gap}}$, along which the uniform-gap bound of figure \ref{fig:Generic_tGapvsC} is recovered. The functional $\alpha$ has $\Lambda=23$ derivatives. The labels mark the three parts of the boundary discussed in the text: the vertical strip $A$ with no bound on $\tau_{\rm gap}$, boundary $B$, and the right boundary $C$, where the region closes at the maximal scalar gap.}
	\label{fig:Generic_fixedC}
\end{figure}

 In figure \ref{fig:Generic_fixedC} we show the allowed region in the $(\Delta_{\text{gap}},\tau_{\text{gap}})$ plane at $\Lambda=23$, for central charges $1\le c\le 1.1$ in the left plot and $1.2\le c\le2$ in the right one. The uniform-gap bound of figure \ref{fig:Generic_tGapvsC} is recovered on the black diagonal $\tau_{\text{gap}}=\Delta_{\text{gap}}$. We now go through the different parts of its boundary, labeled $A$, $B$ and $C$ in the figure, from small to large $\Delta_{\rm gap}$.

For $\Delta_{\rm gap}\lesssim\frac{c-1}{12}$ the numerics gives no bound on $\tau_{\rm gap}$ (strip $A$). This is again the result of subsection \ref{subsec:numerics}, now applied to Liouville theory. Liouville has no spinning states and its scalars form a continuum above $\frac{c-1}{12}$, so it is allowed for any $\tau_{\rm gap}$ as long as $\Delta_{\rm gap}\le\frac{c-1}{12}$, and it prevents a functional at any $\Lambda$. Below the line $\tau_{\rm gap}=\frac{c-1}{12}$ the vacuumless solution associated to the compact boson is allowed as well. At finite $\Lambda$, the vertical strip $A$ in which the numerics gives no upper bound on $\tau_{\rm gap}$ extends slightly beyond $\Delta_{\rm gap}=\frac{c-1}{12}$. As $\Lambda\to\infty$, we expect the right edge of the strip to approach $\frac{c-1}{12}$, the largest scalar gap for which the Liouville solution is allowed. For $\Delta_{\rm gap}>\frac{c-1}{12}$, instead, no vacuumless solution of the form \eqref{eq:fake-form} is allowed for the central charges we consider, as shown above.
To the right of the strip's edge, boundary $B$ shows a plateau, a sharp drop at small $\Delta_{\text{gap}}$ and a slowly descending tail, a structure that is most pronounced for $c$ close to $1$. Following the corner at the end of this first plateau as $c$ varies at $\Lambda=23$, we observe a sharp peak in $\Delta_{\text{gap}}$ and a kink in $\tau_{\text{gap}}$ around $c\approx 1.06$. However, this part of the boundary has not converged yet and its evolution with $\Lambda$ is not well understood, so it is unclear whether this feature survives the $\Lambda\to\infty$ limit.

\begin{figure}[h]
	\centering
	\includegraphics[width=0.4\textwidth]{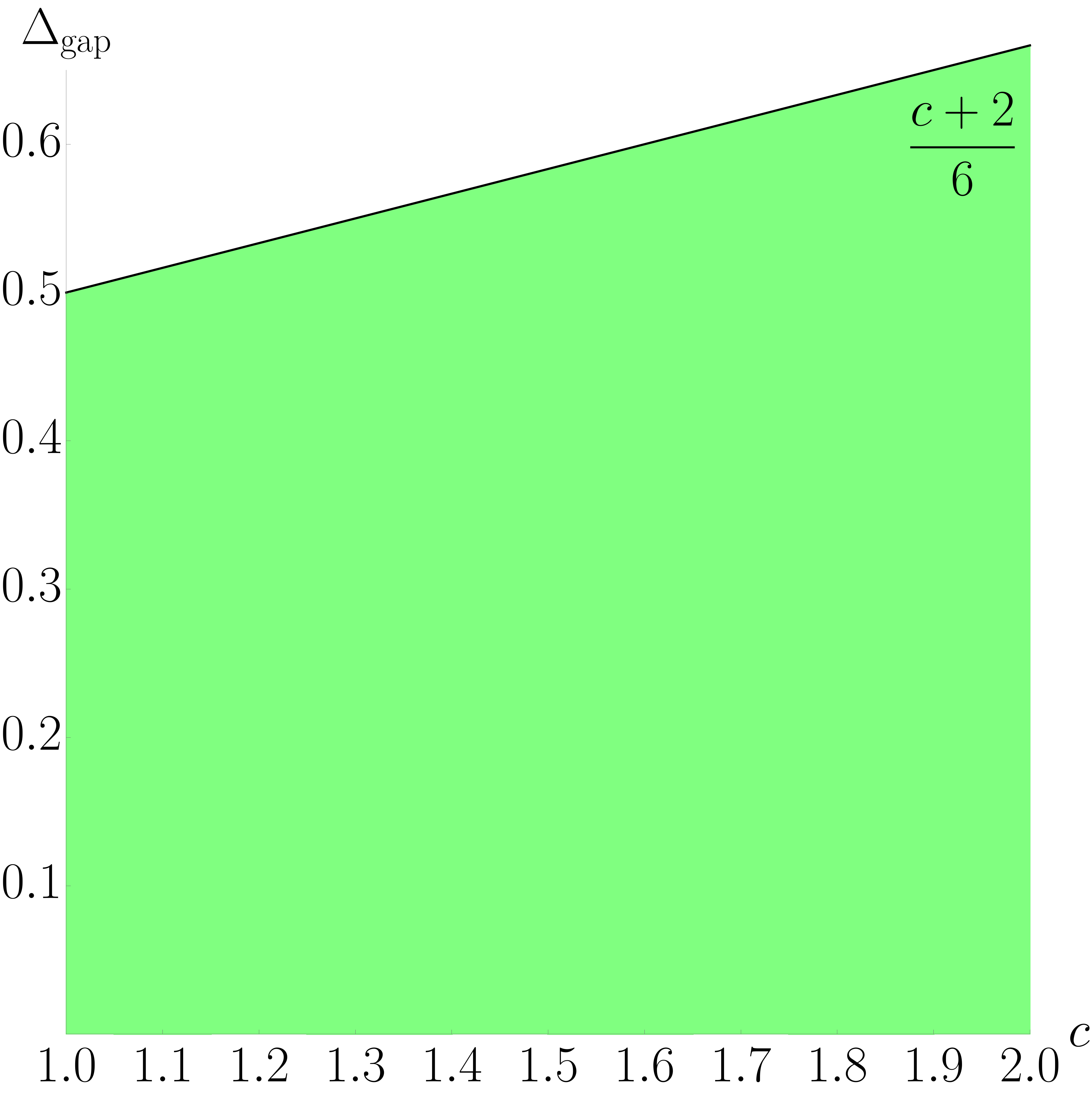}
	\caption{Scalar gap $\Delta_{\rm gap}$ against central charge $c$ at twist gap $\tau_{\rm gap} = 0$. The plot is at $\Lambda = 23$ and the bound of the allowed region coincides with $\Delta_{\rm gap} = \frac{c + 2}{6}$.}
	\label{fig:scalargap_c_nosymm}
\end{figure}

Finally, the allowed region closes at a maximal scalar gap beyond which no consistent spectrum exists at all, with a boundary, labeled $C$, that is almost vertical for $c$ close to $1$ and slightly slanted for larger $c$. Its position coincides with $\Delta_{\text{gap}}=\frac{c+2}{6}$ at $\tau_{\text{gap}}=0$ for every $c$, as can be seen from figure \ref{fig:scalargap_c_nosymm}.
This value is the maximal scalar gap at $\tau_{\text{gap}}=0$, where currents are allowed, obtained in \cite{Collier:2016cls} and later recovered in \cite{Benjamin:2025kvm}. It is saturated by the solutions of the second-order modular differential equation of Mathur, Mukhi and Sen (MMS) \cite{Mathur:1988gt}.
Their characters take the form
\begin{equation}\label{eq:charMMS}
	\chi^{\rm MMS}_0(\tau) = e^{-2\pi i\tau\frac{c}{24}}\left(1+n_1\,e^{2\pi i\tau}+\dots\right)\, , \quad
	\chi^{\rm MMS}_\phi(\tau) = e^{2\pi i\tau\left(h_\phi-\frac{c}{24}\right)}\left(1+\dots\right)\, ,
\end{equation}
with $h_\phi=\frac{c+2}{12}$, and they combine into the modular-invariant
partition function
\begin{equation}\label{eq:MMS}
	Z_{\rm MMS}(\tau,\bar\tau) = \chi^{\rm MMS}_0(\tau)\,\bar\chi^{\rm MMS}_0(\bar\tau) + N_\phi \,\chi^{\rm MMS}_\phi(\tau)\,\bar\chi^{\rm MMS}_\phi(\bar\tau)\, .
\end{equation}
 For generic $c$, $N_\phi>0$ is fixed by modular invariance and the solution has $n_1=\frac{c(5c+22)}{10-c}$ spin-$1$ currents and a lightest scalar at $\Delta=2h_\phi=\frac{c+2}{6}$. In the range $1\le c\le2$ that we consider the coefficients are non-negative and they are all integers only at $c=1$ and $c=2$, where the solutions are the level-one WZW models $SU(2)_1$ and $SU(3)_1$. Since we never impose integrality, the whole family is allowed by our numerics at $\tau_{\text{gap}}=0$. For $\tau_{\text{gap}}>0$ the MMS solutions are instead excluded, since their currents have twist zero. Nevertheless, for $c$ close to $1$ boundary $C$ stays almost vertical, so for theories without currents, such as non-rational Virasoro CFTs, the bound on the scalar gap improves only slightly on $\frac{c+2}{6}$.

\begin{figure*}[h]
	\centering
	\includegraphics[width=0.49\textwidth]{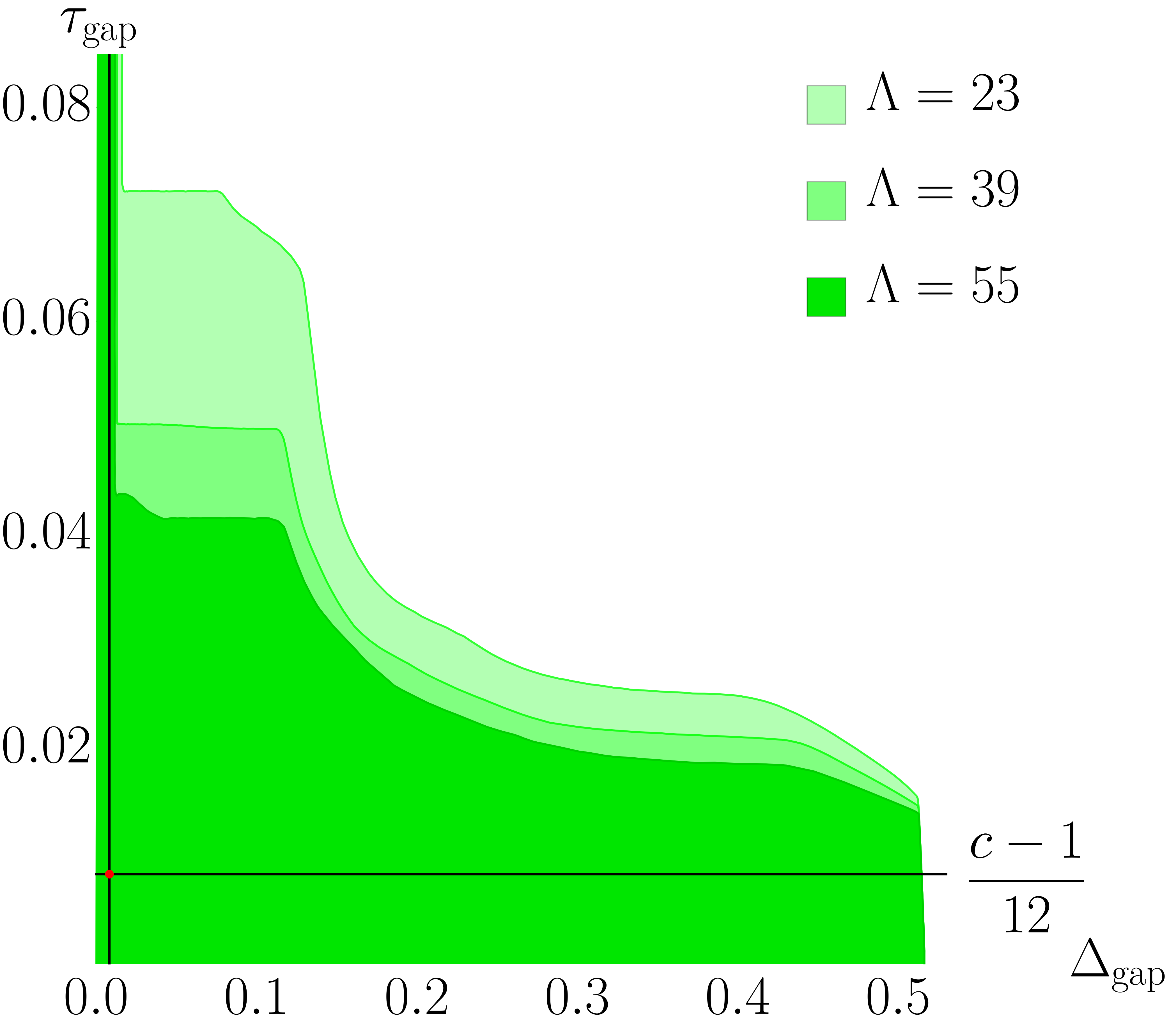}
	\hfill
	\includegraphics[width=0.49\textwidth]{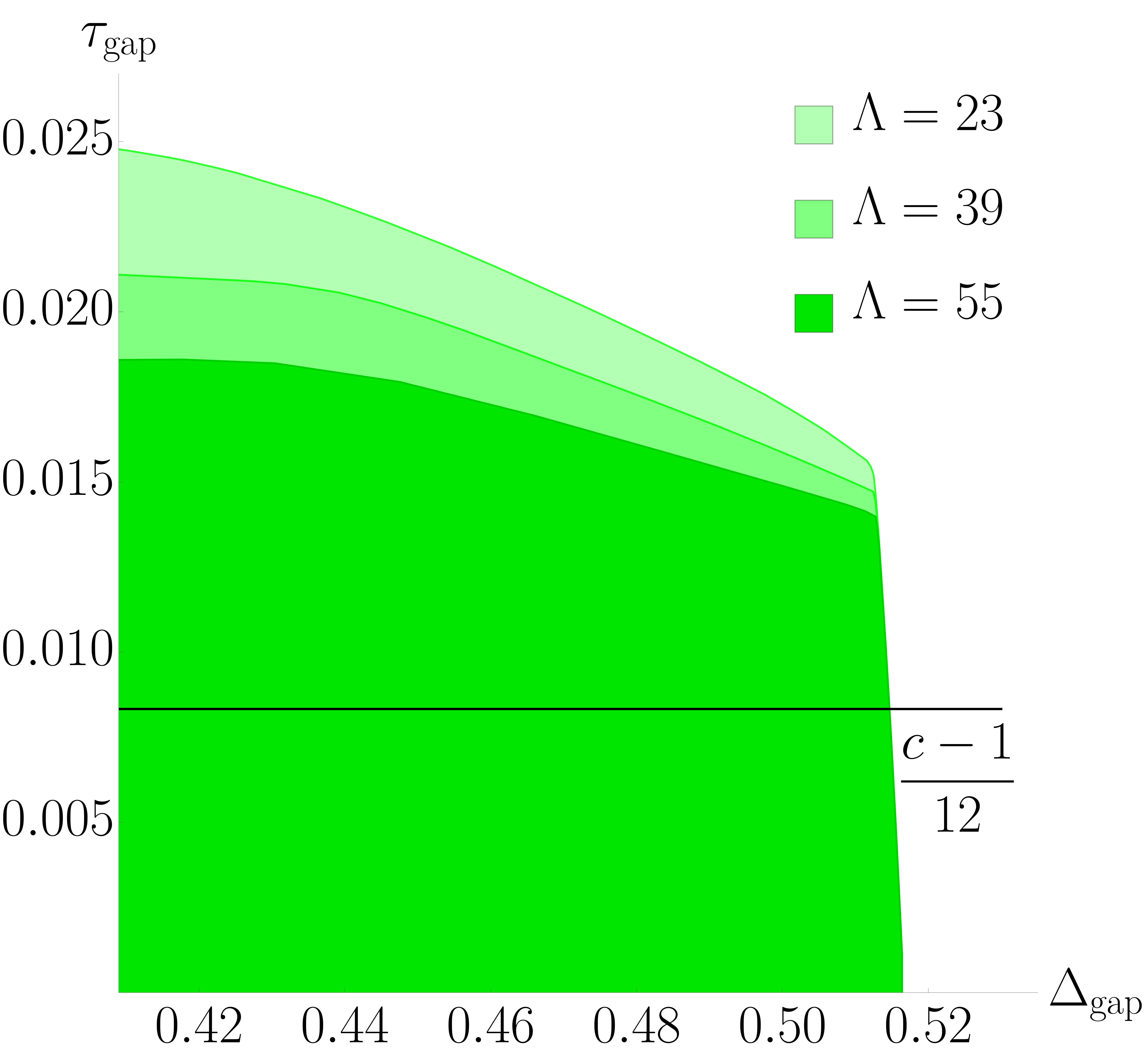}
	\caption{Allowed region at central charge $c=1.1$ under the scalar gap assumption, for increasing numbers of derivatives $\Lambda$ (different shades of green). The horizontal and vertical black lines are $\tau_{\text{gap}}=\frac{c-1}{12}$ and $\Delta_{\text{gap}}=\frac{c-1}{12}$ respectively. The red point is their intersection. In the rectangle between the axes and the red point the vacuumless solution associated to the compact boson is allowed, so by subsection \ref{subsec:numerics} no functional exists there at any $\Lambda$. The right plot is a zoom on the closing of the region, i.e. on boundary $C$ of figure \ref{fig:Generic_fixedC}, at $\Delta_{\text{gap}}=\frac{c+2}{6}$.}
	\label{fig:Generic_fixedC_differentNmax}
\end{figure*}

Figure \ref{fig:Generic_tGapvsC} suggests that, at the values of $\Lambda$ we can reach, the boundary of the allowed region is still moving, so we have also checked how the bounds of figure \ref{fig:Generic_fixedC} change with $\Lambda$ at every central charge. The behavior is the same in all cases and we show it in figure \ref{fig:Generic_fixedC_differentNmax} for $c=1.1$ and $\Lambda=23$, $39$ and $55$. The unbounded strip $A$ stays unbounded and its edge is expected to converge to $\Delta_{\rm gap}=\frac{c-1}{12}$, where Liouville ceases to be allowed. This is also confirmed by the spectra extracted at the edge of the strip, which resemble a discretized version of Liouville theory. Boundary $B$, instead, has not converged yet. The
sharp drop stays in place, but the plateau to its left descends markedly,
from about $0.07$ at $\Lambda=23$ to about $0.04$ at $\Lambda=55$, while the
tail at larger $\Delta_{\rm gap}$ descends more slowly. By the lightcone bound no unitary CFT has $\tau_{\rm gap}>\frac{c-1}{12}$, so as $\Lambda\to\infty$ boundary $B$ must end up at or below this line. Unlike the uniform-gap bound of subsection \ref{subsec:Numerical_implementation}, however, boundary $B$ lies at $\Delta_{\rm gap}>\frac{c-1}{12}$, where no vacuumless solution is allowed. Nothing therefore prevents it from descending below $\tau_{\rm gap}=\frac{c-1}{12}$, and some of its features may survive the limit.

Boundary $C$ behaves differently. It is the only part of the boundary that appears to have converged, since it does not move appreciably between $\Lambda=23$ and $\Lambda=55$, as can be seen from the zoom in the right plot, and meets the axis $\tau_{\rm gap}=0$ at $\Delta_{\rm gap}=\frac{c+2}{6}$. This behavior is surprising. If the MMS family were the only solution in this part of the plane, one would expect the maximal scalar gap to drop rapidly as soon as a small twist gap is switched on, since this excludes the currents of the MMS solutions. Instead, the twist gap can be increased while the scalar gap stays only slightly below $\frac{c+2}{6}$. Although we cannot be certain that this segment survives in the $\Lambda\to\infty$ limit, simple extrapolation suggests that it may stay in place while the region above $\tau_{\rm gap}=\frac{c-1}{12}$ disappears, which would leave a kink where the two meet. Any solution sitting along boundary $C$ for $\tau_{\rm gap}>0$, and in particular at such a putative kink, has a positive twist gap and cannot be a vacuumless solution of the form \eqref{eq:fake-form}, since these are excluded for $\Delta_{\rm gap}>\frac{c-1}{12}$. If it is not a finite-derivative artifact, this raises the question of what kind of solution sits there. A preliminary exploration of the spectra extracted along boundary $C$ and near the kink shows non-integer degeneracies varying smoothly with $\tau_{\rm gap}$, suggesting an unphysical family of solutions to the modular equations rather than an isolated CFT. One might still hope that, as happens for the MMS family at $c=1$ and $c=2$, varying the central charge along this family could hit a special point with integer degeneracies, which would be a candidate non-rational Virasoro CFT.

\subsubsection{Minimizing the partition function}\label{subsec:minimiseZ}

As remarked at the end of subsection \ref{subsec:numerics}, $\chi_0\bar\chi_0+\lambda Z_{\mathrm{nv}}$ solves the crossing equation up to a relative error of order $1/\lambda$, so in the numerics we can recognize a vacuumless solution by the fact that the extremal spectrum will have very large degeneracies (which will increase even further as the number of functional components, parametrized by $\Lambda$, becomes larger).

It is then natural to try to minimize the partition function at the self-dual point $\tau=i$, $\bar\tau=-i$ (where it is real and positive), since any lower bound that remains finite as $\Lambda \to \infty$ cannot be saturated by vacuumless solutions. Therefore, minimizing $Z(i, -i)$ provides another way to search for genuine compact non-rational Virasoro CFTs.

\begin{figure}[ht]
	\centering
	\includegraphics[width=0.52\textwidth]{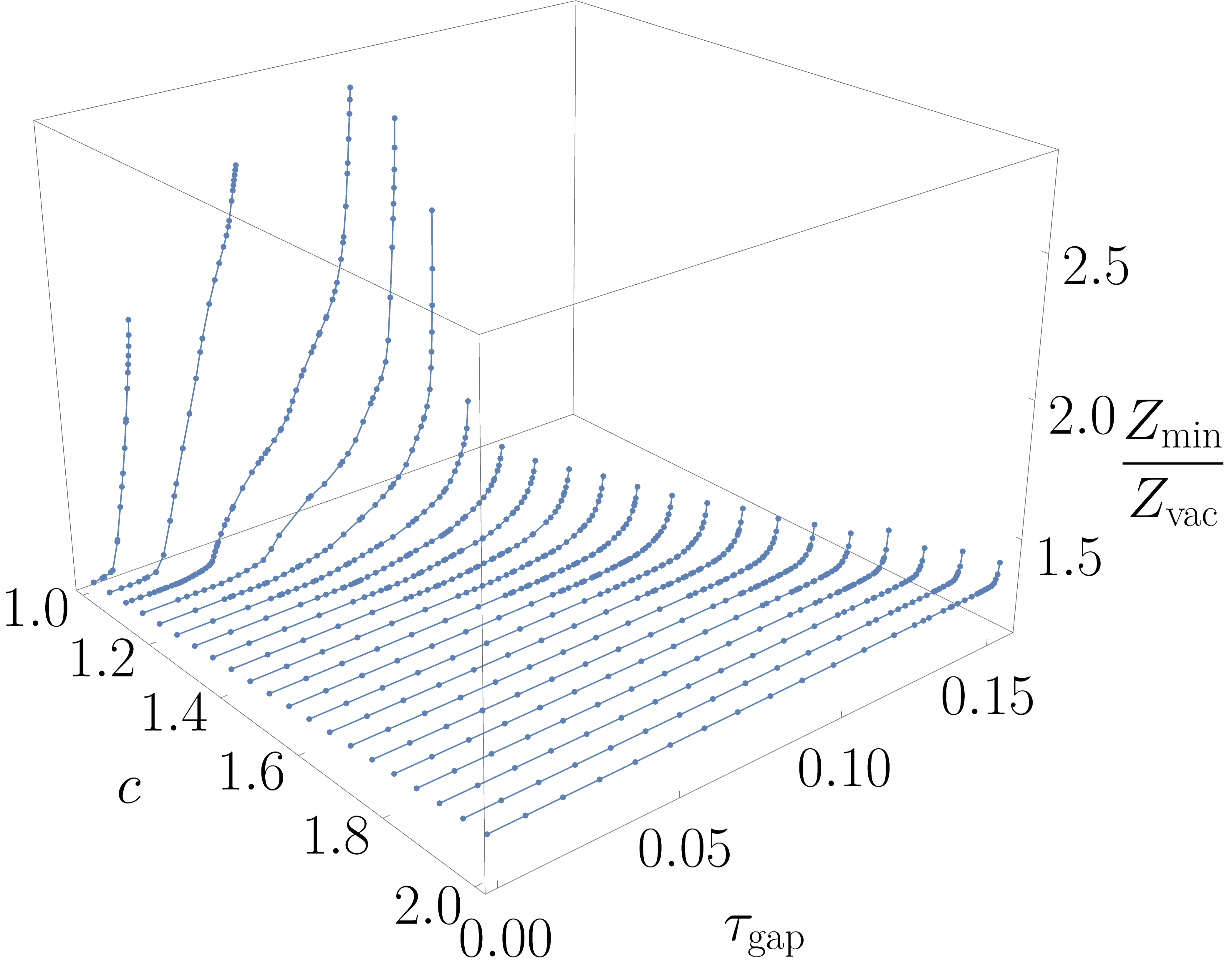}
	\hfill
	\includegraphics[width=0.43\textwidth]{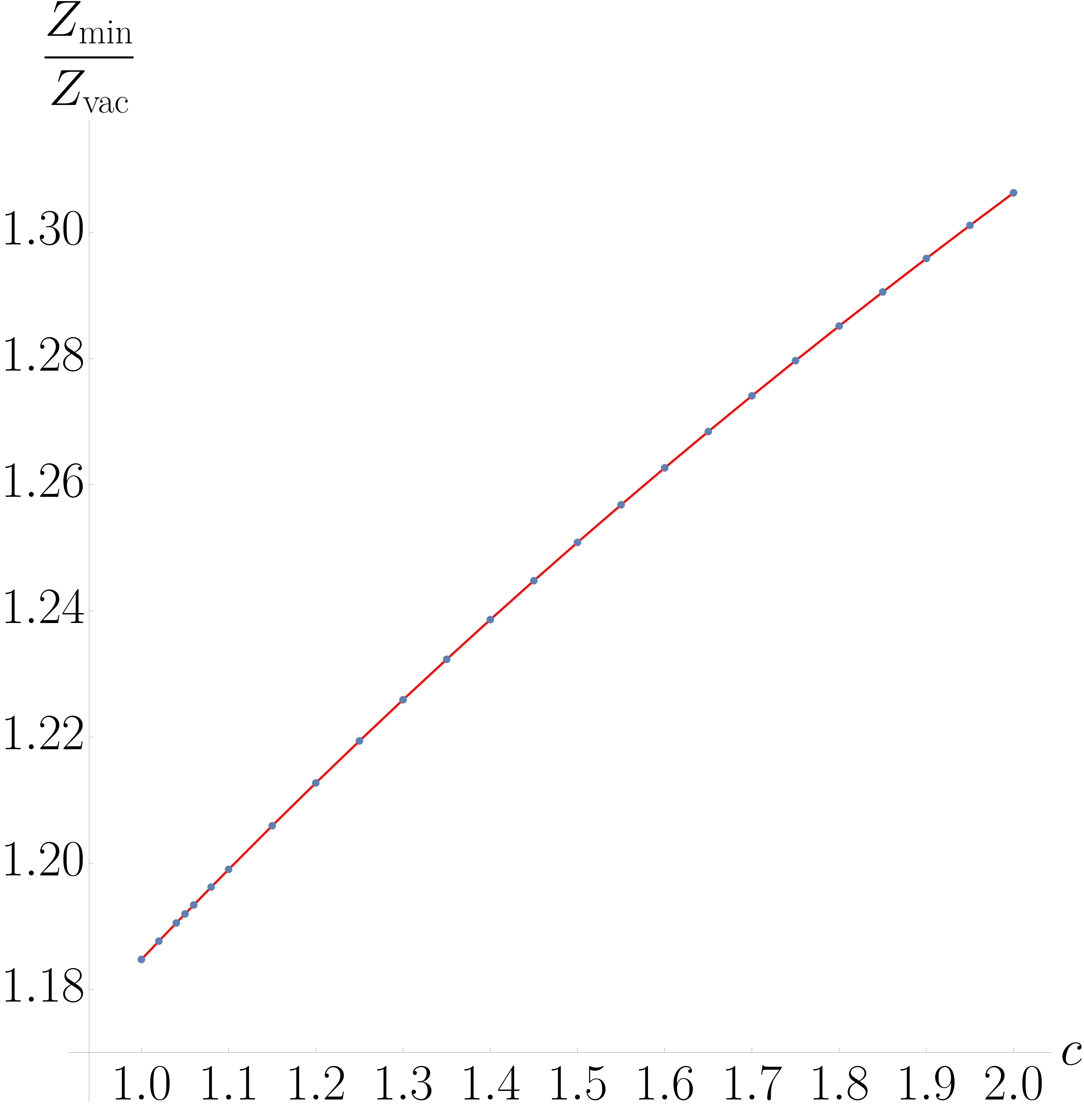}
    \caption{Left: lower bound on $Z(i,-i)/Z_{\rm vac}$ at $\Lambda=23$ as a function of $\tau_{\rm gap}$, for fixed values of $c$ with $1\le c\le 2$, across the allowed region of figure \ref{fig:Generic_tGapvsC}. Right: the same bound at
    	$\tau_{\rm gap}=0$ as a function of $c$ (blue points), which lies on top of the
    	value for the MMS family (red line), which interpolates between $SU(2)_1$ at $c=1$ and $SU(3)_1$ at $c=2$.}
	\label{fig:Zmin}
\end{figure}

Figure \ref{fig:Zmin} shows the lower bound $Z_{\min}$ on $Z(i,-i)$ we obtained at $\Lambda=23$ across the allowed region of figure \ref{fig:Generic_tGapvsC} for $1\le c\le 2$, normalized for convenience by the vacuum contribution $Z_{\rm vac}\colonequals \chi_0(i)\bar\chi_0(-i)$. In the left plot, as $\tau_{\rm gap}$ approaches from below the boundary of the allowed region of figure \ref{fig:Generic_tGapvsC}, which we call the feasibility boundary, $Z_{\min}/Z_{\rm vac}$ diverges sharply. This is expected, since at the boundary only one functional is left regardless of the objective, and the corresponding spectrum has non-vacuum degeneracies that diverge relative to the vacuum, as for a vacuumless solution. Away from the boundary, however, $Z_{\min}/Z_{\rm vac}$ stays finite, including in the entire region $\tau_{\rm gap}\le\frac{c-1}{12}$ where vacuumless solutions are allowed.

To see how $Z_{\min}/Z_{\rm vac}$ varies with the central charge in the smooth region away from the divergence, the right plot shows the slice at $\tau_{\rm gap}=0$ as an example, and the behavior is similar at other values of $\tau_{\rm gap}$ in this region. The curve is completely smooth across $1\le c\le 2$, with no kinks or other sharp features. Turning to $\tau_{\rm gap}>0$ in the left plot, we see that across a wide range of $\tau_{\rm gap}$ away from the feasibility boundary, $Z_{\min}/Z_{\rm vac}$ grows only very slowly and smoothly, appearing nearly flat on the vertical scale of the plot. 
Since each primary contributes to $Z(i,-i)$ with an exponentially decaying weight $e^{-2\pi\Delta}$, light states give the largest contributions, and the minimization pushes them to dimensions as high as possible. The weak dependence of $Z_{\min}/Z_{\rm vac}$ on $\tau_{\rm gap}$ therefore suggests that the lightest scalars are already well above $\tau_{\rm gap}$, close to their maximal allowed dimension, so that raising $\tau_{\rm gap}$ does not affect them. It would then mainly affect spinning operators.
 Extracting the extremal spectrum along several fixed-$c$ slices confirms this picture and identifies the solutions selected by the minimization. At $\tau_{\rm gap}=0$ it recovers the two-character MMS family of subsection \ref{subsec:scalargap}, which interpolates smoothly between $SU(2)_1$ at $c=1$ and $SU(3)_1$ at $c=2$.  This explains the featureless smoothness of the right plot of figure \ref{fig:Zmin}. As $\tau_{\rm gap}$ increases in the slowly growing regime, the low-lying dimensions and degeneracies deform smoothly away from the MMS solution, tracking the continuous family of solutions along boundary $C$ of subsection \ref{subsec:scalargap}. In particular, even though we only impose a small uniform gap $\tau_{\rm gap}$, the minimization automatically pushes the lightest scalar all the way up to boundary $C$, so adding a separate scalar gap below that boundary leaves the minimum unchanged.

Closer to the feasibility boundary, the fixed-$c$ curves in the left plot of figure \ref{fig:Zmin} do not rise smoothly all the way to the divergence, but instead develop kinks where the slope suddenly increases,  which are most visible at smaller central charges. Each kink marks a point where the smooth evolution along boundary $C$ breaks down, as new low-lying scalar operators switch on and the spectrum reorganizes markedly. This happens where boundary $C$ bends into boundary $B$ in figure \ref{fig:Generic_fixedC}. At $\Lambda=23$ these kinks all lie above the lightcone bound at $\tau_{\rm gap}=\frac{c-1}{12}$. A check at $c=1.1$ and $\Lambda=39$ shows that they move downward together with the feasibility boundary as $\Lambda$ increases.

Within the resolution of our scan in $c$, we see no qualitative change in the extremal spectrum around $c\approx 1.1$, where the uniform-gap bound of figure \ref{fig:Generic_tGapvsC} has its kink, although a finer study near the feasibility boundary would be needed to settle this. 

\section{Adding symmetries}\label{sec:symmetries}
In the previous section we used the numerical modular bootstrap to search for non-rational Virasoro CFTs without assuming any further symmetries. In this section we add a discrete symmetry to the set-up. This is natural for our purposes, since some promising candidates for non-rational Virasoro CFTs come with a symmetry, often a non-invertible one \cite{Antunes:2025huk}. Moreover, a symmetry constrains the spectrum further and can therefore strengthen the bounds.

In subsection \ref{subsec:modeq} we review how modular invariance is refined in the presence of a symmetry. In subsection \ref{subsec:numerics-sym} we describe the numerical implementation of the resulting modular equations, where the main difference with respect to section \ref{sec:Numerical modular bootstrap} is that the single functional is replaced by a vector of functionals, with one component for each equation \cite{Lin:2019kpn,Lin:2021udi,Lin:2023uvm}. We also compare the full system of equations with the reduced one used in \cite{Lin:2019kpn,Lin:2021udi}. In subsection \ref{subsec:fake-sym} we explain how vacuumless solutions enter these equations and show that they still cannot be excluded at any $\Lambda$. Finally, in subsection  \ref{subsec:scalargap-sym} we avoid them by refining the scalar gap, as in subsection \ref{subsec:scalargap}. With a symmetry the scalars appear in several sectors, so we have even more freedom, since the scalar gap can be imposed separately on different parts of the spectrum.


\subsection{Modular equations}\label{subsec:modeq}
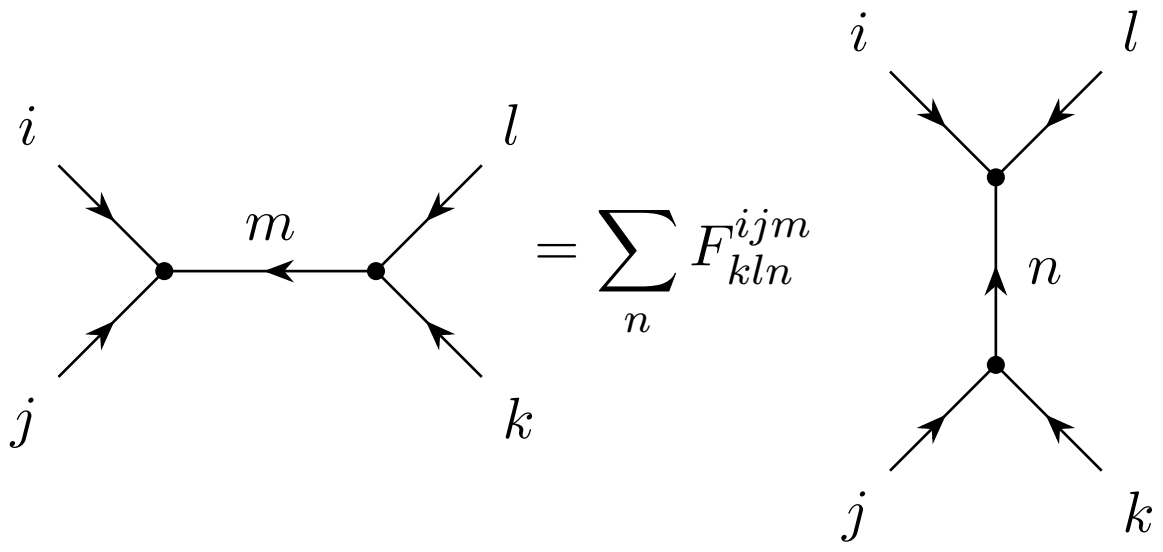
\begin{figure}[htbp]
	\centering
	\begin{tikzpicture}[x=1cm,y=1cm,
		strand/.style={line width=.5pt,postaction={decorate},
			decoration={markings,mark=at position .53 with {\arrow{Stealth[length=2mm]}}}}]
		\coordinate (L) at (-2.85,0);
		\coordinate (R) at (-1.45,0);
		\draw[strand] (-3.55,.70) node[above left] {$i$} -- (L);
		\draw[strand] (-3.55,-.70) node[below left] {$j$} -- (L);
		\draw[strand] (-.75,.70) node[above right] {$l$} -- (R);
		\draw[strand] (-.75,-.70) node[below right] {$k$} -- (R);
		\draw[strand] (R) -- node[midway,above=2pt] {$m$} (L);
		\fill (L) circle (1.7pt) (R) circle (1.7pt);
		\node at (.52,0) {$\displaystyle = \sum_n F^{ijm}_{kln}$};
		\coordinate (U) at (2.65,.62);
		\coordinate (D) at (2.65,-.62);
		\draw[strand] (1.95,1.32) node[above left] {$i$} -- (U);
		\draw[strand] (3.35,1.32) node[above right] {$l$} -- (U);
		\draw[strand] (1.95,-1.32) node[below left] {$j$} -- (D);
		\draw[strand] (3.35,-1.32) node[below right] {$k$} -- (D);
		\draw[strand] (D) -- node[midway,right=2pt] {$n$} (U);
		\fill (U) circle (1.7pt) (D) circle (1.7pt);
	\end{tikzpicture}
	\caption{The $F$-move relating the two fusion channels.}
	\label{fig:F-move}
\end{figure}

We consider a symmetry generated by topological lines, invertible or
not \cite{Chang:2018iay}, and we follow the conventions and the notation
of \cite{Ferragatta:2026ejs}, to which we refer for a detailed and pedagogical
introduction.\footnote{For other lecture notes, reviews and introductory discussions of (non-invertible) symmetries aimed at physicists, see for example \cite{Schafer-Nameki:2023jdn,Shao:2023gho,Lin:2022dhv,Bartsch:2023wvv,Aasen:2020jwb}.} Simple lines are denoted by $i,j,k,\dots$ and the trivial line by $1$. Graphically, the trivial line corresponds to no line at all. Two parallel lines fuse according to $i\times j=\sum_k N_{ij}^k\,k$, where $N_{ij}^k$ is the multiplicity of the simple line $k$.  For a group symmetry, for each $i$ and $j$ exactly one $N_{ij}^k$ equals $1$ and
all the others vanish, so the fusion rule reduces to group multiplication, $g\times h=gh$. Graphically, each allowed fusion channel corresponds to a trivalent junction at which $i$ and $j$ meet and continue as $k$.	Together, these topological lines and their junctions form a fusion category, which we denote by $\mathcal{C}$. Associativity of fusion is expressed graphically by the $F$-move in figure \ref{fig:F-move}. For fixed external lines $i,j,k,l$, it rewrites a pair of trivalent junctions connected by a line $m$ as a sum over the allowed internal lines $n$ in the other fusion channel, with coefficients $F^{ijm}_{kln}$, called $F$-symbols.

We consider the theory on a cylinder, where the vertical direction is the
Euclidean time and the horizontal one is the spatial circle. A line $i$ running along the time direction defines the twisted Hilbert space $\cH_i$, whose states correspond to the operators on which $i$ can end. In particular, $\cH_1\colonequals\cH$
is the ordinary Hilbert space of
section \ref{sec:Numerical modular bootstrap}, which we refer to as \emph{untwisted}. The symmetry acts on these Hilbert spaces
through networks of lines on the cylinder, the \emph{lasso maps} of
figure \ref{fig:lassos}(a),
\begin{equation}
	\cL^{jk}_{s\leftarrow i}:\ \cH_i\to\cH_s\,.
	\label{eq:lasso}
\end{equation}
In a lasso, a line $j$ wrapping the spatial circle joins the vertical line
through two trivalent junctions, with a line $k$ in between, and the
vertical line changes from $i$ to $s$. Since the network is topological, the
lasso commutes with the Virasoro algebra and preserves the weights
$(h,\bar h)$. We first focus on the case $s=i$ and we write $\cL^{jk}_i\colonequals \cL^{jk}_{i\leftarrow
	i}$. Some lassos are particularly simple, since the trivial line is no line at
all. $\cL^{11}_1$ is the empty cylinder, i.e. the identity on $\cH_1$,
figure \ref{fig:lassos}(b). $\cL^{jj}_1$ is the line $j$ wrapping the
spatial circle, i.e.\ the usual action of $j$ on $\cH_1$,
figure \ref{fig:lassos}(c). $\cL^{1i}_i\equalscolon\boldsymbol 1_i$ is the
vertical line $i$ alone, i.e.\ the identity on $\cH_i$,
figure \ref{fig:lassos}(d). Finally, $\cL^{i^*1}_i\equalscolon T_i$, where $i^*$ is the line $i$ with opposite orientation, is the line $i$ winding once around the cylinder,
figure \ref{fig:lassos}(e), which is the $2\pi$ rotation of the circle
and has eigenvalue $e^{2\pi i\ell}$ on a state of spin $\ell=h-\bar h$.

\begin{figure}[t]
	\centering
\begingroup
\tikzset{
	ln/.style={line width=0.45pt},
	back/.style={line width=0.45pt, gray!45, dash pattern=on 2.2pt off 1.6pt},
	arr/.style={decoration={markings,
			mark=at position #1 with {\arrow{Triangle[length=2mm,width=1.5mm]}}},
		postaction={decorate}},
	arr/.default=0.55,
	garr/.style={decoration={markings,
			mark=at position #1 with {\arrow[gray!45]{Triangle[length=2mm,width=1.5mm]}}},
		postaction={decorate}},
	garr/.default=0.5,
}
\newcommand{\cylinder}{%
	\draw[ln] (0,3) ellipse (1.5 and 0.42);
	\draw[ln] (-1.5,3) -- (-1.5,0);
	\draw[ln] (1.5,3) -- (1.5,0);
	\draw[ln] (-1.5,0) arc (180:360:1.5 and 0.42);
}
\begin{tikzpicture}[scale=0.72]
	\begin{scope}
		\cylinder
		\coordinate (A) at (0.35,0.72);
		\coordinate (B) at (-0.35,1.5);
		\draw[back,garr=0.68] (-1.5,1.5) .. controls (-0.6,1.68) and (0.6,1.35) .. (1.5,0.72);
		\draw[ln,arr=0.5] (0.24,-0.42) -- (A);
		\draw[ln,arr=0.5] (1.5,0.72) -- (A);
		\draw[ln,arr=0.55] (A) -- (B);
		\draw[ln,arr=0.6] (B) -- (-1.5,1.5);
		\draw[ln,arr=0.62] (B) -- (-0.24,2.58);
		\node at (0.02,0.05) {$i$};
		\node at (0.95,0.32) {$j$};
		\node at (-0.4,0.85) {$k$};
		\node at (-1.05,1.88) {$j$};
		\node at (0.12,2.15) {$s$};
		\node at (0,-1.3) {(a) $\cL^{jk}_{s\leftarrow i}$};
	\end{scope}
	\begin{scope}[shift={(4.2,0)}]
		\cylinder
		\node at (0,-1.3) {(b) $\cL^{11}_1$};
	\end{scope}
	\begin{scope}[shift={(8.4,0)}]
		\cylinder
		\draw[back,garr=0.5] (-1.5,1.5) arc (180:0:1.5 and 0.42);
		\draw[ln,arr=0.5] (1.5,1.5) arc (360:180:1.5 and 0.42);
		\node at (0.1,0.72) {$j$};
		\node at (0,-1.3) {(c) $\cL^{jj}_1$};
	\end{scope}
	\begin{scope}[shift={(12.6,0)}]
		\cylinder
		\draw[ln,arr=0.5] (0,-0.42) -- (0,2.58);
		\node at (0.35,1.3) {$i$};
		\node at (0,-1.3) {(d) $\cL^{1i}_i=\boldsymbol 1_i$};
	\end{scope}
	\begin{scope}[shift={(16.8,0)}]
		\cylinder
		\draw[back,garr=0.55] (1.5,0.75) .. controls (0.6,1.35) and (-0.6,1.68) .. (-1.5,1.5);
		\draw[ln,arr=0.4] (0,-0.42) to[out=80,in=185] (1.5,0.75);
		\draw[ln,arr=0.6] (-1.5,1.5) to[out=-5,in=-100] (0,2.58);
		\node at (-0.3,0.25) {$i$};
		\node at (0.35,2.2) {$i$};
		\node at (0,-1.3) {(e) $\cL^{i^*1}_i=T_i$};
	\end{scope}
\end{tikzpicture}
\endgroup
	\caption{Lasso maps on the cylinder, with time running upward. (a) The lasso
		$\cL^{jk}_{s\leftarrow i}:\cH_i\to\cH_s$. (b) $\cL^{11}_1$, the
		identity on $\cH_1$: the trivial line is no line at all. (c)
		$\cL^{jj}_1$, the line $j$ acting on $\cH_1$. (d)
		$\cL^{1i}_i=\boldsymbol 1_i$, the identity on the twisted Hilbert space
		$\cH_i$. (e) $\cL^{i^*1}_i=T_i$, the $2\pi$ rotation on $\cH_i$.}
	\label{fig:lassos}
\end{figure}

\begin{figure}[t]
	\centering
\begingroup
\tikzset{
	ln/.style={line width=0.45pt},
	back/.style={line width=0.45pt, gray!45, dash pattern=on 2.2pt off 1.6pt},
	arr/.style={decoration={markings,
			mark=at position #1 with {\arrow{Triangle[length=2mm,width=1.5mm]}}},
		postaction={decorate}},
	arr/.default=0.55,
	garr/.style={decoration={markings,
			mark=at position #1 with {\arrow[gray!45]{Triangle[length=2mm,width=1.5mm]}}},
		postaction={decorate}},
	garr/.default=0.5,
}
\newcommand{\cylinder}{%
	\draw[ln] (0,3) ellipse (1.5 and 0.42);
	\draw[ln] (-1.5,3) -- (-1.5,0);
	\draw[ln] (1.5,3) -- (1.5,0);
	\draw[ln] (-1.5,0) arc (180:360:1.5 and 0.42);
}
\newcommand{\lassoZ}{%
	\cylinder
	\coordinate (A) at (0.35,0.72);
	\coordinate (B) at (-0.35,1.5);
	\draw[back,garr=0.68] (-1.5,1.5) .. controls (-0.6,1.68) and (0.6,1.35) .. (1.5,0.72);
	\draw[ln,arr=0.5] (0.24,-0.42) -- (A);
	\draw[ln,arr=0.5] (1.5,0.72) -- (A);
	\draw[ln,arr=0.55] (A) -- (B);
	\draw[ln,arr=0.6] (B) -- (-1.5,1.5);
	\draw[ln,arr=0.62] (B) -- (-0.24,2.58);
	\node at (0.02,0.05) {$i$};
	\node at (0.95,0.32) {$j$};
	\node at (-0.4,0.85) {$k$};
	\node at (-1.05,1.88) {$j$};
	\node at (0.12,2.15) {$i$};
}
\begin{tikzpicture}[scale=0.72]
	\begin{scope}
		\lassoZ
	\end{scope}
	\draw[->,line width=0.6pt] (2.2,1.5) -- (3.8,1.5) node[midway,above] {\large $S$};
	\begin{scope}[shift={(6,0)}]
		\cylinder
		\coordinate (A) at (-0.35,0.72);
		\coordinate (B) at (0.35,1.5);
		\draw[back,garr=0.6] (1.5,1.5) .. controls (0.7,0.7) and (-0.5,0.3) .. (-1.5,0.72);
		\draw[ln,arr=0.5] (-0.24,-0.42) -- (A);
		\draw[ln,arr=0.5] (-1.5,0.72) -- (A);
		\draw[ln,arr=0.55] (A) -- (B);
		\draw[ln,arr=0.6] (B) -- (1.5,1.5);
		\draw[ln,arr=0.62] (B) -- (0.24,2.58);
		\node at (0.1,0.05) {$j$};
		\node at (-1.05,1.1) {$i$};
		\node at (-0.42,1.35) {$k$};
		\node at (1.05,1.88) {$i$};
		\node at (-0.14,2.15) {$j$};
	\end{scope}
	\begin{scope}[shift={(0,-4.7)}]
		\lassoZ
	\end{scope}
	\draw[->,line width=0.6pt] (2.2,-3.2) -- (3.8,-3.2) node[midway,above] {\large $T$};
	\begin{scope}[shift={(6,-4.7)}]
		\cylinder
		\coordinate (A) at (0.44,0.47);
		\coordinate (B) at (0.0,1.18);
		\draw[back,garr=0.6] (-1.5,1.12) .. controls (-0.5,1.3) and (0.6,1.0) .. (1.5,0.21);
		\draw[back,garr=0.55] (1.5,1.98) .. controls (0.5,2.2) and (-0.5,2.35) .. (-1.5,2.2);
		\draw[ln,arr=0.6] (-0.2,-0.42) -- (A);
		\draw[ln,arr=0.5] (1.5,0.21) -- (A);
		\draw[ln,arr=0.55] (A) -- (B);
		\draw[ln,arr=0.6] (B) .. controls (-0.5,1.05) and (-1.0,1.05) .. (-1.5,1.12);
		\draw[ln,arr=0.6] (B) .. controls (0.6,1.35) and (1.1,1.6) .. (1.5,1.98);
		\draw[ln,arr=0.45] (-1.5,2.2) .. controls (-0.8,2.28) and (-0.45,2.35) .. (-0.45,2.6);
		\node at (-0.38,0.12) {$i$};
		\node at (0.75,0.05) {$j$};
		\node at (-0.14,0.6) {$k$};
		\node at (-0.8,0.7) {$j$};
		\node at (0.5,1.82) {$i$};
		\node at (-0.9,1.86) {$i$};
	\end{scope}
\end{tikzpicture}
\endgroup
	\caption{Action of the modular transformations on the torus partition
		function $Z_i^{jk}$, from~\cite{Ferragatta:2026ejs}. The $S$-transformation
		exchanges the two cycles of the torus, so that $j$ runs along the time
		direction. The $T$-transformation makes the vertical line wind once around
		the spatial circle.}
	\label{fig:ST}
\end{figure}
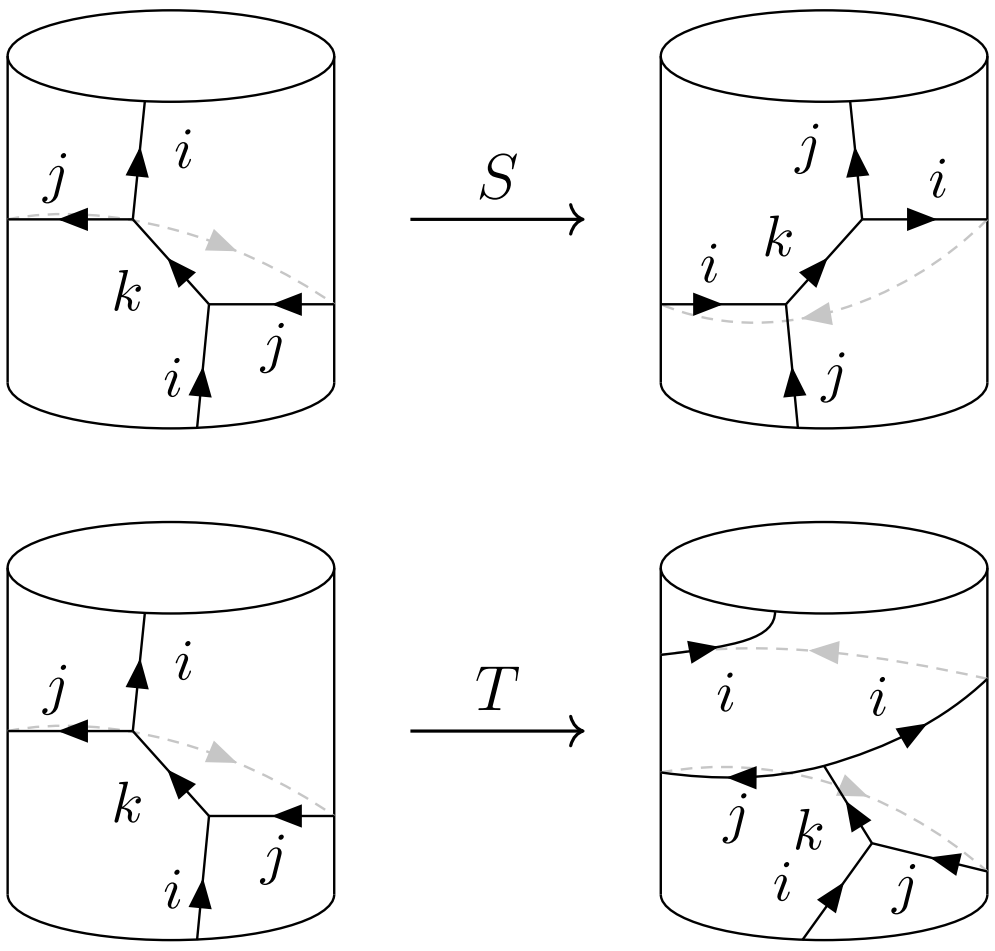

Identifying the two ends of the cylinder gives a torus, and the trace over $\cH_i$ with a lasso inserted gives the twisted partition function
\begin{equation}
	Z_i^{jk}(\tau,\bar\tau)=\operatorname{Tr}_{\cH_i}\cL^{jk}_i\,
	e^{2\pi i\tau\left(L_0-\frac{c}{24}\right)}
	e^{-2\pi i\bar\tau\left(\bar L_0-\frac{c}{24}\right)}\,.
	\label{eq:Z-lasso}
\end{equation}
In particular, $Z_1^{11}=Z$ is the partition function of
section~\ref{sec:Numerical modular bootstrap}, $Z_1^{jj}$ is the trace over $\cH_1$ with
the action of $j$, and $Z_i^{1i}$ is the partition function of the twisted
Hilbert space $\cH_i$. The modular transformations act on these pictures
geometrically, as shown in figure \ref{fig:ST}. The $S$-transformation
exchanges the two cycles of the torus, so that a line that wraps the spatial circle becomes a line that runs along the time direction. 
The $T$-transformation makes
the vertical line wind once around the spatial circle, i.e. it inserts the
rotation $T_i$, and acts on each Hilbert space as $e^{2\pi i\ell}$.  Applying $F$-moves to the transformed networks in figure \ref{fig:ST} brings them back to the lasso form used in \eqref{eq:Z-lasso}. Each transformed partition function is therefore a linear combination of the $Z_i^{jk}$, so these partition functions close under modular transformations. 

However, the partition functions $Z_i^{jk}$ cannot be used directly in the linear
problem of section~\ref{sec:Numerical modular bootstrap}: since the eigenvalues of the lassos are in general not positive, and can even be complex, $Z_i^{jk}$ is not a sum of characters with
non-negative integer coefficients. We therefore decompose each Hilbert space into the
subspaces on which the lassos act irreducibly. To identify these subspaces, we first consider how lassos compose. Composing $\cL^{jk}_{s\leftarrow i}$ with $\cL^{j'k'}_{i'\leftarrow s}$ amounts to stacking the second cylinder on top of the first. Fusing the two lines that wrap the spatial circle and applying $F$-moves to the junctions expresses the product as a linear combination of single lassos $\cL^{mn}_{i'\leftarrow i}$. All the lassos $\cL^{jk}_{s\leftarrow i}$ therefore form an algebra, the \emph{tube algebra}. The lassos $\cL^{jk}_i$ from $\cH_i$ to itself act within each Hilbert space and their irreducible representations divide $\cH_i$ into \emph{sectors}. We label these irreps by $(\Gamma)$ and denote by $\hat P_i^{(\Gamma)}$ the projector on the sector $\cH_i^{(\Gamma)}$. Each projector is a linear combination of lassos. 
For a group $G$, the sectors of $\cH_1$ are the usual charge sectors,
labeled by the irreducible representations of $G$. More generally, for a non-anomalous $G$, the lassos acting on
$\cH_g$ correspond to the elements of the centralizer of $g$, and the sectors of $\cH_g$ are labeled by its irreducible representations. Each
sector has its own partition function and in the untwisted Hilbert space we label
by $(1)$ the sector which contains the
vacuum. For a non-rational Virasoro CFT all the other states have
$h,\bar h>0$, so that
\begin{align}
	Z_i^{(\Gamma)}(\tau,\bar\tau)
	&\colonequals\operatorname{Tr}_{\cH_i}\hat P_i^{(\Gamma)}\,
	e^{2\pi i\tau\left(L_0-\frac{c}{24}\right)}
	e^{-2\pi i\bar\tau\left(\bar L_0-\frac{c}{24}\right)} \nonumber\\
	&=\delta_{i,1}\,\delta_{\Gamma,1}\,\chi_0(\tau)\bar\chi_0(\bar\tau)
	+\sum_{h,\bar h>0} n^{(\Gamma)}_{i;h,\bar h}\,
	\chi_h(\tau)\bar\chi_{\bar h}(\bar\tau)\,,
	\label{eq:Z-sector-characters}
\end{align}
where $n^{(\Gamma)}_{i;h,\bar h}\in\mathbb N$ counts
the Virasoro primaries of weights $(h,\bar h)$ in the sector $(\Gamma)$ of $\cH_i$. They refine the
degeneracies of \eqref{eq:Z-characters}, since
$n_{h,\bar h}=\sum\limits_{\Gamma} n^{(\Gamma)}_{1;h,\bar h}$.

The lassos $\cL^{jk}_{s\leftarrow i}$ with $s\neq i$ instead map one Hilbert space into another. If such a lasso maps the sector $\cH_i^{(\Gamma)}$ invertibly onto
$\cH_s^{(\Gamma')}$, the two sectors have the same spectrum and
$Z_i^{(\Gamma)}=Z_s^{(\Gamma')}$. For a group this is the familiar statement that $\cH_g$ and $\cH_{h^{-1}gh}$ are isomorphic and have identical decompositions into sectors. For non-invertible lines it
can instead happen that only one sector of $\cH_i$ is identified with one
sector of $\cH_s$. More generally, lassos can map between sectors carrying irreducible representations of different dimensions. 

The sectors of all the Hilbert spaces, and the identifications between them, are
organized by the so-called Drinfeld center $\mathcal{Z}(\mathcal{C})$ of the fusion
category. It is a fusion category of itself, whose simple objects are in one-to-one correspondence with the independent sectors $\cH_i^{(\Gamma)}$. The fusion rules of the Drinfeld center are not needed at the level of the modular bootstrap, but will be important for correlation functions of the twisted sector operators.

We collect the independent $Z_i^{(\Gamma)}$ into a vector
$\vec Z$ with $N$ entries. In terms of the sectors, the modular transformations take a simple form. The
rotation $T_i$ commutes with all the lassos acting on $\cH_i$, so it acts in
each sector as a single phase. The $T$-transformation is therefore diagonal on
$\vec Z$ and each sector has its own spin selection rule
$\ell\in\mathbb Z+\ell_i^{(\Gamma)}$. In particular, in the untwisted sectors all spins are
integers, i.e. $\ell_1^{(\Gamma)} =0$, while in the twisted ones they can be fractional. The
$S$-transformation instead mixes the sectors. Since each $Z_i^{(\Gamma)}$ is a linear
combination of the $Z_i^{jk}$ and vice versa\footnote{This second statement is non-trivial and follows from the properties of the tube algebra, see for example the lecture notes \cite{etingof2009introduction} on the
		representation theory of finite-dimensional algebras.}, and the $S$-transformation maps
the $Z_i^{jk}$ into linear combinations of themselves, in the variable $z$ of
section~\ref{sec:Numerical modular bootstrap} this becomes
\begin{equation}\label{eq:S-general}
	\vec Z(-z,-\bar z)=S\,\vec Z(z,\bar z)\,,
\end{equation}
with $S$ a constant $N\times N$ matrix, obeying $S^2 =1$.

\paragraph{$\mathbb Z_2$ symmetry.}
For $\mathbb Z_2=\{1,g\}$ there are two Hilbert spaces, $\cH_1$ and $\cH_g$,
and on each of them two lassos. On $\cH_1$ they are the identity $\boldsymbol 1_1 \colonequals \cL^{11}_1$
and the line $g$ wrapping the circle, $\cL^{gg}_1$. On $\cH_g$ they are the
identity $\boldsymbol 1_g \colonequals \cL^{1g}_g$ and the rotation $T_g=\cL^{g1}_g$: since $g\times g=1$,
the line $k$ between the two junctions can only be the trivial one. Each
Hilbert space splits into two sectors associated to the irreps $(\pm)$ of $\mathbb{Z}_2$. The projectors are $\hat P_1^{(\pm)}=\frac12(\boldsymbol 1_1\pm\cL^{gg}_1)$ and
$\hat P_g^{(\pm)}=\frac12(\boldsymbol 1_g\pm\cL^{g1}_g)$. The corresponding partition functions
are \cite{Lin:2019kpn,Chang:2018iay}
\begin{equation}
	Z_1^{(\pm)}=\tfrac12\big(Z\pm Z_1^{gg}\big)\,,\qquad
	Z_g^{(\pm)}=\tfrac12\big(Z_g^{1g}\pm Z_g^{g1}\big)\,,
	\label{eq:Z2-sectors}
\end{equation}
where $Z$ is the standard partition function with no line inserted.
For a group no junctions have to be resolved and the $S$-transformation of
figure~\ref{fig:ST} simply exchanges the lines along the two cycles. This gives
\begin{equation}
	Z \ \overset{S}{\longleftrightarrow}\ Z \,,\qquad
	Z_1^{gg}\ \overset{S}{\longleftrightarrow}\ Z_g^{1g}\,,\qquad
	Z_g^{g1}\ \overset{S}{\longleftrightarrow}\ Z_g^{g1}\,,
	\label{eq:Z2-S-lassos}
\end{equation}
where the last relation holds for a non-anomalous $\mathbb Z_2$. Using
\eqref{eq:Z2-sectors}, for $\vec Z=\big(Z_1^{(+)},Z_1^{(-)},Z_g^{(+)},Z_g^{(-)}\big)$
we obtain
\begin{equation}
	\vec Z(-z,-\bar z)=\frac12
	\begin{pmatrix}
		1 & 1 & 1 & 1\\
		1 & 1 & -1 & -1\\
		1 & -1 & 1 & -1\\
		1 & -1 & -1 & 1
	\end{pmatrix}
	\vec Z(z,\bar z)\,.
	\label{eq:S-Z2}
\end{equation}
By $T$-transformation we can instead see that the sectors of $\cH_g$ are defined by $T_g=\pm1$. The spins are
$\ell\in\mathbb Z$ in $Z_1^{(\pm)}$ and $Z_g^{(+)}$, and $\ell\in\mathbb
Z+\frac12$ in $Z_g^{(-)}$: the twisted Hilbert space contains both bosons and
fermions, and scalars can only appear in the first three sectors. Unlike \cite{Lin:2019kpn}, we consider only the non-anomalous case. For an anomalous $\mathbb Z_2$, the spins in $\cH_g$ would obey $\ell\in\mathbb Z\pm\tfrac14$.

\paragraph{Fibonacci category.}
For the Fibonacci category, the only non-trivial line is $W$, with fusion rule
$W\times W=1+W$.\footnote{In \cite{Ferragatta:2026ejs} this
	line is called $\tau$. We call it $W$ to avoid confusion with the modular
	parameter and with the twist.}
There are two Hilbert spaces, $\cH_1$ and $\cH_W$. On $\cH_1$ the lassos are the identity
$\cL^{11}_1$ and the line $W$ wrapping the circle, $\cL^{WW}_1$. Their product
is just the fusion rule, $\cL^{WW}_1\cL^{WW}_1=\cL^{11}_1+\cL^{WW}_1$, so
$\cL^{WW}_1$ has eigenvalue $\xi$ or $-1/\xi$, where $\xi \colonequals \frac{1 + \sqrt{5}}{2}$. This defines two sectors, with associated partition functions
\begin{equation}
	Z_1^{(1)}=\frac{1}{1+\xi^2}\big(Z_1^{11}+\xi Z_1^{WW}\big) \,, \qquad
	Z_1^{(2)}=\frac{1}{1+\xi^{-2}}\big(Z_1^{11}-\xi^{-1}Z_1^{WW}\big) \,.
\end{equation}
On $\cH_W$ there are instead
three lassos: the identity $\cL^{1W}_W$, the rotation $T_W=\cL^{W1}_W$, and
$\cL^{WW}_W$, in which all the lines of figure~\ref{fig:lassos}(a) are $W$.
Compared to a group there is one more lasso, because $W\times W=1+W$ and the
line $k$ between the two junctions can be either $1$ or $W$. These three
lassos have three irreducible representations on $\cH_W$, i.e.\ three
sectors $(1)$, $(2)$ and $(3)$, on which $T_W=1$, $e^{4\pi i/5}$ and
$e^{-4\pi i/5}$, with spins $\ell\in\mathbb Z$, $\mathbb Z+\frac25$ and
$\mathbb Z-\frac25$. The projectors $\hat P_W^{(\Gamma)}$, and therefore the
$Z_W^{(\Gamma)}$, are linear combinations of the three lassos and of the
corresponding $Z_W^{jk}$, given for example in \cite[eq.~(2.24)]{Ferragatta:2026ejs}.
Finally, the lassos $\cL^{WW}_{W\leftarrow1}$ and $\cL^{WW}_{1\leftarrow W}$
map between the two Hilbert spaces. They vanish on all sectors except
$\cH_1^{(2)}$ and $\cH_W^{(1)}$, and between these two they are, up to
normalization, inverse to each other. Therefore $Z_1^{(2)}=Z_W^{(1)}$: unlike
for a group, only one sector of each Hilbert space is identified, not entire Hilbert spaces. Four independent partition functions remain,
$\vec Z=\big(Z_1^{(1)},Z_1^{(2)},Z_W^{(2)},Z_W^{(3)}\big)$, with spins
$\ell\in\mathbb Z+\{0,0,\frac25,-\frac25\}$. Expressing them in terms of the
$Z_i^{jk}$, and using the $S$-transformation of the latter, one
finds \cite{Lin:2022dhv}
\begin{equation}
	\vec Z(-z,-\bar z)=\frac{1}{1+\xi^2}
	\begin{pmatrix}
		1 & \xi^2 & \xi & \xi\\
		\xi^2 & 1 & -\xi & -\xi\\
		\xi & -\xi & -1 & \xi^2\\
		\xi & -\xi & \xi^2 & -1
	\end{pmatrix}
	\vec Z(z,\bar z)\,.
	\label{eq:S-Fib}
\end{equation}
For instance, the first row follows from $Z_1^{(1)}$ above: under $S$,
$Z_1^{11}$ is invariant and  $Z_1^{WW}$ becomes
the partition function $Z_W^{1W}$ of the whole twisted Hilbert space, which is
$Z_W^{(1)}+Z_W^{(2)}+Z_W^{(3)}$. Using $Z_W^{(1)}=Z_1^{(2)}$, $Z_1^{11}=Z_1^{(1)}+Z_1^{(2)}$
and $1+\xi=\xi^2$ one recovers the first row of \eqref{eq:S-Fib}.

\subsection{Numerical implementation}\label{subsec:numerics-sym}
We now turn the modular equations \eqref{eq:S-general} into a linear programming problem, as in subsection \ref{subsec:Numerical_implementation}. Taking the parts of \eqref{eq:S-general} even and odd under the $S$-transformation, we obtain
\begin{equation}\label{eq:S-pm}
	(\mathbb{1}\mp S)\left[\vec{Z}(z,\bar z)\pm\vec{Z}(-z,-\bar z)\right]=0\,.
\end{equation}
We multiply both by the $S$-invariant prefactor $|\tau|^{\frac12}|\eta(\tau)|^2$ of \eqref{eq:Ztilde}, which is the same for all sectors. To write them in components, we label the entries of $\vec Z$, i.e.\ the independent sectors $Z_i^{(\Gamma)}$, by a single index $\mu=1,\dots,N$, with $\mu=1$ for the sector $Z_1^{(1)}$ of the vacuum, and we write $n^\mu_{\Delta,\ell}$ for the degeneracies $n^{(\Gamma)}_{i;h,\bar h}$ of that sector, with $\Delta=h+\bar h$ and $\ell=h-\bar h$. Using the decomposition \eqref{eq:Z-sector-characters} and the functions \eqref{eq:F-def}, the equations become
\begin{equation}\label{eq:S-pm-F}
	\sum_{\mu=1}^N(\mathbb{1}\mp S)_{\nu\mu}\Big[\delta_{\mu,1}\,\mathcal{F}^\pm_{0,0}+\sum_{\Delta > |\ell|} n^{\mu}_{\Delta,\ell}\,\mathcal{F}^\pm_{\Delta,\ell}\Big]=0\,,\qquad \nu=1,\dots,N\,.
\end{equation}
Since $S^2=\mathbb{1}$, only $N$ of these $2N$ equations are independent. We keep $N_-$ linearly independent combinations of rows of $\mathbb{1}-S$ and $N_+$ of $\mathbb{1}+S$, with $N_-+N_+=N$, and collect them, in this order, into an $N\times N$ matrix $\tilde S$. The modular equations then read
\begin{equation}\label{eq:crossing-sym}
	\vec V^{\,1}_{0,0}+\sum_{\mu=1}^N\,\sum_{\Delta > |\ell|} n^{\mu}_{\Delta,\ell}\,\vec V^{\,\mu}_{\Delta,\ell}=0\,,\qquad
	\vec V^{\,\mu}_{\Delta,\ell}\colonequals\begin{pmatrix}
		\tilde S_{1\mu}\,\mathcal{F}^+_{\Delta,\ell}\\
		\vdots\\
		\tilde S_{N_-\mu}\,\mathcal{F}^+_{\Delta,\ell}\\
		\tilde S_{N_-+1,\mu}\,\mathcal{F}^-_{\Delta,\ell}\\
		\vdots\\
		\tilde S_{N\mu}\,\mathcal{F}^-_{\Delta,\ell}
	\end{pmatrix}\,,
\end{equation}
where $\vec V^{\,1}_{0,0}$ is the contribution of the vacuum. In the case without symmetry of section \ref{sec:Numerical modular bootstrap}, the matrix $S$ is trivially $1$, so that $N_-=0$, and \eqref{eq:crossing-sym} reduces to \eqref{eq:modular crossing}. For $\mathbb{Z}_2$, $S$ has three eigenvalues $+1$ and one $-1$, and for $\vec Z=\big(Z_1^{(+)},Z_1^{(-)},Z_g^{(+)},Z_g^{(-)}\big)$ we take
\begin{equation}\label{eq:Stilde-Z2}
	\tilde S_{\mathbb{Z}_2}=\frac12\begin{pmatrix}
	-1 & 1 & 1 & 1 \\
	\hdashline[2pt/1.5pt]
		3 & 1 & 1 & 1 \\
		1 & 3 & -1 & -1 \\
		1 & -1 & 3 & -1 \\
	\end{pmatrix}\,,
\end{equation}
whose first row acts on $\mathcal{F}^+$ and the other three on $\mathcal{F}^-$, as indicated by the dotted line. For the Fibonacci category, $S$ has two eigenvalues $+1$ and two $-1$, and for $\vec Z=\big(Z_1^{(1)},Z_1^{(2)},Z_W^{(2)},Z_W^{(3)}\big)$ we take
\begin{equation}\label{eq:Stilde-Fib}
	\tilde S_{\rm Fib}=\begin{pmatrix}
		-\xi^2 & \xi^2 & \xi & \xi \\
		0 & 0 & 1 & -1 \\
		\hdashline[2pt/1.5pt]
		2+\xi^2 & \xi^2 & \xi & \xi \\
		\xi^2 & 2+\xi^2 & -\xi & -\xi \\
	\end{pmatrix}\,,
\end{equation}
whose first two rows act on $\mathcal{F}^+$ and the last two on $\mathcal{F}^-$.

A spectrum is then excluded if there exists a vector of functionals $\vec\alpha=(\alpha^1,\dots,\alpha^N)$ such that
\begin{equation}\label{eq:functional-sym}
\begin{aligned}
	&\vec\alpha\cdot\vec V^{\,1}_{0,0}>0\,, \qquad \text{and} \\
	&\vec\alpha\cdot\vec V^{\,\mu}_{\Delta,\ell}\geq 0\,, \qquad \forall\,(\Delta,\ell)\in\mathcal{S}_{\mu}\,,\quad \mu=1,\dots,N\,,
\end{aligned}
\end{equation}
where $\vec\alpha\cdot\vec V=\sum_\nu\alpha^\nu\big[(\vec V)_\nu\big]$ and $\mathcal{S}_{\mu}$ is the assumed spectrum of the $\mu$-th sector. Each component is a combination of derivatives as in \eqref{eq:functional-derivatives}. Since only derivatives with $m+n$ even act non-trivially on $\mathcal{F}^+$, and only those with $m+n$ odd on $\mathcal{F}^-$, we take
\begin{equation}\label{eq:functional-sym-derivatives}
	\alpha^\nu[\mathcal{F}]=\sum_{m+n\leq\Lambda} a^{(\nu)}_{mn}\,\partial_z^m\partial_{\bar z}^n\mathcal{F}\big|_{z=\bar z=0}\,,\qquad
	m+n\ \text{is}\ \begin{cases}
		\text{even} & \text{for } \nu=1,\dots,N_-\,,\\
		\text{odd} & \text{for } \nu=N_-+1,\dots,N\,.
	\end{cases}
\end{equation} 
Unlike in section \ref{sec:Numerical modular bootstrap}, positivity is now imposed separately in each sector, and only on the spins allowed there by the $T$-transformation, i.e. $\ell\in\mathbb{Z}$ in all sectors of $\mathbb{Z}_2$ except $Z_g^{(-)}$, where $\ell\in\mathbb{Z}+\frac12$, and $\ell\in\mathbb{Z}+\{0,0,\frac25,-\frac25\}$ for the four sectors of Fibonacci. As in section \ref{sec:Numerical modular bootstrap}, since all the gap
assumptions we impose below are invariant under parity, we can restrict to non-negative spins
without changing the bounds. For Fibonacci this
requires some care, since parity exchanges the two sectors with
$\ell\in\mathbb{Z}\pm\frac25$. We explain how this is done in each set-up in
appendix \ref{app:spin-sym}.

\begin{figure}[h]
	\centering
	\includegraphics[width=0.5\textwidth]{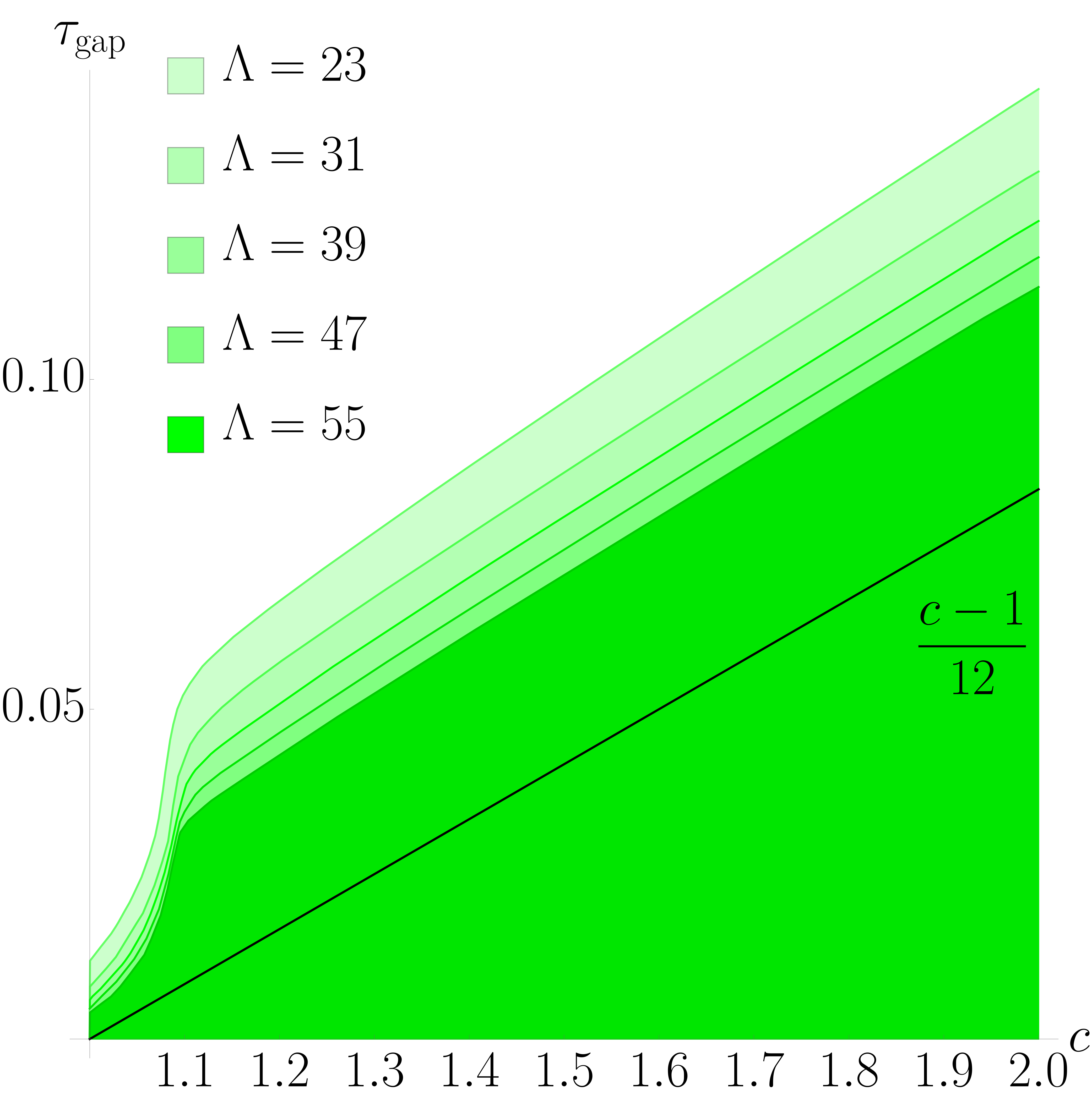}
	\caption{Upper bound on a uniform twist gap $\tau_{\text{gap}}$ for $\mathbb{Z}_2$-symmetric theories as a function of the central charge $c$. Different shades of green correspond to different numbers of derivatives $\Lambda$, and the allowed region lies below each curve. The black line is $\tau_{\text{gap}}=\frac{c-1}{12}$.}
	\label{fig:Z2_tGapvsC}
\end{figure}

As a first test, we impose the uniform twist gap \eqref{eq:uniform-gap} in all sectors, i.e.
\begin{equation}\label{eq:uniform-gap-sym}
	\vec\alpha\cdot\vec V^{\,\mu}_{\Delta,\ell}\geq 0\,,\qquad \forall\,\Delta\geq\tau_{\rm gap}+|\ell|\,,\quad \ell \text{ allowed in the } \mu\text{-th sector}\,,\quad \mu=1,\dots,N\,.
\end{equation} 
The resulting bound for $\mathbb{Z}_2$ is shown in figure \ref{fig:Z2_tGapvsC}. It has the same features as the bound without symmetry of figure \ref{fig:Generic_tGapvsC}: a steep rise below $c\approx1.1$ followed by a linear growth, and a slow decrease with $\Lambda$ toward the line $\tau_{\rm gap}=\frac{c-1}{12}$. As we will see in subsection \ref{subsec:fake-sym}, every vacuumless solution can be embedded in the modular equations for any symmetry. In particular, the compact boson solution still prevents the uniform twist-gap bound from falling below this line. We comment on the corresponding bound for the Fibonacci category in the next subsection.

\subsubsection{Reduced system of equations}\label{subsec:reduced}
In subsection \ref{subsec:numerics-sym} we wrote the modular equations as a linear problem for a vector of functionals with $N$ components. The size of this problem grows with the number of components, so the numerics becomes more expensive as $N$ grows. In \cite{Lin:2019kpn,Lin:2021udi} the problem was simplified by using instead a reduced system of equations. Intuitively, it consists in grouping together some of the sectors with different
spin selection rules and treating their sum as a single sector. The resulting
partition functions still close under the $S$-transformation, and since the
grouped sectors have different spins, they can still be separated by the
$T$-transformation.

For $\mathbb{Z}_2$, the reduced system groups the two twisted sectors into $Z_g^{1g} = Z_g^{(+)} + Z_g^{(-)}$, which contains both the bosons and the fermions of the twisted Hilbert space, and reads
\begin{equation}\label{eq:Z2-Smatrix-red}
	\begin{pmatrix} Z_1^{(+)}(-z,-\bar z)\\ Z_1^{(-)}(-z,-\bar z)\\ Z_g^{1g}(-z,-\bar z)\end{pmatrix}
	=\begin{pmatrix}
		\frac12 & \frac12 & \frac12 \\
		\frac12 & \frac12 & -\frac12 \\
		1 & -1 & 0 \\
	\end{pmatrix}
	\begin{pmatrix} Z_1^{(+)}(z,\bar z)\\ Z_1^{(-)}(z,\bar z)\\ Z_g^{1g}(z,\bar z)\end{pmatrix}\,.
\end{equation}
In terms of \eqref{eq:S-Z2}, this amounts to keeping the first two rows and the sum of the last two, and dropping their difference, which is the statement that $Z_g^{g1}=Z_g^{(+)}-Z_g^{(-)}$ is $S$-invariant, $Z_g^{g1}(-z,-\bar z)=Z_g^{g1}(z,\bar z)$. Similarly, for the Fibonacci category one can use the system associated with $\big(Z_1^{(1)},Z_1^{(2)},Z_W^{(2)}+Z_W^{(3)}\big)$, where the last entry groups the two sectors with $\ell\in\mathbb{Z}\pm\frac25$. In both cases the reduced system has three equations instead of four.

We now show for $\mathbb{Z}_2$ how the dropped equation follows from the others, i.e. we recover $Z_g^{g1}(-z,-\bar z)=Z_g^{g1}(z,\bar z)$ using only \eqref{eq:Z2-Smatrix-red} and the $T$-transformation.\footnote{In the following we work with $\tau=ie^z$ rather than $z$, since $T$ acts simply as $\tau\to\tau+1$.} Let us start by noting that by $T$-transformation $Z_g^{g1}(\tau, \bar \tau) = Z_g^{1g}(\tau + 1, \bar \tau +1)$. Since in $\mathcal{H}_g$ the spins $\ell$ are either integers or half integers ($\ell \in \mathbb{Z}/2$), we have 
\begin{equation}
	Z_g^{1g}(\tau + 1,\bar \tau +1) = Z_g^{1g}(\tau -1,\bar \tau -1)\, .
\end{equation}
We then apply the $S$-transformation $Z_g^{1g}(-1/\tau, -1/\bar \tau) = Z_1^{gg}(\tau,\bar \tau)$, with $Z_1^{gg} = Z_1^{(+)} - Z_1^{(-)}$, which is the third row of \eqref{eq:Z2-Smatrix-red}. Therefore
\begin{equation}
	Z_g^{1g}(\tau -1,\bar \tau-1) = Z_1^{gg}\left(- \frac{1}{\tau - 1},- \frac{1}{\bar \tau - 1}\right) = Z_1^{gg}\left( - \frac{\tau}{\tau - 1}, - \frac{\bar \tau}{\bar \tau - 1}\right)\, ,
\end{equation}
where in the last equation we used that in the untwisted Hilbert space all the spins are integers. Applying it again, we arrive at $Z_g^{1g}\left(1- \frac{1}{\tau},1- \frac{1}{\bar \tau} \right)$, which by $T$-transformation is equivalent to $Z_g^{g1}\left( - 1/\tau,- 1/\bar \tau  \right)$. Altogether, $Z_g^{g1}(\tau , \bar \tau)=Z_g^{g1}(-1/\tau,- 1/\bar \tau )$, which is the missing equation. A similar computation can be repeated for the Fibonacci category, leading to a $3 \times 3$ system of equations, and we have found analogous reductions through a case-by-case analysis for several other symmetries as well. We do not attempt to give a general prescription for constructing such reduced systems here, since, as we show next, the full system is more constraining at finite derivative order.

At the level of the numerics we test the reduced system only through its first $\Lambda$ derivatives at $\tau = i$ ($z=0$), while the logic above used the exact $S$-transformation $Z_g^{1g}(\tau -1, \bar \tau -1) = Z_1^{gg}\left(- \frac{1}{\tau - 1}, - \frac{1}{\bar \tau - 1}\right)$, which at $\tau = i$ involves the partition functions at $i-1$ and $\frac{1+i}{2}$, away from the self-dual point. This means that at finite $\Lambda$ the reduced system can be less constraining than the full one, \emph{i.e.} the two systems become equivalent only as $\Lambda\to\infty$. We therefore expect the bounds obtained with the two systems to agree once they have converged, but not at finite $\Lambda$. This is borne out by the numerical results, as we now show for $\mathbb{Z}_2$ and the Fibonacci category. 

\begin{figure*}[h]
	\centering
	\includegraphics[width=0.49\textwidth]{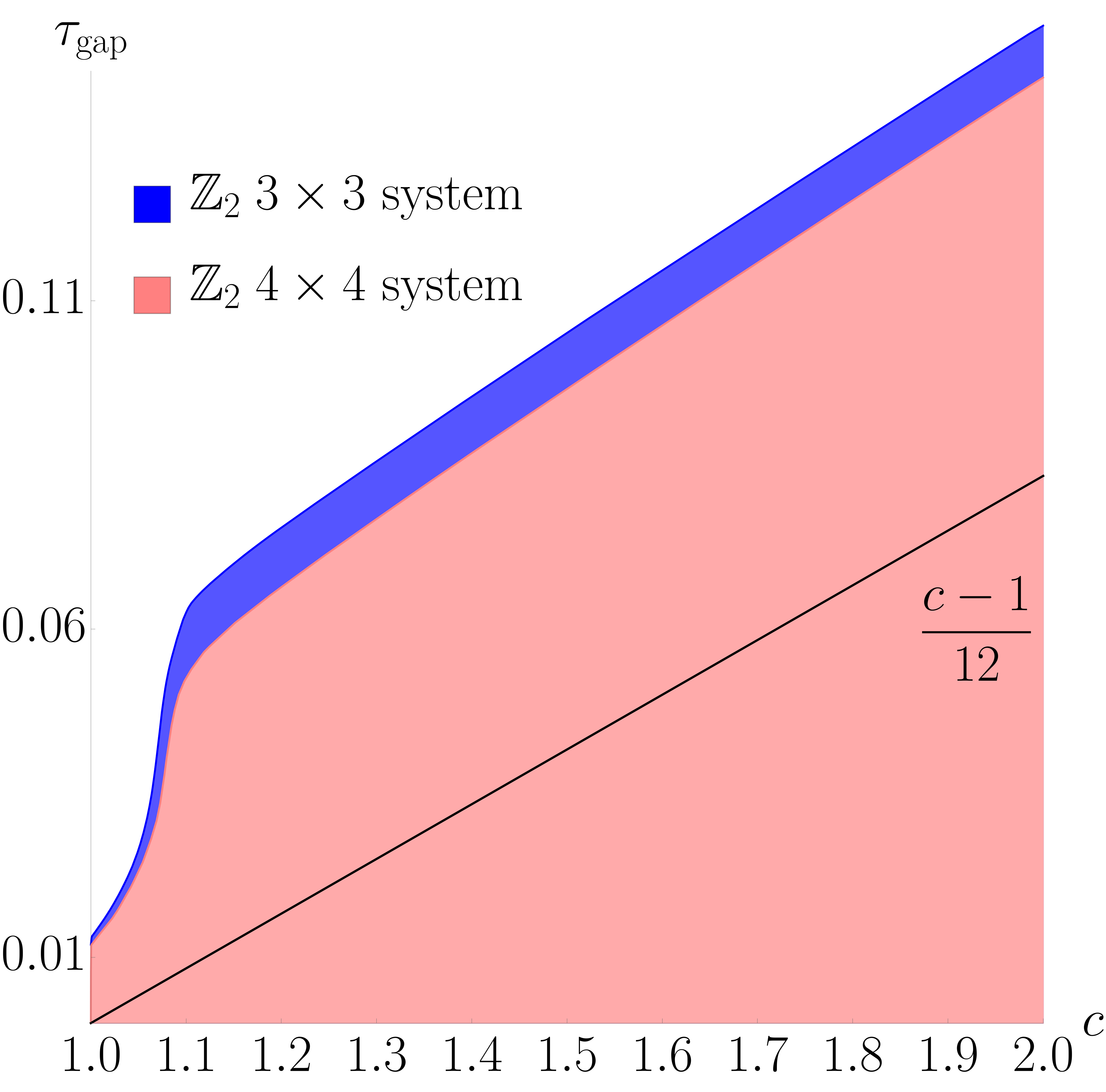}
	\hfill
	\includegraphics[width=0.49\textwidth]{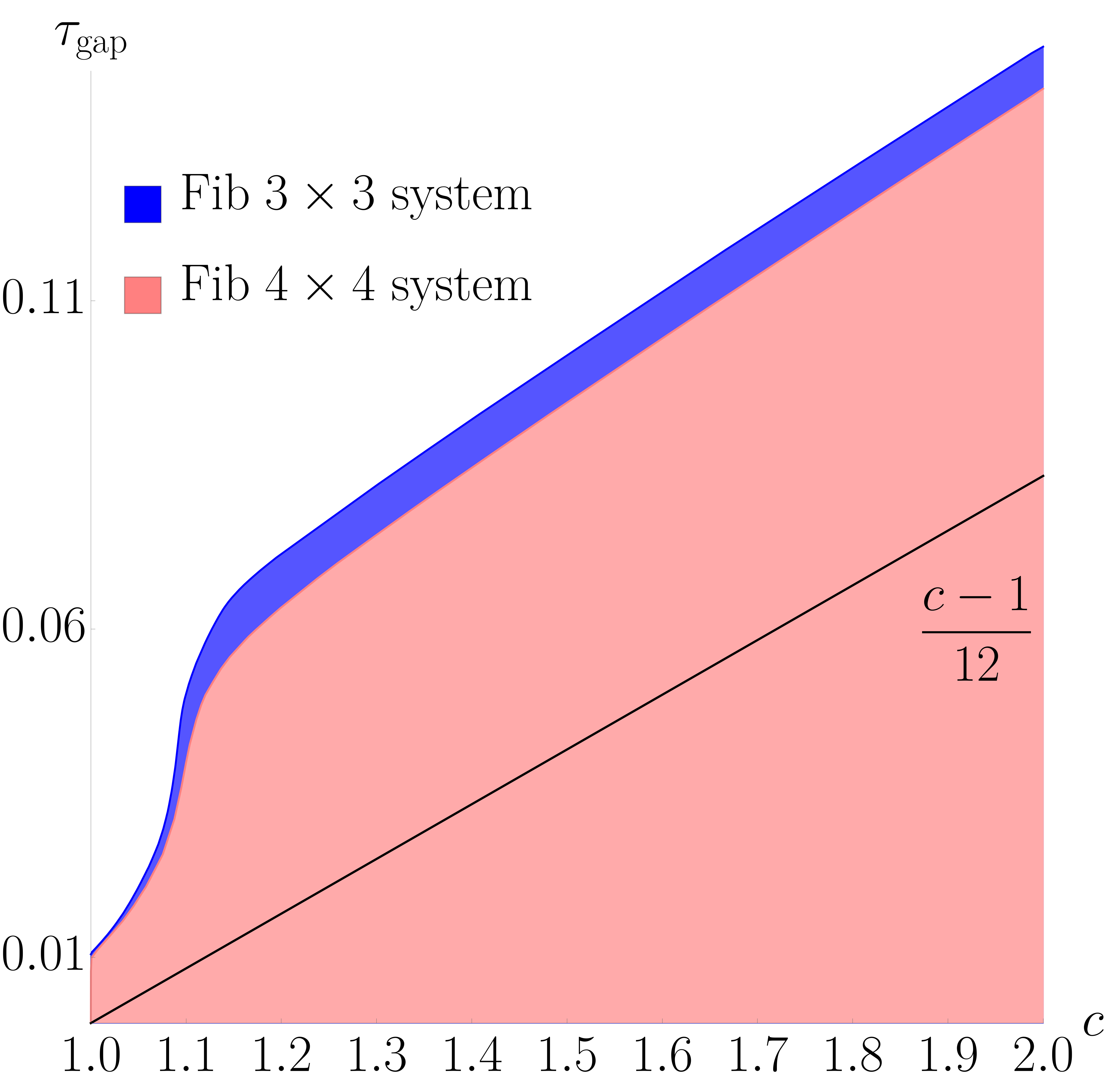}
	\caption{Upper bound on a uniform twist gap $\tau_{\text{gap}}$ for $\mathbb{Z}_2$-symmetric (left) and Fibonacci-symmetric (right) theories as a function of the central charge $c$, at $\Lambda = 23$. In pink the allowed region obtained with the full $4\times4$ system of equations, and in blue the one obtained with the reduced $3\times3$ system. The black line is $\tau_{\text{gap}}=\frac{c-1}{12}$.}
	\label{fig:2dboundsdiffsystems}
\end{figure*}

Figure \ref{fig:2dboundsdiffsystems} compares the bounds on a uniform twist gap obtained with the two systems at $\Lambda=23$. In both cases the full system improves the bound only slightly, and the kink at $c\approx1.1$ persists. Since the full system costs only one additional component and can only strengthen the bounds at finite $\Lambda$, we henceforth always use it.

\subsection{Vacuumless solutions with symmetries}\label{subsec:fake-sym}
In section \ref{sec:Numerical modular bootstrap} we saw that the bound obtained with a uniform twist gap can never drop below the twist gap of vacuumless solutions, and is expected to be saturated by them as $\Lambda\to\infty$. In this subsection we show that a similar problem occurs in the presence of a symmetry. We first show how vacuumless solutions exist also for the modular equations \eqref{eq:S-general} refined by the symmetry, and then how the argument of subsection \ref{subsec:numerics} extends to this case. 

A vacuumless solution $Z_{\mathrm{nv}}$ of the form \eqref{eq:fake-form} can be distributed among the sectors through a constant vector $\vec\lambda$, by setting $\vec Z=\vec\lambda\,Z_{\mathrm{nv}}$. Since $Z_{\mathrm{nv}}$ is invariant under the $S$-transformation by itself, $\vec\lambda$ has to be an eigenvector of the matrix $S$ with eigenvalue $1$. Its entries have to be non-negative, and they have to vanish at least in every sector with non-integer spin, since the vacuumless solutions we built have only integer spins. In summary,
\begin{equation}\label{eq:ncond}
	\lambda_\mu\ge0\ \ \forall \mu\,,\qquad S\,\vec\lambda=\vec\lambda\,,\qquad \lambda_\mu=0\ \text{if the $\mu$-th sector has non-integer spins}\,.
\end{equation}
Any such $\vec\lambda$ turns $Z_{\mathrm{nv}}$ into a solution of the symmetry-refined modular equations, with non-negative degeneracies and no vacuum, even if $Z_{\mathrm{nv}}$ has no symmetry at all. One such vector, which we call the \emph{trivial embedding}, exists for any symmetry. It comes from the two-dimensional topological theory with one vacuum for each simple line, on which the lines act by fusion, called the regular topological field theory in \cite{Huang:2021zvu}. Since all its states have $h=\bar h=0$, its sector partition functions are constants satisfying the refined modular equations, and multiplying them by $Z_{\mathrm{nv}}$ gives the trivial embedding. The vacua of this theory span the regular representation of the fusion algebra, in which each irreducible representation $\Gamma$ appears as many times as its dimension $n_\Gamma$. Hence $\lambda_\mu=n_\Gamma^2$ on the untwisted sector $\mathcal{H}_1^{(\Gamma)}$, while $\lambda_\mu=0$ on the remaining sectors, where the topological theory has no states. Since the trivial embedding exists for
any symmetry, every vacuumless solution also solves the modular equations refined by the
symmetry.

For $\mathbb{Z}_2$ and the Fibonacci category all $n_\Gamma=1$, and the trivial embedding is $\vec\lambda=(1,1,0,0)$. For Fibonacci this is the only solution of \eqref{eq:ncond}. For $\mathbb{Z}_2$ there is a second one, $\vec\lambda=(1,0,1,0)$, obtained in the same way from the topological theory with a single vacuum and unbroken $\mathbb{Z}_2$, and the general solution of \eqref{eq:ncond} is the combination $\vec\lambda=(u+v,u,v,0)$ with $u,v\ge0$. We cannot exclude that other vacuumless solutions exist, which do not arise from such an embedding.

As without symmetry, embedded vacuumless solutions cannot be excluded by any finite-derivative functional. More precisely, the statement of subsection \ref{subsec:numerics} extends to the case with a symmetry as follows. Let $Z_{\mathrm{nv}}$ be a vacuumless solution
and $\vec\lambda$ a vector such that
\begin{enumerate}
	\item[(a)] $Z_{\mathrm{nv}}$ has at least $\Lambda+1$ distinct scalars,
	\item[(b)] $\vec\lambda$ satisfies \eqref{eq:ncond} with $\lambda_1>0$, as for the trivial embedding,
	\item[(c)] all the states of $Z_{\mathrm{nv}}$ satisfy the gaps imposed in every sector with $\lambda_\mu>0$, and
	\item[(d)] the assumed spectrum of every sector with $\lambda_\mu>0$ contains the spinning states of condition (ii) of subsection \ref{subsec:numerics}.
\end{enumerate}
Then no vector functional $\vec \alpha$ with at most $\Lambda$ derivatives satisfies \eqref{eq:functional-sym}. For a uniform twist gap $\tau_{\rm gap}$ in the numerics, condition (d) is automatically satisfied and condition (c) simply reads $\tau_{\rm gap}\le\tau_{\mathrm{nv}}$, as in subsection \ref{subsec:numerics}. When the vacuumless solution is the compact boson, this implies that a uniform twist gap of $\frac{c-1}{12}$ or lower cannot be ruled out by the numerics, for any choice of symmetry.

To prove the statement, suppose that such a functional $\vec\alpha$ exists, and combine its action on the different sectors into
\begin{equation}\label{eq:beta}
	\beta_{\Delta,\ell}\colonequals\sum_\mu \lambda_\mu\,\vec\alpha\cdot\vec V^{\,\mu}_{\Delta,\ell}=\sum_{\nu>N_-}(\tilde S\vec\lambda)_\nu\,\alpha^\nu[\mathcal F^-_{\Delta,\ell}]\,,
\end{equation}
where we used that the first $N_-$ rows of $\tilde S$ are linear combinations of rows of $\mathbb{1}-S$. Since $S\vec\lambda=\vec\lambda$, they annihilate $\vec\lambda$, so that $(\tilde S\vec\lambda)_\nu=0$ for $\nu\le N_-$. Therefore $\beta$ is a single functional acting on $\mathcal F^-$, of the type considered in subsection \ref{subsec:numerics}, and we now show that it satisfies the two conditions there. Recall from \eqref{eq:fake-form} that $Z_{\mathrm{nv}}$ is a non-negative combination of non-degenerate characters with density $\rho_\ell(\Delta)$, and has no vacuum. For $\vec Z=\vec\lambda\,Z_{\mathrm{nv}}$ the modular equations then take the same form as \eqref{eq:crossing-sym}, without the vacuum term and with $n^\mu_{\Delta,\ell}$ replaced by $\lambda_\mu\,\rho_\ell(\Delta)$,
\begin{equation}
	\sum_{\ell\in\mathbb{Z}}\int_{|\ell|}^{\infty}\! d\Delta\,\rho_\ell(\Delta)\sum_\mu\lambda_\mu\,\vec V^{\,\mu}_{\Delta,\ell}=0\,.
\end{equation}
Acting on it with $\vec\alpha$ and using \eqref{eq:beta}, we obtain
\begin{equation}\label{eq:fake-crossing-sym}
	\sum_{\ell\in\mathbb{Z}}\int_{|\ell|}^{\infty}\! d\Delta\,\rho_\ell(\Delta)\,\beta_{\Delta,\ell}=0\,,
\end{equation}
as in \eqref{eq:fake-crossing}. By (c), on every state of $Z_{\mathrm{nv}}$ the functional satisfies $\vec\alpha\cdot\vec V^{\,\mu}\ge0$ for all $\mu$ with $\lambda_\mu>0$, so $\beta$ is non-negative. The integrand of \eqref{eq:fake-crossing-sym} is then non-negative, and $\beta$ vanishes on all the states of $Z_{\mathrm{nv}}$, which by (a) include at least $\Lambda+1$ scalars. Moreover, $\beta$ is non-negative on the spinning states that lie in the assumed spectrum of every sector with $\lambda_\mu>0$, which by (d) include those of condition (ii) of subsection \ref{subsec:numerics}. The statement of subsection \ref{subsec:numerics} then implies that $\beta$ vanishes identically.

Unlike in subsection \ref{subsec:numerics}, the vanishing of $\beta$ does not imply that $\vec\alpha$ vanishes, but to contradict \eqref{eq:functional-sym} it is enough to show that $\vec\alpha\cdot\vec V^{\,1}_{0,0}=0$. As for a single functional, $\vec\alpha\cdot\vec V^{\,1}_{\Delta,\ell}$ is a positive factor times a polynomial $P^{\,1}_{\vec\alpha}(h,\bar h)$, see \eqref{eq:alpha-poly}. By \eqref{eq:vac-nondeg}, $\vec\alpha\cdot\vec V^{\,1}_{0,0}$ is then determined by the values of $P^{\,1}_{\vec\alpha}$ at the weights $(0,0)$, $(1,0)$, $(0,1)$ and $(1,1)$, so we only need to show that $P^{\,1}_{\vec\alpha}$ vanishes for every $\Delta$ at spins $0$ and $\pm1$. Every gap assumption we consider includes, at these spins, a half-line in $\Delta$ in the assumed spectrum of every sector with $\lambda_\mu>0$. On these half-lines every term of $\beta$ is non-negative and therefore vanishes, including the one with $\mu=1$. Since $P^{\,1}_{\vec\alpha}$ is a polynomial in $\Delta$ at fixed spin, it then vanishes for every $\Delta$ at these spins, so that $\vec\alpha\cdot\vec V^{\,1}_{0,0}=0$, in contradiction with \eqref{eq:functional-sym}.

Finally, any modular invariant partition function \emph{with} a vacuum can also be embedded with a vector $\vec\lambda$ satisfying \eqref{eq:ncond}. In this case, however, the vacuum character also appears in every sector with $\mu\neq1$ and $\lambda_\mu>0$, so the result is not of the form \eqref{eq:Z-sector-characters}, which has a single vacuum. We will see in subsection \ref{subsec:Z2plots} that such embeddings can still enter the numerics at $\tau_{\rm gap}=0$, where they saturate some of the bounds.

\subsection{Adding a scalar gap}\label{subsec:scalargap-sym}
We now repeat the strategy of subsection \ref{subsec:scalargap}. We add a scalar gap, keeping a uniform twist gap on the spinning operators, in order to obtain a region of the bounds that is free of the vacuumless solutions of subsection \ref{subsec:fake-sym}. With a symmetry the scalars appear in several sectors, so we can also choose on which of them to impose the scalar gap. Comparing these choices shows how each sector affects the bound.

Concretely, let $\mathcal G$ be a set of sectors containing scalars, which always includes the sector $\mu=1$ of the vacuum. We impose
\begin{equation}\label{eq:scalar-gap-sym}
	\begin{aligned}
		\vec\alpha\cdot\vec V^{\,\mu}_{\Delta,0}&\geq 0\,, \qquad \forall\, \Delta\geq \Delta_{\text{gap}}\,,\ \ \mu\in\mathcal G\,,\\
		\vec\alpha\cdot\vec V^{\,\mu}_{\Delta,0}&\geq 0\,, \qquad \forall\, \Delta\geq \tau_{\text{gap}}\,,\ \ \mu\notin\mathcal G\,,\\
		\vec\alpha\cdot\vec V^{\,\mu}_{\Delta,\ell}&\geq 0\,, \qquad \forall\, \Delta\geq \tau_{\text{gap}}+|\ell|\,,\ \ \ell\neq0 \text{ allowed in the $\mu$-th sector}\,,
	\end{aligned}
\end{equation}
so that the scalars of the sectors outside $\mathcal G$ are treated like the spinning operators. On the diagonal $\tau_{\rm gap}=\Delta_{\rm gap}$ every choice reduces to the uniform gap \eqref{eq:uniform-gap-sym}. Since every embedding \eqref{eq:ncond} places a copy of the vacuumless solution in the sector of the vacuum, where the scalar gap is always imposed, the argument of subsection \ref{subsec:scalargap} still applies, and for $c<13$ no vacuumless solution embedded as in subsection \ref{subsec:fake-sym} is allowed when $\Delta_{\rm gap}>\frac{c-1}{12}$. Depending on $\mathcal G$, they can be excluded from an even larger region, as we discuss for each set-up below. 

\subsubsection{$\mathbb{Z}_2$}\label{subsec:Z2plots}

\begin{figure}[h]
	\centering
	\includegraphics[ height=6.5cm]{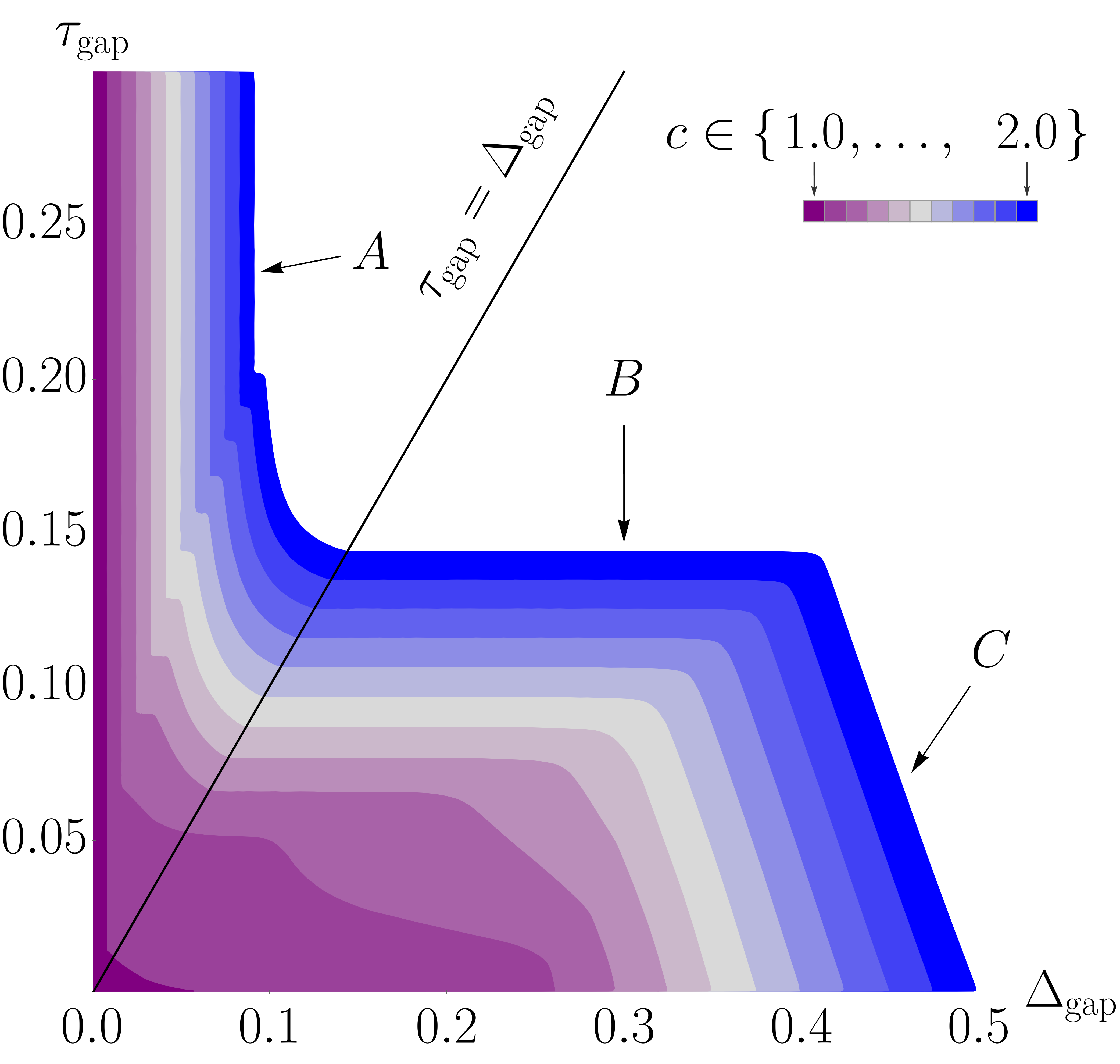}
	\hfill
		   \raisebox{4mm}{\includegraphics[height=6.5cm]{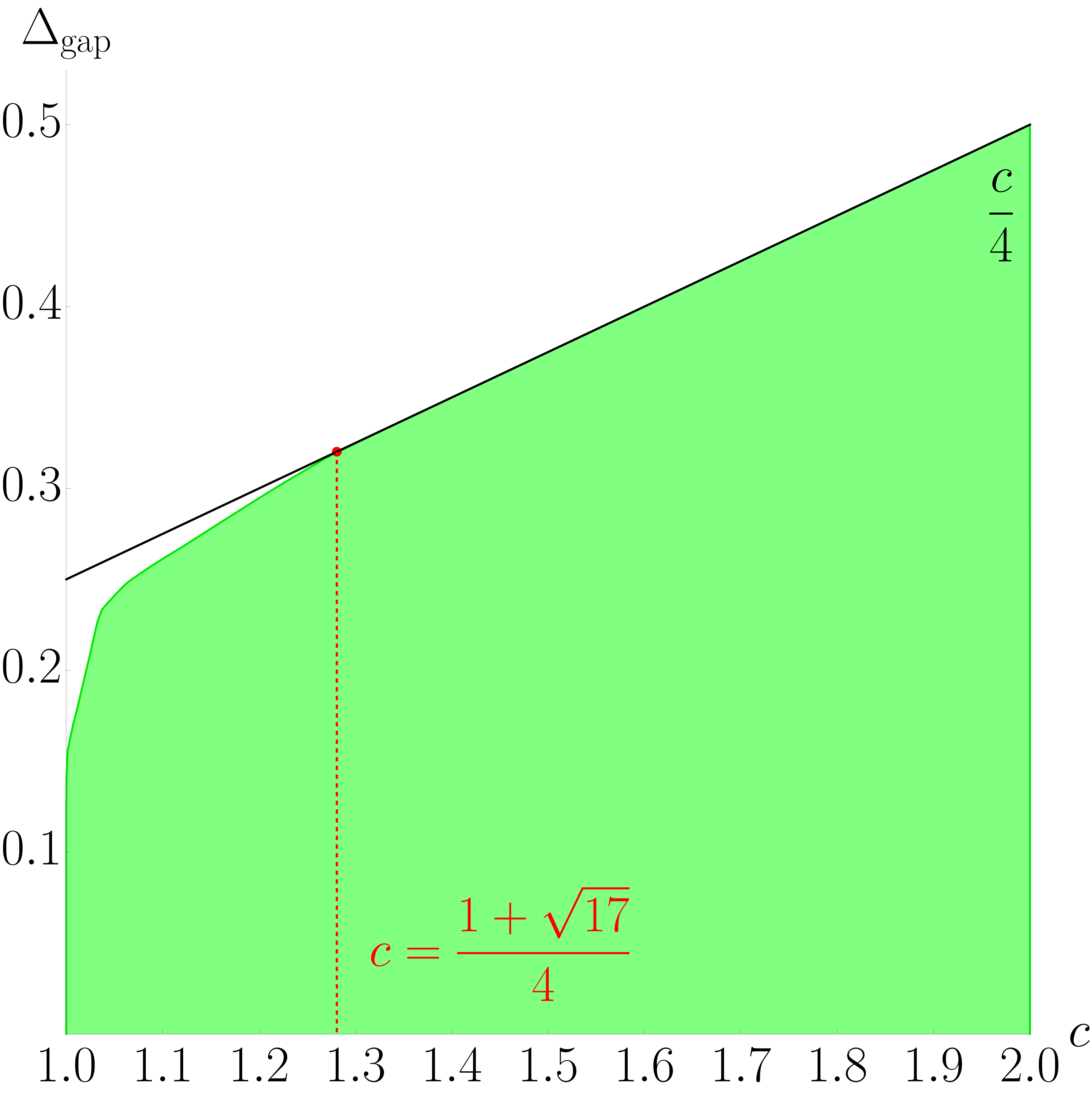}}
	\caption{The left plot shows the allowed region in the $(\Delta_{\rm gap},\tau_{\rm gap})$ plane in case I, with the scalar gap on all sectors, for $1\le c\le2$ in different colors. On the black diagonal $\tau_{\rm gap}=\Delta_{\rm gap}$ the uniform-gap bound of figure \ref{fig:2dboundsdiffsystems} is recovered. The right plot shows the bound on $\Delta_{\rm gap}$ at $\tau_{\rm gap}=0$ as a function of $c$, which coincides with $\frac c4$ for $c\ge\frac{1+\sqrt{17}}{4}$. Both plots are at $\Lambda=23$.}
	\label{fig:Z2_fixedC}
\end{figure}

\begin{figure}[h]
	\centering
	\includegraphics[height =6.5cm]{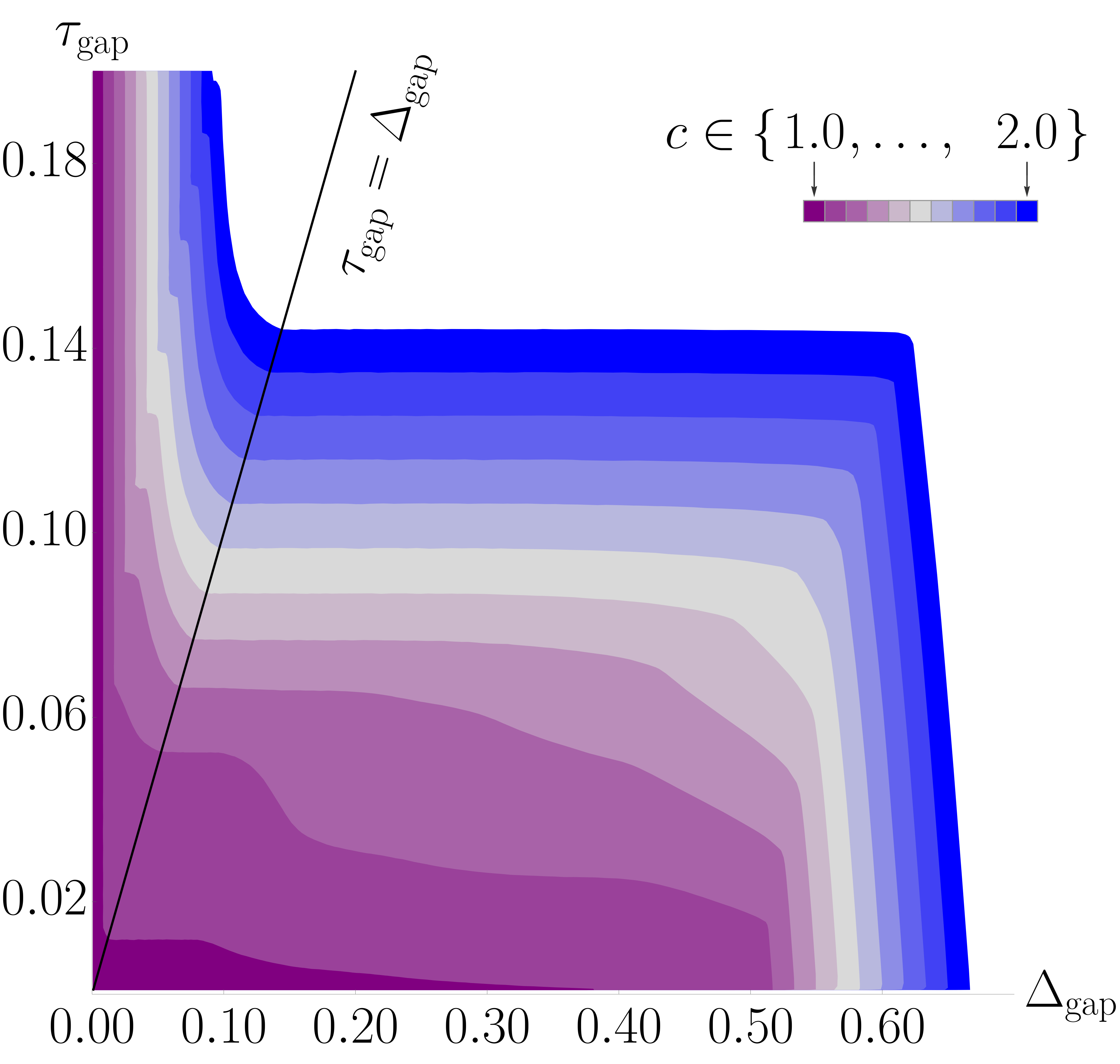}
	\hfill 
		   \raisebox{4mm}{\includegraphics[height = 6.5cm]{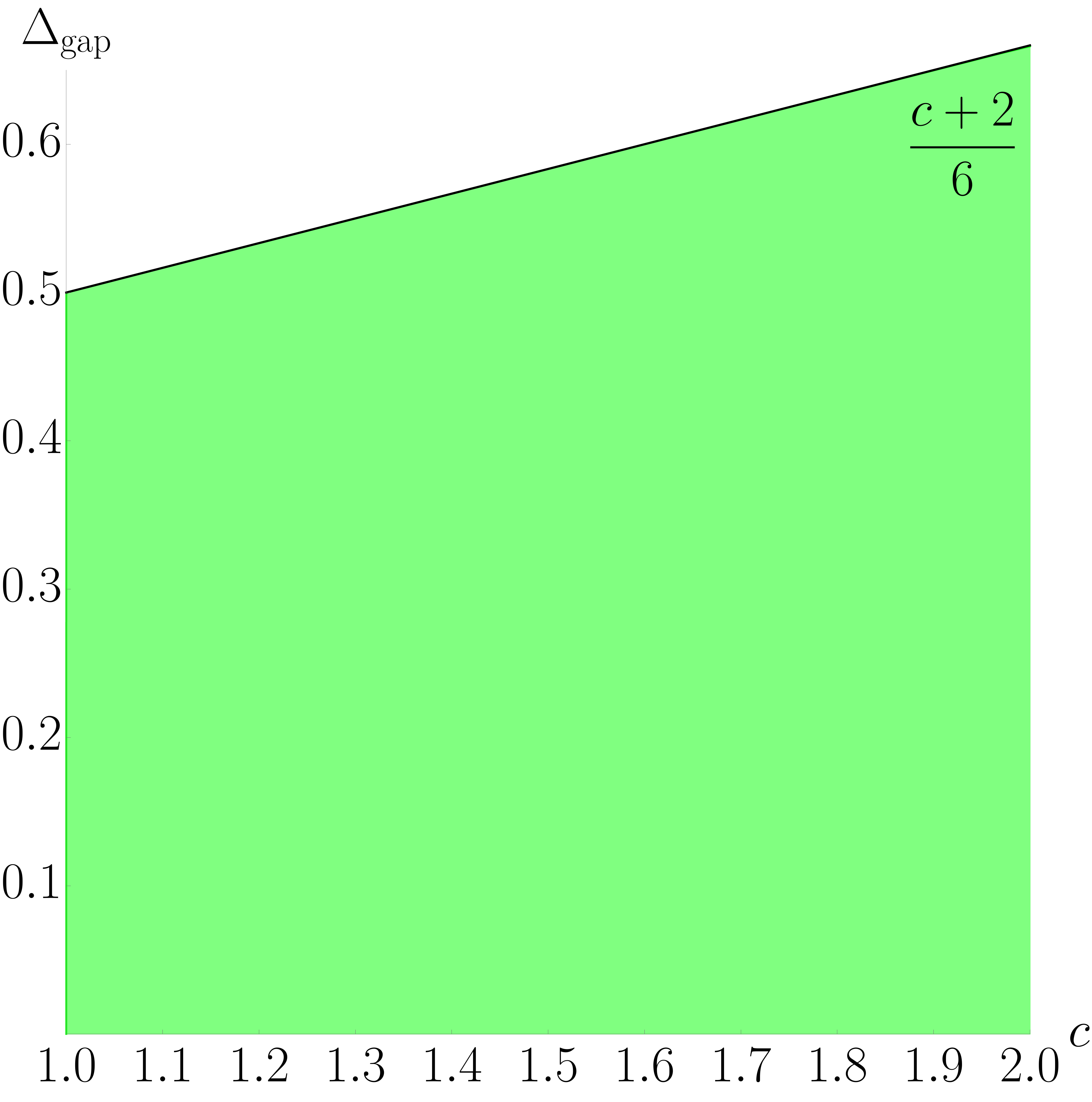}}
	\caption{Same as figure \ref{fig:Z2_fixedC}, in case II, with the scalar gap on the untwisted sectors. The bound at $\tau_{\rm gap}=0$ coincides with $\frac{c+2}{6}$.}
	\label{fig:Z2_fixedCUntwisted}
\end{figure}

\begin{figure}[h]
	\centering
\includegraphics[height =6.5cm]{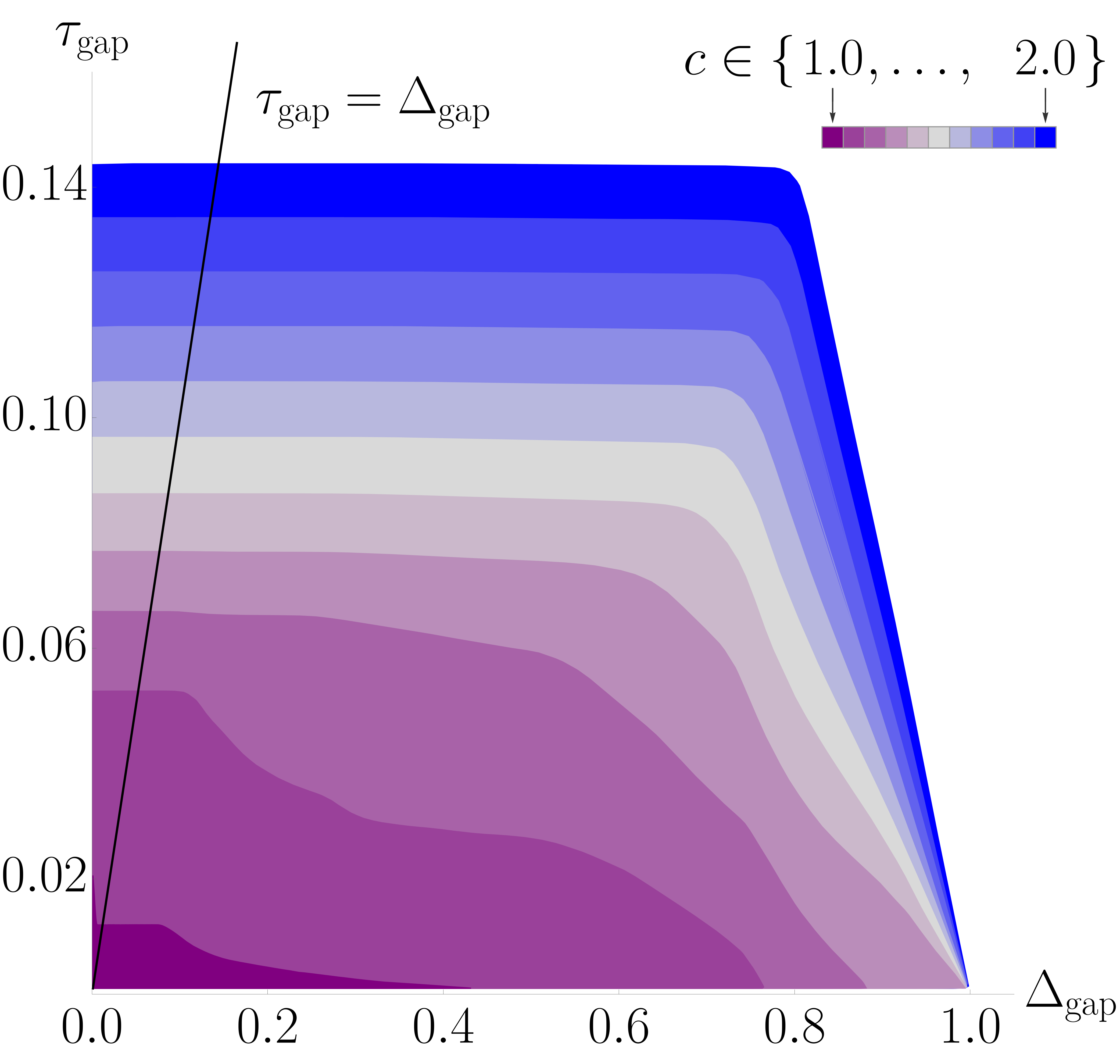}
\hfill
\raisebox{4mm}{\includegraphics[height =6.5cm]{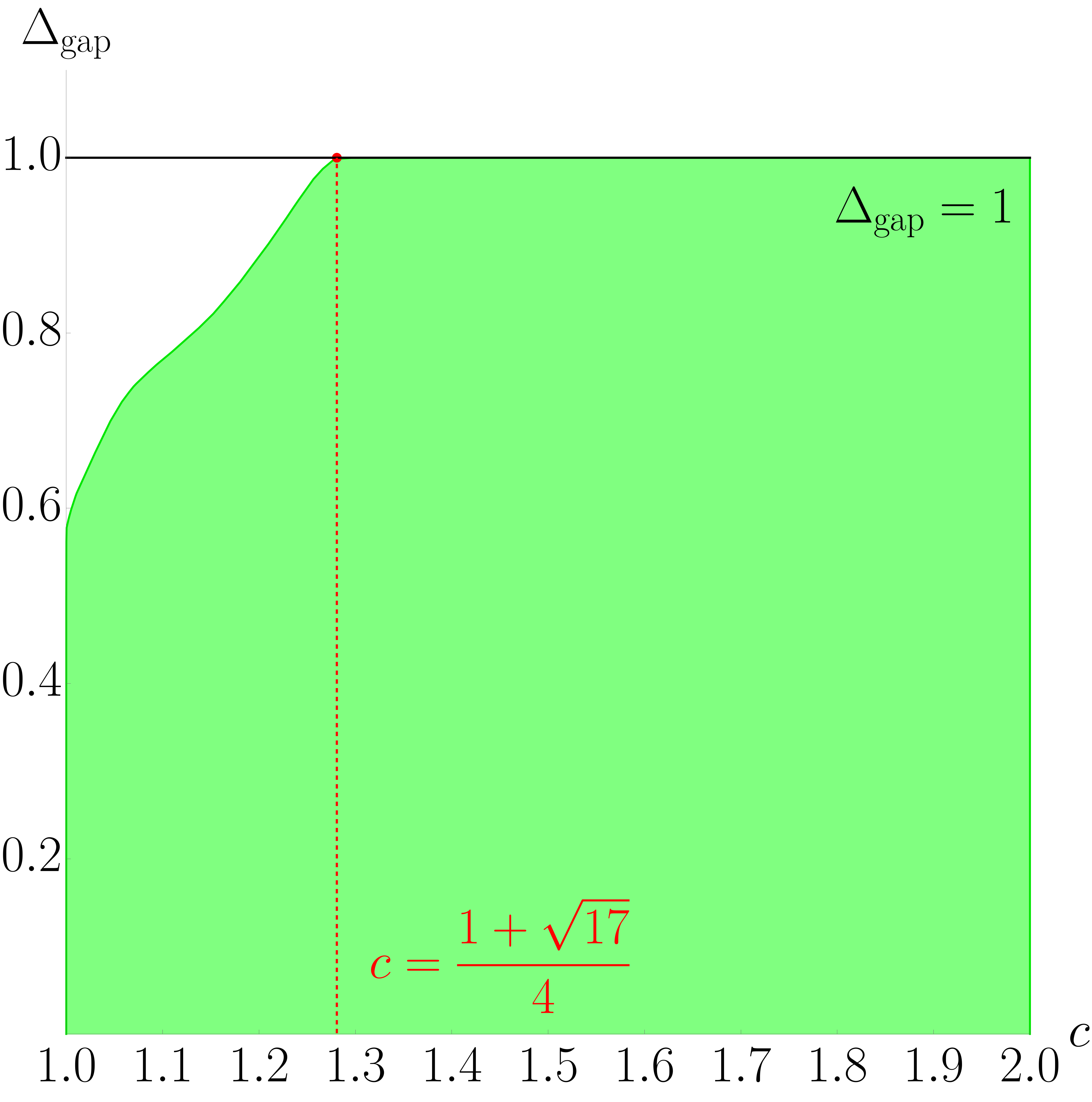}}
	\caption{Same as figure \ref{fig:Z2_fixedC}, in case III, with the scalar gap on the $\mathbb{Z}_2$-even untwisted sector $Z_1^{(+)}$. The bound at $\tau_{\rm gap}=0$ coincides with $1$ for $c\ge\frac{1+\sqrt{17}}{4}$.}
	\label{fig:Z2_fixedCId}
\end{figure}

For $\mathbb{Z}_2$ scalars appear in the three sectors $Z_1^{(+)}$, $Z_1^{(-)}$ and $Z_g^{(+)}$. We consider three choices of $\mathcal G$ in \eqref{eq:scalar-gap-sym}: all the sectors with scalars, the two untwisted sectors, and only the $\mathbb{Z}_2$-even untwisted sector, which contains the vacuum. We refer to them as
\begin{equation*}
	\begin{aligned}
		&\text{case I:} && \mathcal G=\{Z_1^{(+)},Z_1^{(-)},Z_g^{(+)}\}\,,\\
		&\text{case II:} && \mathcal G=\{Z_1^{(+)},Z_1^{(-)}\}\,,\\
		&\text{case III:} && \mathcal G=\{Z_1^{(+)}\}\,.
	\end{aligned}
\end{equation*}
For $1\le c\le2$ and $\Lambda=23$, the allowed regions of cases I, II and III are shown in the left plots of figures \ref{fig:Z2_fixedC}, \ref{fig:Z2_fixedCUntwisted} and \ref{fig:Z2_fixedCId}. The boundary consists of a plateau followed by a steep segment, which we label $B$ and $C$ by analogy with figure \ref{fig:Generic_fixedC}, and they are separated by a kink. At small $c$ boundary $B$ is not really a plateau, but it flattens as $c$ grows. Away from the diagonal $\tau_{\rm gap} = \Delta_{\rm gap}$ the three regions are nested, in an order that is opposite on the two sides. To the right of the diagonal, $\Delta_{\text{gap}}>\tau_{\text{gap}}$, imposing $\Delta_{\text{gap}}$ on a sector is the stronger assumption, so the region allowed in case I is contained in the one of case II, which is contained in the one of case III. To the left of the diagonal the order is reversed. Both orderings are respected by the numerics, which is a non-trivial check of the implementation. The three plots differ mainly at the two ends of the boundary, i.e. at small $\Delta_{\rm gap}$ and at $\tau_{\rm gap}=0$. At small $\Delta_{\text{gap}}$, cases I and II have a strip $A$ where $\tau_{\text{gap}}$ is unbounded, as without symmetry, while in case III there is no such strip and $\tau_{\text{gap}}$ is bounded for every $\Delta_{\text{gap}}$. At $\tau_{\rm gap}=0$, segment $C$ meets the axis at a different value of $\Delta_{\text{gap}}$ in each case. The first difference is due to vacuumless solutions, as in subsection \ref{subsec:fake-sym}, and the second to solutions with currents, which are allowed at $\tau_{\rm gap}=0$.

\medskip

We first discuss the region affected by vacuumless solutions. In cases I and II, the trivial embedding $\vec\lambda=(1,1,0,0)$ places a vacuumless solution only in $Z_1^{(+)}$ and $Z_1^{(-)}$, which are both in $\mathcal G$. Liouville theory, whose scalars accumulate at $\Delta=\frac{c-1}{12}$ from
above and which has no spinning states, is then allowed for every $\tau_{\rm gap}$ as long as $\Delta_{\rm gap}\le\frac{c-1}{12}$. Vacuumless solutions therefore cover the whole strip $\Delta_{\rm gap}\le\frac{c-1}{12}$, which is strip $A$ in figures \ref{fig:Z2_fixedC} and \ref{fig:Z2_fixedCUntwisted}. In case III, instead, every embedding $\vec\lambda=(u+v,u,v,0)$ places a copy of the vacuumless solution in $Z_1^{(-)}$ or $Z_g^{(+)}$, which are not in $\mathcal G$, so their scalars must have $\Delta\ge\tau_{\rm gap}$. Liouville is then allowed only for $\tau_{\rm gap}\le\frac{c-1}{12}$, like the compact boson, and embedded vacuumless solutions affect only the square $\Delta_{\rm gap}\le\frac{c-1}{12}$,
$\tau_{\rm gap}\le\frac{c-1}{12}$. This is why there is no strip $A$ in figure \ref{fig:Z2_fixedCId} and there is a bound on $\tau_{\rm gap}$ for every $\Delta_{\rm gap}$. At finite $\Lambda$ the edge of strip $A$ in cases I and II lies slightly beyond $\frac{c-1}{12}$, as without symmetry, and we expect it to converge to $\frac{c-1}{12}$ as $\Lambda\to\infty$. For $\Delta_{\rm gap}>\frac{c-1}{12}$, instead, none of the embedded vacuumless solutions is allowed, so this is the part of the boundary that can be relevant for non-rational Virasoro CFTs. As in subsection \ref{subsec:scalargap}, the plateau $B$ has not converged at $\Lambda=23$, and by the lightcone bound it must end up at or below $\tau_{\rm gap}=\frac{c-1}{12}$ as $\Lambda\to\infty$. Unlike the uniform-gap bound, which the vacuumless solutions hold at this line, it is now free to go further down, and some of its features may survive the limit. The most notable of these features is a sharp kink at non-zero twist gap, where the plateau $B$ meets the segment $C$, clearly visible in the left plots of figures \ref{fig:Z2_fixedC}, \ref{fig:Z2_fixedCUntwisted} and \ref{fig:Z2_fixedCId}. As without symmetry, when the maximal scalar gap at $\tau_{\rm gap}=0$ has converged, we expect the segment $C$ to move little in $\Delta_{\rm gap}$, so that the kink mainly moves down along it as $\Lambda$ increases. In this case, the solutions at the kink might be smooth deformations of those at $\tau_{\rm gap}=0$ with a non-zero twist gap, as suggested for the MMS family without symmetry. As we discuss below, this condition holds for all $c$ in case II, and in cases I and III once $c$ is not too close to $1$. 

\medskip

We now focus on the point where the segment $C$ meets the axis $\tau_{\rm gap}=0$. As can be seen from the right plots of figures \ref{fig:Z2_fixedC}, \ref{fig:Z2_fixedCUntwisted} and \ref{fig:Z2_fixedCId}, at $\Lambda=23$ this point lies at $\Delta_{\rm gap}=\frac c4$ in case I, $\Delta_{\rm gap}=\frac{c+2}{6}$ in case II and $\Delta_{\rm gap}=1$ in case III, the first and the last for $c\gtrsim1.28$.

At $\tau_{\text{gap}}=0$ the twist gap no longer excludes conserved currents, so solutions with currents can now enter the numerics. Besides partition functions with a $\mathbb{Z}_2$ symmetry, which naturally solve the $\mathbb{Z}_2$ modular equations, modular invariant partition functions without a $\mathbb{Z}_2$ symmetry can also enter, by placing a copy of them in each sector with weight $\lambda_\mu$, for a vector $\vec\lambda$ satisfying \eqref{eq:ncond}, as mentioned at the end of subsection \ref{subsec:fake-sym}. Since we never impose integer degeneracies, such solutions are not restricted to the special values of $c$ where their degeneracies are integers, and $\vec\lambda$ need not have integer entries.

We find that the maximal scalar gap at $\tau_{\rm gap}=0$ is reproduced in all three cases by one family of each kind: the MMS family, which enters through an embedding, and the bosonization of $N_f$ free Majorana fermions, which has a $\mathbb{Z}_2$ symmetry, with $N_f$ continued to non-integer values. We first describe the two families and then compare them.

\medskip

The first family is the MMS family of subsection \ref{subsec:scalargap}, which has no $\mathbb{Z}_2$ symmetry at generic $c$ but enters through an embedding, with $\vec\lambda=(u+v,u,v,0)$ as in \eqref{eq:ncond}. Each sector with $\lambda_\mu>0$ then contains $\lambda_\mu$ copies of the MMS spectrum: the vacuum, $n_1 = \frac{c(5c+22)}{10-c}$ currents, and scalars of dimension $\frac{c+2}{6}$ and above.

We now determine in which cases this embedding is allowed at $\tau_{\rm gap}=0$, and up to which $\Delta_{\rm gap}$. Since the numerics contains exactly one vacuum character in $Z_1^{(+)}$, we normalize $\vec\lambda$ so that $u+v=1$, i.e. $\vec\lambda=(1,u,1-u,0)$ with $0\le u\le1$. The copies of the MMS spectrum in $Z_1^{(-)}$ and $Z_g^{(+)}$ also contain a vacuum character, which the numerics can only accommodate by writing it as a difference of non-degenerate characters. This gives a scalar at $\Delta=0$, together with spin-$1$ states of twist $0$ with negative coefficients, which are canceled by the currents of the same copy. For $\Delta_{\rm gap}>0$, such a scalar is allowed only in the sectors outside $\mathcal G$. In case I both $Z_1^{(-)}$ and $Z_g^{(+)}$ are in $\mathcal G$, so every embedding is excluded. In case II only $Z_1^{(-)}$ is in $\mathcal G$, so the only allowed embedding is $\vec\lambda=(1,0,1,0)$. In case III every embedding is allowed. In cases II and III the only copy of the MMS spectrum in the sectors of $\mathcal G$ is the one in $Z_1^{(+)}$, whose lightest scalar has $\Delta=\frac{c+2}{6}$, so these embeddings are allowed up to $\Delta_{\rm gap}=\frac{c+2}{6}$.
 
 \medskip

The second family is the bosonization of $N_f=2c$ free Majorana fermions $\psi_i$, $\bar\psi_i$, $i=1,\dots,N_f$. These have a fermion parity $(-1)^F$, which flips the sign of every fermion. Bosonization gauges $(-1)^F$, and the resulting bosonic theory has a dual $\mathbb{Z}_2$ symmetry, which is the one we consider (for example, Ising for $N_f=1$ and the compact boson at $R=\sqrt2$ with its half-shift for $N_f=2$). Its sectors are built from the four fermionic partition functions with the different spin structures, which are:
\begin{align}
	Z_{\rm NS}&=\frac{\left(\theta_3(\tau)\theta_3(\bar\tau)\right)^{N_f/2}}{|\eta(\tau)|^{N_f}}\,, & Z_{\rm NS}^{(-1)^F}&=\frac{\left(\theta_4(\tau)\theta_4(\bar\tau)\right)^{N_f/2}}{|\eta(\tau)|^{N_f}}\,,\nn\\
	Z_{\rm R}&=\frac{\left(\theta_2(\tau)\theta_2(\bar\tau)\right)^{N_f/2}}{|\eta(\tau)|^{N_f}}\,, & Z_{\rm R}^{(-1)^F}&=0\,,
\end{align}
where the superscript denotes this insertion, and the last one vanishes because of a fermionic zero mode. The $\mathbb{Z}_2$ sectors of the bosonic theory are then
\begin{align}\label{eq:fermions}
	Z_1^{(+)}&=\frac{\left(\theta_3(\tau) \theta_3(\bar \tau)\right)^{N_f/2}+ \left(\theta_4(\tau) \theta_4(\bar \tau)\right)^{N_f/2}}{2|\eta(\tau)|^{N_f}}\,,\nn \\ 
	Z_g^{(-)}&=\frac{\left(\theta_3(\tau) \theta_3(\bar \tau)\right)^{N_f/2}- \left(\theta_4(\tau) \theta_4(\bar \tau)\right)^{N_f/2}}{2|\eta(\tau)|^{N_f}}\,,\\ 
	Z_1^{(-)}&=Z_g^{(+)}=\frac{\left(\theta_2(\tau) \theta_2(\bar \tau)\right)^{N_f/2}}{2|\eta(\tau)|^{N_f}}\,.\nn 
\end{align}
Nothing in our set-up requires $N_f$ to be an integer. For every real $N_f$, \eqref{eq:fermions} solves the $\mathbb{Z}_2$ modular equations with a unique vacuum in $Z_1^{(+)}$, and for $N_f\in\mathbb{N}$ it is the bosonized theory above with its $\mathbb{Z}_2$ symmetry. Unlike the MMS family, it is not an embedding, since its sectors are not
copies of a single partition function. 
Its lightest scalars have dimension $1$ in $Z_1^{(+)}$, from the $N_f^2$ bilinears $\psi_i\bar\psi_j$, and $\frac c4$ in $Z_1^{(-)}$ and $Z_g^{(+)}$, from the Ramond ground states at $h=\bar h=\frac{c}{8}$ with degeneracy $2^{2c-1}$. Its half-integer-spin states, the fermions themselves, sit in $Z_g^{(-)}$.

In the numerics, the family is allowed at $\tau_{\rm gap}=0$ only for $N_f\ge\frac{1+\sqrt{17}}{2}$, as explained below. In that range it is allowed up to $\Delta_{\rm gap}=\frac c4$ in cases I and II, and up to $\Delta_{\rm gap}=1$ in case III, where the Ramond states are outside $\mathcal G$.

\medskip

We can now compare the two families. For $1\le c\le2$ we have $\frac{c}{4}<\frac{c+2}{6}<1$, so the maximal scalar gap at $\tau_{\rm gap}=0$ is set by whichever allowed family reaches the largest $\Delta_{\rm gap}$. In case I the MMS family is excluded if $\Delta_{\rm gap}>0$, and the maximal scalar gap is set by the fermions at $\frac{c}{4}$. In case II both families are allowed, and the MMS family reaches further, setting it at $\frac{c+2}{6}$. In case III both are allowed as well, but now the fermions reach further, setting it at $1$. These are the values shown in the right plots of figures \ref{fig:Z2_fixedC}, \ref{fig:Z2_fixedCUntwisted} and \ref{fig:Z2_fixedCId}, the first and the last for $c\gtrsim1.28$.

\medskip

It remains to explain why the fermions set the maximal scalar gap at $\tau_{\rm gap}=0$ only for $c\gtrsim1.28$. This is because the solution of equation \eqref{eq:fermions} has $N$ holomorphic currents $J$, but in our numerics we do not allow for degenerate characters even if $\tau_{\rm gap} = 0$. The contribution from the currents thus gets interpreted as $N$ states at $(h,\hb) = (1,0)$ \emph{minus} $N$ states at level $(1,1)$. Together with the antiholomorphic currents $\bar J$ these null states contribute $-2N$ at level $(1,1)$, whereas the actual states at that level are due to $J \bar J$ operators, and therefore number $N^2$. We thus need $N \geq 2$ to maintain non-negativity. For the fermions $N=2c^2-c$, and $N\ge2$ only for $c\ge\frac{1+\sqrt{17}}{4}\simeq1.28$. (The MMS family has $n_1\ge3$ currents for every $c\ge1$, so it is not affected by this condition.)

We have seen that the maximal scalar gap at $\tau_{\rm gap}=0$ is saturated by the MMS family for all $c$ in case II, and by the fermions for $c\gtrsim1.28$ in cases I and III. In case III we have also checked that it does not move between $\Lambda=15$ and $\Lambda=23$ in this range. For $c\lesssim1.28$, instead, it lies below $\frac c4$ in case I and below $1$ in case III, and in case III it still moves with $\Lambda$, by up to $0.03$ between $\Lambda=15$ and $\Lambda=23$. Since the bound has not converged in this range, we have not calculated the corresponding extremal solutions. At $\tau_{\rm gap}=0$, the maximal scalar gap has therefore converged for all $c$ in case II and for $c\gtrsim1.28$ in cases I and III. These are therefore the ranges in which, as anticipated above, we expect the kink between the plateau $B$ and the segment $C$ to move down along $C$ as $\Lambda$ increases.


\subsubsection{Fibonacci}\label{subsec:Fib3d}
\begin{figure}[h]
	\centering
	\includegraphics[height = 6.5cm]{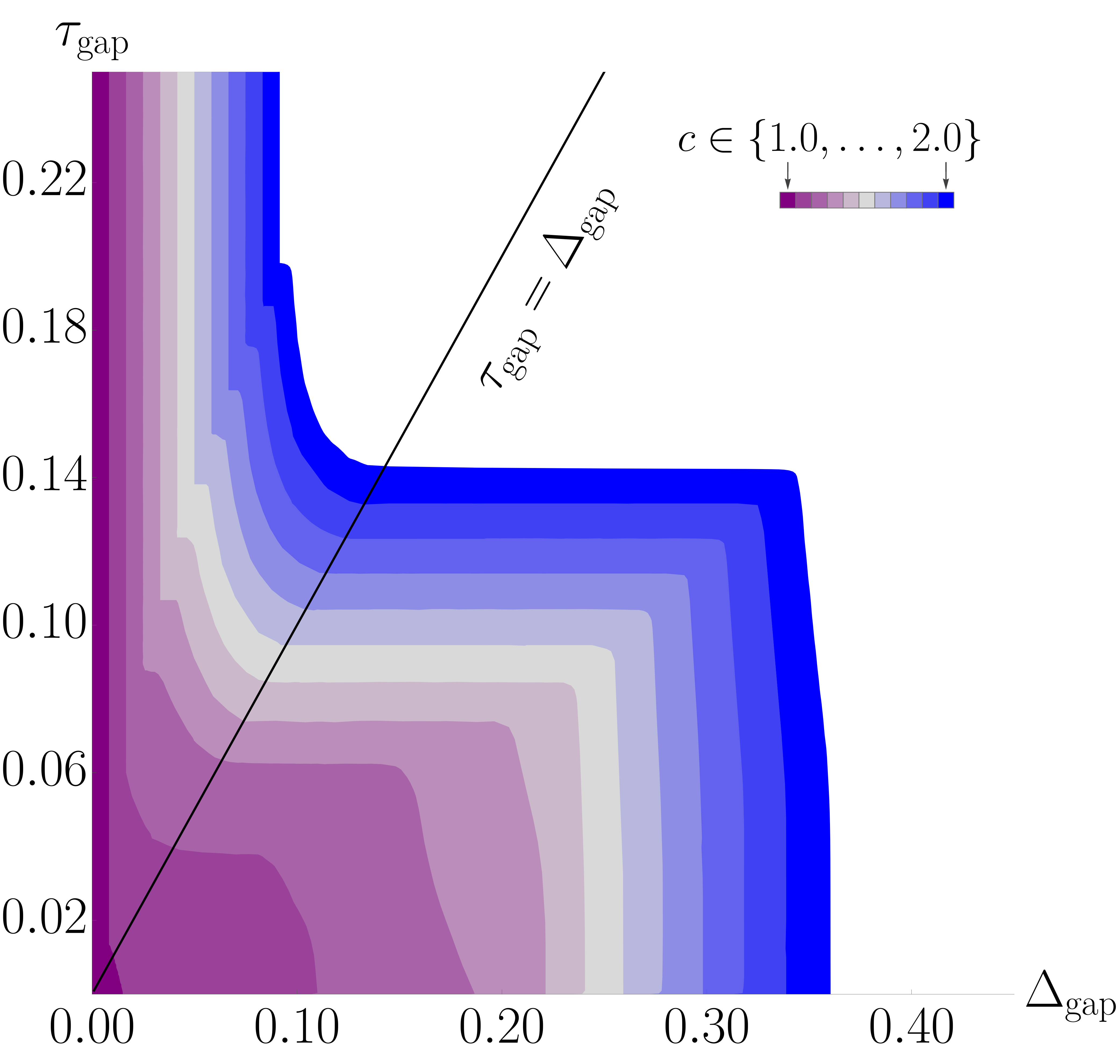}
	\hfill
	\raisebox{4mm}{\includegraphics[height = 6.5cm]{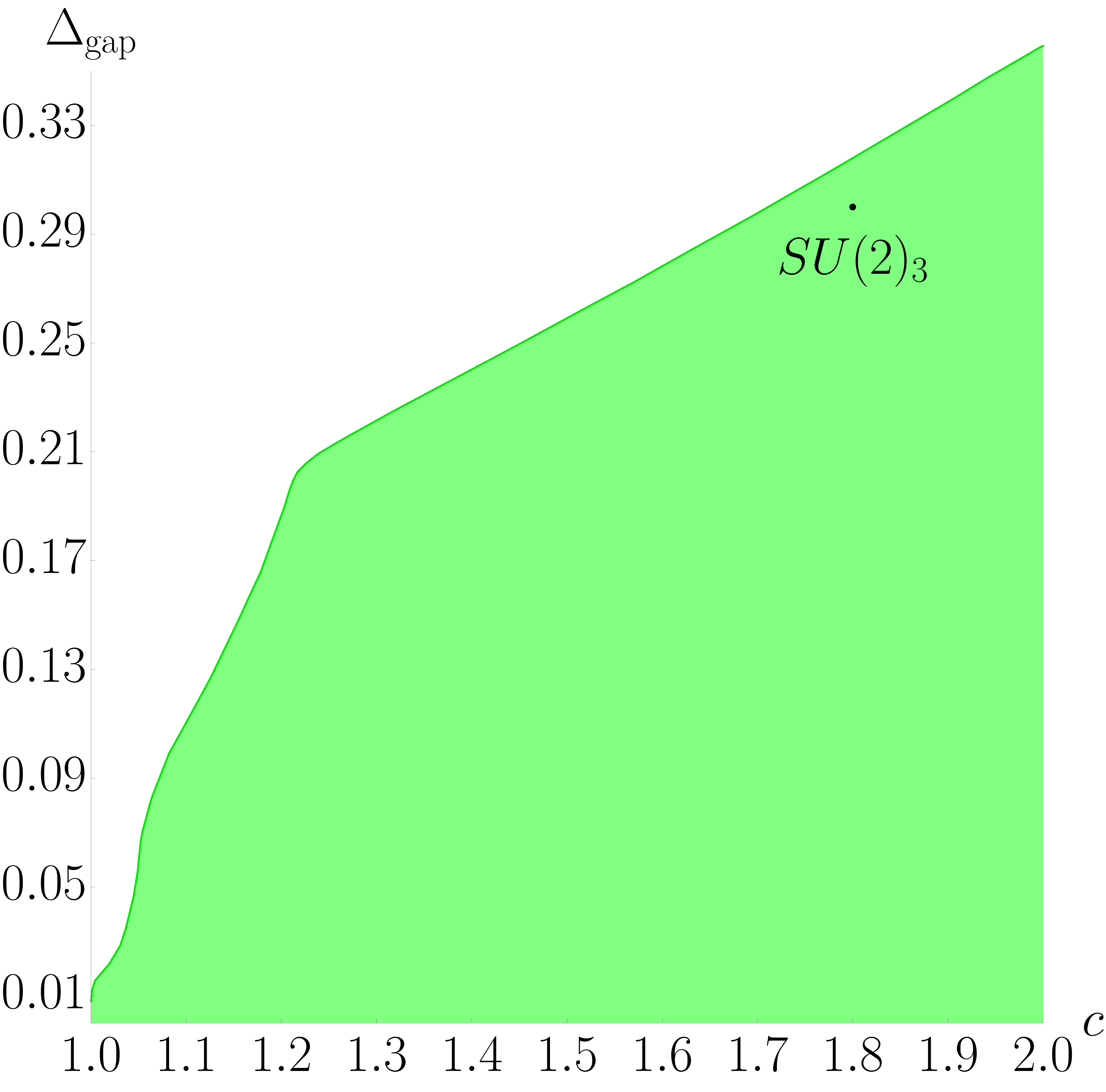}}
\caption{Same as figure \ref{fig:Z2_fixedC}, for case I of Fibonacci. In the right plot the
	bound at $\tau_{\rm gap}=0$ has a kink at $c\approx1.22$ and then grows almost
	linearly with slope $\sim0.2$.}
	\label{fig:Fib_fixedCboth}
\end{figure}

For Fibonacci the scalars appear only in the two untwisted sectors $Z_1^{(1)}$ and $Z_1^{(2)}$, the second of which coincides with $Z_W^{(1)}$. We consider two choices of $\mathcal G$ in \eqref{eq:scalar-gap-sym}, both untwisted sectors or only the one that contains the vacuum, which we refer to as
\begin{equation*}
	\begin{aligned}
		&\text{case I:} && \mathcal G=\{Z_1^{(1)},Z_1^{(2)}\}\,,\\
		&\text{case II:} && \mathcal G=\{Z_1^{(1)}\}\,.
	\end{aligned}
\end{equation*}
In figure \ref{fig:Fib_fixedCboth} we show the allowed region in case I. The unique embedding for Fibonacci, $\vec\lambda=(1,1,0,0)$, places a vacuumless solution only in sectors of $\mathcal G$, so Liouville is allowed for every $\tau_{\rm gap}$ as long as $\Delta_{\rm gap}\le\frac{c-1}{12}$, and embedded vacuumless solutions affect the whole strip $A$, $\Delta_{\rm gap}\lesssim\frac{c-1}{12}$, as for $\mathbb{Z}_2$ in cases I and II. Beyond strip $A$ the region is bounded and has the same features as for $\mathbb{Z}_2$: a plateau $B$, which has not converged yet, and a steep segment $C$, which still moves slightly at small $c$ and no longer moves appreciably in $\Delta_{\rm gap}$ for $c\gtrsim1.4$. The two meet in a sharp kink at non-zero twist gap that may survive the limit $\Lambda\to\infty$, as discussed in subsection \ref{subsec:Z2plots}.

The right plot of figure \ref{fig:Fib_fixedCboth} shows the maximal scalar gap at $\tau_{\rm gap}=0$ as a function of $c$. The $SU(2)_3$ WZW model, which has Fibonacci symmetry, lies inside the allowed region. Its lightest scalar in the two untwisted sectors is the primary in $Z_1^{(2)}$, with
$\Delta=\tfrac{3}{10}$, below the bound. The MMS family is excluded in this case, because its copy in $Z_1^{(2)}$ brings its state at $\Delta=0$ into a sector of $\mathcal G$, so the bound must be set by other solutions. As a function of $c$, the bound rises steeply up to a kink at $c\approx1.22$, and then grows almost linearly with slope $\sim0.2$. We have not identified a candidate extremal solution responsible for this kink and for the linear part of the bound.

\begin{figure}[h]
	\centering
	\includegraphics[height = 6.5cm]{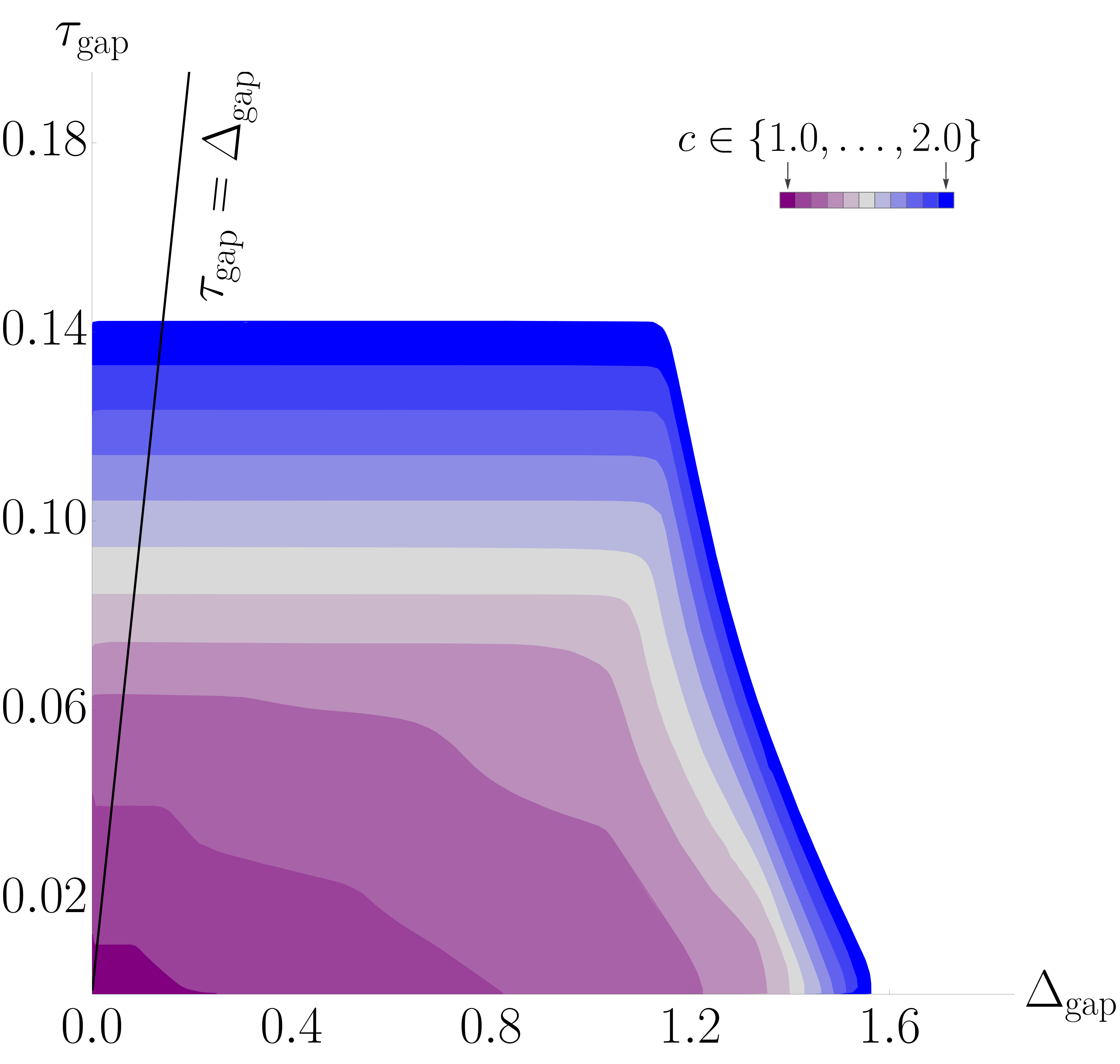}
	\hfill
	\raisebox{4mm}{\includegraphics[height = 6.5cm]{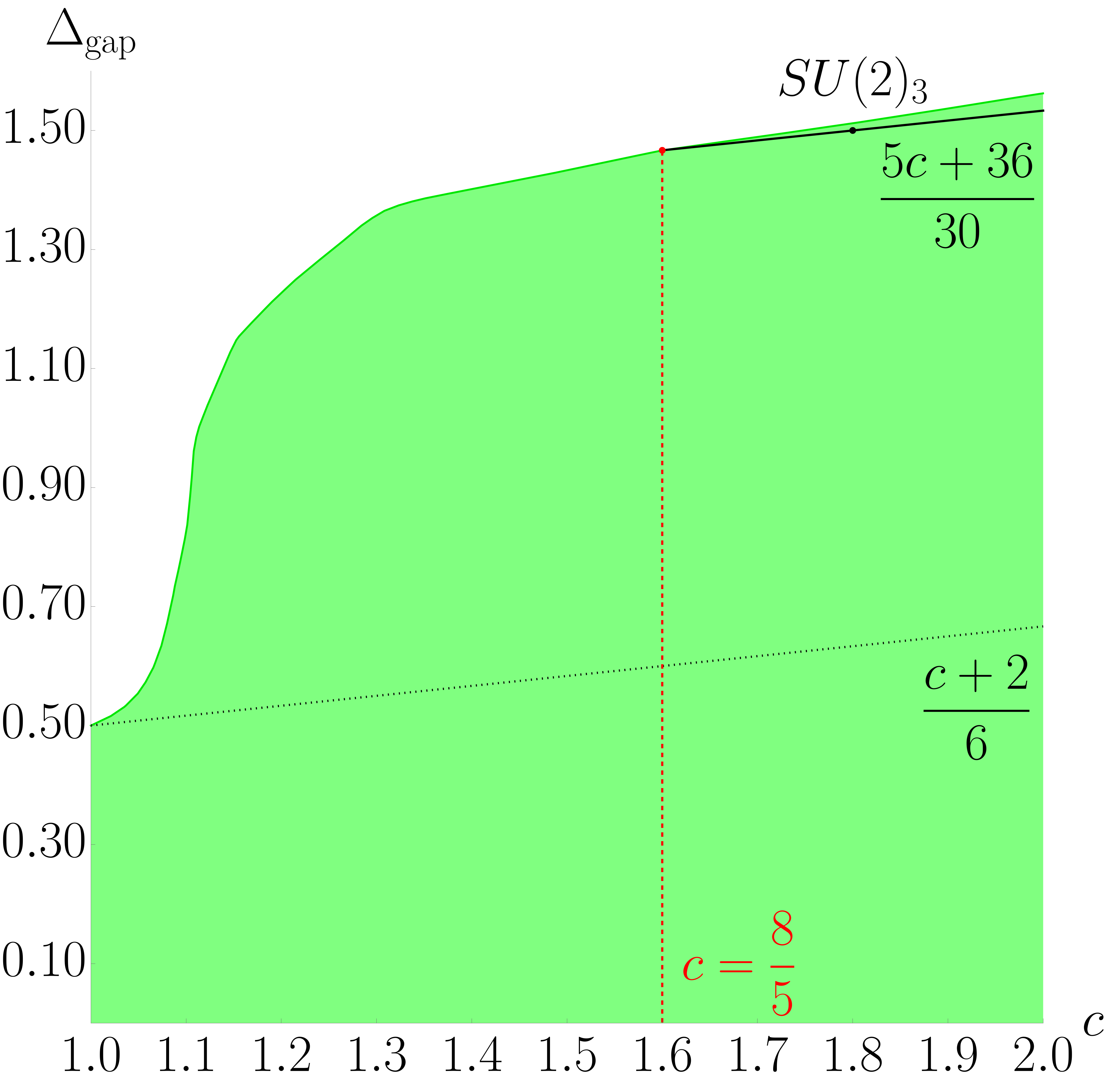}}
\caption{Same as figure \ref{fig:Z2_fixedC}, for case II of Fibonacci. In the right plot the bound at $\tau_{\rm gap}=0$ has a kink at $c\approx1.35$. It then grows almost linearly with slope $\sim0.24$ and touches the line $\Delta_{\rm gap}=\frac{5c+36}{30}$ of the family discussed in the text at $c=8/5$.}
	\label{fig:Fib_fixedCId}
\end{figure}

Removing the scalar gap from $Z_1^{(2)}$ (case II) changes the picture, as shown in figure \ref{fig:Fib_fixedCId}. The copy of a vacuumless solution in $Z_1^{(2)}$ now only needs $\Delta\ge\tau_{\rm gap}$, so Liouville, like the compact boson, is allowed only for $\tau_{\rm gap}\le\frac{c-1}{12}$. The embedded vacuumless solutions are then confined to the square $\Delta_{\rm gap},\tau_{\rm gap}\le\frac{c-1}{12}$, as for $\mathbb{Z}_2$ in case III, and $\tau_{\rm gap}$ is bounded for every $\Delta_{\rm gap}$. 
Beyond this square we again find a kink where the plateau $B$ meets the segment $C$. As in case I, the latter still moves slightly at small $c$ and no longer moves appreciably in $\Delta_{\rm gap}$ for $c\gtrsim1.4$, where the kink can only move down along it as $\Lambda$ increases. As a function of $c$, the maximal scalar gap at $\tau_{\rm gap}=0$, shown in the right plot, rises steeply up to
$c\approx1.35$ and then continues almost linearly with slope $\sim0.24$. The MMS family is now allowed, since its state at $\Delta=0$ sits in $Z_1^{(2)}$, outside $\mathcal G$, but unlike for $\mathbb{Z}_2$ in case II it touches our bound only at $c=1$ and then lies well below it, at $\Delta_{\rm gap}=\frac{c+2}{6}$.

For $c\ge8/5$ we have identified another candidate family of solutions, which contains $SU(2)_3$, lies slightly below the boundary and touches it at $c=8/5$. It is built from four characters $\chi^{\rm Fib}_i$ with weights
\begin{equation}
	h_0=0\, ,\qquad h_1=\tfrac25\, ,\qquad h_2=\tfrac{c}{12}\, ,\qquad h_3=\tfrac{c}{12}+\tfrac35\, ,
\end{equation}
obtained as solutions of a fourth-order modular differential equation \cite{Kaidi:2021ent}, in the same way as the MMS characters solve a second-order one \cite{Mathur:1988gt}. The four partition functions are
\begin{equation}
	\begin{aligned}
		Z^{(1)}_1 &= \chi^{\rm Fib}_0\bar\chi^{\rm Fib}_0 + N_{33}\, \chi^{\rm Fib}_3\bar\chi^{\rm Fib}_3\,  , &\qquad
		Z^{(2)}_1 &= N_{11}\, \chi^{\rm Fib}_1\bar\chi^{\rm Fib}_1 + N_{22}\, \chi^{\rm Fib}_2\bar\chi^{\rm Fib}_2\,  ,\\
		Z^{(2)}_W &= N_{10}\, \chi^{\rm Fib}_1\bar\chi^{\rm Fib}_0 + N_{23}\, \chi^{\rm Fib}_2\bar\chi^{\rm Fib}_3\,  , &\qquad
		Z^{(3)}_W &= N_{10}\, \chi^{\rm Fib}_0\bar\chi^{\rm Fib}_1 + N_{23}\, \chi^{\rm Fib}_3\bar\chi^{\rm Fib}_2 \, ,
	\end{aligned}
\end{equation}
and solve the Fibonacci modular equations for every $c$, with positive coefficients $N_{ij}$ fixed by the equations themselves. At $c=9/5$ they reproduce $SU(2)_3$, with $(N_{11},N_{22},N_{33},N_{10},N_{23})=(9,4,16,3,8)$. The lightest scalar in $Z^{(1)}_1$ has dimension $\Delta=2h_3=\tfrac{5c+36}{30}$, which equals $\tfrac32$ at $c=9/5$. As for the fermions in subsection \ref{subsec:Z2plots}, the family is allowed in the numerics only if it has at least two currents, which
happens for $c\geq 8/5$. For $c>8/5$ this family lies very close to our bound, which suggests that the solution saturating the bound is closely related to it.
\section{Conclusions}\label{sec:conclusions}
In this work we have developed new numerical modular bootstrap strategies to map out the space of non-rational Virasoro CFTs at low central charges. A main obstacle in this search is the presence of vacuumless solutions, which solve the homogeneous modular equations without a vacuum and are not partition functions of compact non-rational Virasoro CFTs, as was already emphasized in \cite{Benjamin:2019stq}. We have placed this phenomenon on a rigorous footing, proving that no functional
with a finite number of derivatives can exclude a vacuumless solution whenever it
satisfies the gap assumptions, so that the numerical bound on a uniform twist gap
can never drop below $\frac{c-1}{12}$. Upon extrapolation to $\Lambda\to\infty$, the apparent kink of this bound near $c\approx 1.1$ seems to be a finite-derivative artifact. To overcome this obstacle, we have introduced two strategies. The first is to impose a scalar gap $\Delta_{\rm gap}$ independently of the twist gap $\tau_{\rm gap}$ of the spinning operators, and to scan over both. For $c<13$ this opens up a region of the parameter space, $\Delta_{\rm gap}>\frac{c-1}{12}$, that is free of vacuumless solutions and is bounded on the right by the nearly vertical boundary $C$ of figure \ref{fig:Generic_fixedC}. The second is to minimize the partition function at the self-dual point. Since vacuumless solutions enter with diverging degeneracies relative to the vacuum, this minimization eliminates them as long as the twist gap stays away from the feasibility boundary.

We have also refined the modular equations with a global symmetry, using $\mathbb{Z}_2$ and the Fibonacci category as the simplest invertible and non-invertible examples. In both cases, the full system of modular equations gives stronger bounds at finite derivative order than the reduced system obtained by grouping sectors as in \cite{Lin:2019kpn,Lin:2021udi}. Once embedded into the symmetry sectors, vacuumless solutions also solve the refined equations, and they still cannot be excluded by any finite-derivative functional. On the other hand, with a symmetry the scalars appear in several sectors, so we can choose on which of them to impose the scalar gap. Comparing these choices shows how each sector affects the bound. Notably, imposing it only on the vacuum sector confines embedded vacuumless solutions to a small corner of the $(\Delta_{\rm gap},\tau_{\rm gap})$ plane, opening up a clean bounded region. For both $\mathbb{Z}_2$ and Fibonacci, imposing the scalar gap on both untwisted
sectors leaves an unbounded strip at $\Delta_{\rm gap}\lesssim\frac{c-1}{12}$ affected by vacuumless solutions, whereas imposing it only on the vacuum sector removes this strip.

The main limitation of our bounds is their slow convergence. Both with a uniform twist gap and with a separate scalar gap, most of the boundary still moves as the number of derivatives increases. The exception is the nearly vertical boundary $C$ of figure \ref{fig:Generic_fixedC}, which without symmetry does not move appreciably in $\Delta_{\rm gap}$ up to $\Lambda=55$, and behaves in the same way with $\mathbb{Z}_2$ and Fibonacci symmetry away from the smallest values of $c$. By the lightcone bound, boundary $B$ must instead end up at or below $\tau_{\rm gap}=\frac{c-1}{12}$ as $\Lambda\to\infty$. Since no vacuumless solution is allowed for $\Delta_{\rm gap}>\frac{c-1}{12}$, however, nothing holds boundary $B$ at this line, and the kink where it meets boundary $C$ may survive the limit. Such a kink appears in all our plots in the $(\Delta_{\rm gap},\tau_{\rm gap})$ plane, both without symmetry and with $\mathbb{Z}_2$ or Fibonacci symmetry.

Across our set-ups, in most cases the maximal scalar gap at $\tau_{\rm gap}=0$ is saturated by a known family of solutions with conserved currents, either the MMS family (at $\Delta_{\rm gap}=\frac{c+2}{6}$) or a continuation of free fermions to a non-integer number of species. 
Without symmetry, the solutions along boundary $C$ at $\tau_{\rm gap}>0$ point to a potentially new continuous family of modular-invariant functions with a non-zero twist gap, appearing as a smooth deformation of the MMS family, and similar deformations may exist in the symmetric set-ups as well. Our preliminary explorations without symmetry for $1<c<2$ show non-integer degeneracies along this family. As for the MMS family at $c=1$ and $c=2$, however, special values of $c$ might have integer degeneracies and correspond to non-rational Virasoro CFTs. Understanding these families in detail, and tracking how their spectra evolve across a wider range of central charges and symmetric set-ups, is therefore an exciting open direction.

Another natural refinement is to impose a separate gap on spin-one operators, which, as recently suggested in \cite{Benjamin:2026qyi}, could be important for moving away from rational theories and solutions with currents. Moreover, to distinguish physical theories from continuous families of modular invariants, a key ingredient is the integrality of the degeneracies, which our numerics does not impose. Other methods implement this condition \cite{Fitzpatrick:2023lvh,Benjamin:2026lbj,hexagon:2611.00300v1}, and it would be interesting to combine them with the bounds obtained here.

Another direction is to consider larger symmetries, which should further constrain the space of allowed theories. The method presented here extends to general fusion categories \cite{Lin:2019kpn,Lin:2021udi,Lin:2023uvm}, at the cost of heavier numerics. Larger symmetries also have more sectors, and therefore more parameters to scan over, which requires efficient scanning strategies. In this regard, partition-function minimization is a promising tool. It avoids
vacuumless solutions by construction, and without symmetry we observed that, even
with only a uniform twist gap imposed, it selects spectra whose lightest scalar
sits on boundary $C$ of figure \ref{fig:Generic_fixedC}. If this persists with larger symmetries, it could
replace costly multi-dimensional scans over separate gaps.

At the same time, other methods point to several concrete candidates for non-rational Virasoro CFTs. Perturbative computations suggest that RG flows from coupled minimal models can end at fixed points that are candidate non-rational Virasoro CFTs \cite{Antunes:2022vtb,Antunes:2024mfb,Antunes:2025tax}, building on earlier work \cite{Dotsenko:1995dy,Dotsenko:1998gyp,Dotsenko:2001zb}. In addition, a recent DMRG study of coupled golden anyon chains, which preserve $\mathrm{Fib}^{\boxtimes n}\rtimes S_n$, found candidate fixed points at $c\approx1.77$ for $n=2$ and $c\approx2.10$ for $n=3$ \cite{Antunes:2025huk}. The modular $S$ and $T$ matrices of $(\mathrm{Fib}\boxtimes\mathrm{Fib})\rtimes S_2$ were derived in \cite{Ferragatta:2026ejs}, so a natural next step is to implement this symmetry in the modular bootstrap and use DMRG to extract the lowest states in each sector, which can then be used as input to explore the resulting bounds. We are currently working in this direction \cite{toappear}.

Finally, the search can be complemented by other bootstrap set-ups. Vacuumless solutions may be a consequence of the simplicity of the Virasoro characters at $c>1$, which are fixed by the weights up to a universal factor. Virasoro blocks for four-point functions are much more complicated, and similar solutions may not exist there. On the other hand, these blocks are harder to handle numerically. In the presence of a symmetry, the external operators also transform in representations of the symmetry, and implementing the resulting selection rules and crossing equations is more involved for non-invertible symmetries. Four-point functions have started to be used both to probe coupled Potts candidates \cite{Kousvos:2024dlz,Kousvos:2026erp} and to explore the region close to $c=1$ \cite{Kousvos:2026erp,Nakayama:2026epr}. Moreover, \cite{Poland:2026zyr} provided an efficient implementation of Virasoro blocks at any central charge for the numerical bootstrap. Combining these complementary four-point function methods with the symmetry-refined modular bootstrap tools developed here offers a promising path toward finally pinning down non-rational Virasoro CFTs.

\acknowledgments
We thank Junchen Rong for early collaboration on this project and many useful discussions. We also thank Nathan Benjamin, Sridip Pal, Alessandro Piazza and Ning Su for helpful discussions, and in particular Nathan Benjamin for pointing out the role of vacuumless solutions in the numerics. This work was granted access to the HPC resources of IDRIS (CNRS) on the Jean Zay supercomputer under the allocation AD010517333 made by GENCI. FR and BvR are funded by the European Union (ERC “QFTinAdS”, project number 101087025). We acknowledge the use of large language models (LLMs) for editing, coding assistance, help with the proof presented in appendix \ref{app:no-functional} and help in identifying the four-character family of solutions with Fibonacci symmetry in subsection \ref{subsec:Fib3d}.

\appendix 

\section{Details on numerics}\label{app:numerics}
In this appendix we collect technical details of our numerical implementation. In subsection \ref{app:spin-sym} we explain how parity invariance can be used to simplify the semidefinite programs without changing the bounds, and in subsection \ref{app:solver} we list the solver parameters, asymptotic positivity conditions and spectrum-extraction benchmarks.

\subsection{Parity}\label{app:spin-sym}
Spatial reflection (parity) acts on the torus modular parameters as $z\leftrightarrow\bar z$ (equivalently $\tau\leftrightarrow-\bar\tau$), which exchanges holomorphic and antiholomorphic conformal weights, $(h,\bar h)\leftrightarrow(\bar h,h)$, and flips the sign of the spin, $\ell\to-\ell$. In analogy with \eqref{eq:S-general}, parity invariance of a vector of sector partition functions $\vec Z(z,\bar z)$ takes the form
\begin{equation}\label{eq:P-general}
	\vec Z(\bar z, z) = P\,\vec Z(z,\bar z)\,,
\end{equation}
where $P$ is a permutation matrix that maps each sector to the one with opposite spin. Whenever the gap assumptions are invariant under parity, as in \eqref{eq:uniform-gap} and \eqref{eq:uniform-gap-sym}, imposing \eqref{eq:P-general} and not imposing it are numerically equivalent. From the primal point of view, given any (possibly non-parity-invariant) solution $\vec Z(z,\bar z)$ of \eqref{eq:S-general} satisfying the gaps, its parity image $P\,\vec Z(\bar z, z)$ also solves \eqref{eq:S-general}, and the average $\frac12\big[\vec Z(z,\bar z)+P\,\vec Z(\bar z, z)\big]$ is a parity-invariant solution with the same vacuum, non-negative degeneracies and the exact same gaps. We can therefore impose parity in the numerics with no loss of information, which cuts the number of derivative components and spin constraints roughly in half. For the modular bootstrap without symmetry, this was already noted in \cite{Collier:2016cls}. Below we show how parity is implemented in each of our set-ups.

\paragraph{No symmetry, $\mathbb{Z}_2$ and reduced Fibonacci.}
The simplest case is when every sector is mapped to itself under $\ell\to-\ell$. The matrix $P$ in \eqref{eq:P-general} is then simply the identity $P=\mathbb{1}$, and the optimal functional is symmetric under $z\leftrightarrow\bar z$ ($a^{(\nu)}_{mn}=a^{(\nu)}_{nm}$). Numerically, we implement this by symmetrizing the character blocks under $z\leftrightarrow\bar z$,
\begin{equation}\label{eq:F-sym}
	\mathcal{F}^{\pm,\mathrm{sym}}_{\Delta,\ell}(z,\bar z) \colonequals \frac12\Big(\mathcal{F}^{\pm}_{\Delta,\ell}(z,\bar z) + \mathcal{F}^{\pm}_{\Delta,\ell}(\bar z, z)\Big) = \frac12\Big(\mathcal{F}^{\pm}_{\Delta,\ell}(z,\bar z) + \mathcal{F}^{\pm}_{\Delta,-\ell}(z,\bar z)\Big)\,,
\end{equation}
and keeping only derivatives with $m\le n$ (or $m<n$ when $m+n$ is odd) and non-negative spins $\ell\ge 0$. Because $\mathcal{F}^{\pm,\mathrm{sym}}_{\Delta,\ell}$ is symmetric under $z\leftrightarrow\bar z$, any antisymmetric derivative combination vanishes on it identically, so this set-up avoids overcounting both derivatives and negative spins while preserving the exact bound. This applies directly to the no-symmetry case ($\ell\in\mathbb{Z}$) \cite{Collier:2016cls}, to $\mathbb{Z}_2$ in both the full and reduced systems, and to the reduced Fibonacci system of subsection \ref{subsec:reduced}, where the two twisted sectors are grouped into $Z_W^{(2)}+Z_W^{(3)}$ with spins $\ell\in(\mathbb{Z}+\frac25)\cup(\mathbb{Z}-\frac25)$.

\paragraph{Full Fibonacci system.}
The full Fibonacci system \eqref{eq:Stilde-Fib} is more subtle, as is any system with sectors which are not closed under $\ell\to-\ell$. Here $Z_W^{(2)}$ has $\ell\in\mathbb{Z}+\frac25$ and $Z_W^{(3)}$ has $\ell\in\mathbb{Z}-\frac25$, so parity does not map each twisted sector to itself, but instead exchanges them,
\begin{equation}\label{eq:P-Fib}
	\begin{pmatrix}
		Z_1^{(1)}(\bar z,z) \\
		Z_1^{(2)}(\bar z,z) \\
		Z_W^{(2)}(\bar z,z) \\
		Z_W^{(3)}(\bar z,z)
	\end{pmatrix}
	=
	\begin{pmatrix}
		1 & 0 & 0 & 0 \\
		0 & 1 & 0 & 0 \\
		0 & 0 & 0 & 1 \\
		0 & 0 & 1 & 0
	\end{pmatrix}
	\begin{pmatrix}
		Z_1^{(1)}(z,\bar z) \\
		Z_1^{(2)}(z,\bar z) \\
		Z_W^{(2)}(z,\bar z) \\
		Z_W^{(3)}(z,\bar z)
	\end{pmatrix}\,.
\end{equation}
As a result, $Z_W^{(2)}+Z_W^{(3)}$ is parity-even while $Z_W^{(2)}-Z_W^{(3)}$ is parity-odd. In $\tilde S_{\rm Fib}$ of \eqref{eq:Stilde-Fib}, the first, third and fourth rows are already parity-even, while the second row $(0,0,1,-1)$ is purely parity-odd. Hence, together with \eqref{eq:F-sym}, we need to introduce the antisymmetrized block,
\begin{equation}\label{eq:F-anti}
	\mathcal{F}^{+,\mathrm{anti}}_{\Delta,\ell}(z,\bar z) \colonequals \frac12\Big(\mathcal{F}^{+}_{\Delta,\ell}(z,\bar z) - \mathcal{F}^{+}_{\Delta,\ell}(\bar z,z)\Big) = \frac12\Big(\mathcal{F}^{+}_{\Delta,\ell}(z,\bar z) - \mathcal{F}^{+}_{\Delta,-\ell}(z,\bar z)\Big)\,.
\end{equation}
When the gap assumptions treat the two twisted sectors symmetrically, we implement parity directly in \eqref{eq:crossing-sym} by replacing $\mathcal{F}^\pm_{\Delta,\ell}$ with $\mathcal{F}^{\pm,\mathrm{sym}}_{\Delta,\ell}$ in the three parity-even rows and $\mathcal{F}^{+,\mathrm{anti}}_{\Delta,\ell}$ in the parity-odd row,
\begin{equation}\label{eq:Fib-V-opt}
	\vec V^{\,\mu}_{\Delta,\ell} =
	\begin{pmatrix}
		(\tilde S_{\rm Fib})_{1\mu}\,\mathcal{F}^{+,\mathrm{sym}}_{\Delta,\ell} \\
		(\tilde S_{\rm Fib})_{2\mu}\,\mathcal{F}^{+,\mathrm{anti}}_{\Delta,\ell} \\
		(\tilde S_{\rm Fib})_{3\mu}\,\mathcal{F}^{-,\mathrm{sym}}_{\Delta,\ell} \\
		(\tilde S_{\rm Fib})_{4\mu}\,\mathcal{F}^{-,\mathrm{sym}}_{\Delta,\ell}
	\end{pmatrix}\,.
\end{equation}
From \eqref{eq:Fib-V-opt}, the vectors for $Z_W^{(2)}$ and $Z_W^{(3)}$ satisfy $\vec V^{\,3}_{\Delta,-\ell} = \vec V^{\,4}_{\Delta,\ell}$. The negative-spin constraints of $Z_W^{(2)}$ are therefore identical to the positive-spin constraints of $Z_W^{(3)}$, and vice versa. In the numerics we simply restrict to non-negative spins in all four sectors, namely $\ell\in\mathbb{Z}_{\ge 0}$ in $Z_1^{(1)}$ and $Z_1^{(2)}$, $\ell\in\mathbb{Z}_{\ge 0}+\frac25$ in $Z_W^{(2)}$, and $\ell\in\mathbb{Z}_{\ge 0}+\frac35$ in $Z_W^{(3)}$. We also keep only derivatives with $m\le n$ (for $m+n$ even in the first row) and $m<n$ (for $m+n$ even in the second row and $m+n$ odd in the third and fourth rows). This gives the exact same bound as keeping all ordered derivative pairs $(m,n)$ and both signs of spin in all four sectors, while avoiding any overcounting. The full unsymmetrized set-up is only needed if one imposes different gaps on $Z_W^{(2)}$ and $Z_W^{(3)}$ for non-parity-invariant theories.

\subsection{Solver parameters and checks}\label{app:solver}
All numerical bounds, partition-function extremizations and spectrum extractions in this paper were obtained with \texttt{SDPB} \cite{Simmons-Duffin:2015qma} and its companion \texttt{spectrum} tool. The Julia scripts used to generate and run the semidefinite programs are publicly available at \url{https://gitlab.com/russofrancesco1995/tboot}, and an alternative \texttt{simpleboot} implementation is available at \url{https://gitlab.com/russofrancesco1995/mod_simpleboot}. Across the no-symmetry, $\mathbb{Z}_2$ and Fibonacci set-ups, we used the same \texttt{SDPB} feasibility parameters, collected in table \ref{tab:sdpb-flags} together with the parameters used for extremization and spectrum extraction. The working precision was increased with the derivative order $\Lambda$. For feasibility scans we used $512$ bits for $\Lambda\le 27$, $768$ bits for $31\le\Lambda\le 47$, $1024$ bits for $\Lambda=51,55$, and $1280$ bits for $59\le\Lambda\le 71$. For extremization and spectrum extraction we used $768$ bits at $\Lambda=23$ and $1024$ bits at $\Lambda=39$ and $55$, increasing to $1536$ bits for the partition-function minimization spectra at $\Lambda=39$ with slightly relaxed tolerances (\texttt{dualityGapThreshold} $= 10^{-40}$, \texttt{primalErrorThreshold} $= 10^{-100}$ and \texttt{dualErrorThreshold} $= 10^{-60}$).

\begin{table}[ht]
	\centering
	\renewcommand{\arraystretch}{1.15}
	\begin{tabular}{lcc}
		\hline\hline
		Parameter & Feasibility & Extremization / spectrum \\
		\hline
		\texttt{maxIterations} & $2000$ & $2000$ \\
		\texttt{dualityGapThreshold} & $10^{-200}$ & $10^{-60}$ \\
		\texttt{primalErrorThreshold} & $10^{-60}$ & $10^{-150}$ \\
		\texttt{dualErrorThreshold} & $10^{-60}$ & $10^{-80}$ \\
		\texttt{initialMatrixScalePrimal} & $10^{60}$ & $10^{20}$ \\
		\texttt{initialMatrixScaleDual} & $10^{60}$ & $10^{20}$ \\
		\texttt{maxComplementarity} & $10^{200}$ & $10^{150}$ \\
		\texttt{detectPrimalFeasibleJump} & \texttt{true} & \texttt{false} \\
		\texttt{detectDualFeasibleJump} & \texttt{true} & \texttt{false} \\
		\texttt{findDualFeasible} & \texttt{true} & \texttt{false} \\
		\hline
		\texttt{threshold} (\texttt{spectrum}) & -- & $10^{-15}$ \\
		\hline\hline
	\end{tabular}
	\caption{\texttt{SDPB} parameters used for the feasibility scans (generic, $\mathbb{Z}_2$ and Fibonacci) and for the partition-function extremization and spectrum-extraction runs. The last row gives the zero-finding threshold passed to the \texttt{spectrum} program.}
	\label{tab:sdpb-flags}
\end{table}

A few comments on our numerical set-up are in order. First, in the feasibility scans we enabled the \texttt{findDualFeasible} flag alongside the primal and dual jump detectors. Without it, we noticed that \texttt{SDPB} could take a very long time to converge on points that were in practice already dual-feasible. After checking directly on sample points that the solver was indeed converging to dual-feasible solutions, we turned on \texttt{findDualFeasible} to terminate as soon as dual feasibility is certified, which significantly sped up the scans. In the extremization and spectrum-extraction runs, instead, both \texttt{findDualFeasible} and the jump detectors are switched off so that \texttt{SDPB} converges to the primal-dual optimum.

Second, we must ensure that the functional remains positive for arbitrarily large dimensions and spins. For each finite spin up to $|\ell|\le\ell_{\max}$, \texttt{SDPB} enforces polynomial positivity on the whole half-line $\Delta\ge\Delta_{\min}(\ell)$, which automatically covers the large-$\Delta$ limit at fixed spin. To control arbitrarily large spins as well, we use two infinite-spin asymptotic positivity conditions in every symmetry sector. One corresponds to the large-spin limit at fixed twist, $|\ell|\to\infty$ with $\tau=\Delta-|\ell|\ge\tau_{\rm gap}$ held fixed, where positivity is enforced as a polynomial in $\tau$. The other corresponds to the combined large-spin and large-dimension limit, $|\ell|,\tau\to\infty$ with the ratio $|\ell|/\tau\ge 0$ held fixed, where positivity is enforced as a polynomial in $|\ell|/\tau$. We also scaled the finite-spin cutoff as $\ell_{\max}\approx 2\Lambda$, ranging from $\ell_{\max}=30$ at $\Lambda=15$ (and $\ell_{\max}=50$ at $\Lambda=23$) up to $\ell_{\max}=150$ at $\Lambda=71$ (with $\ell_{\max}=130$ for Fibonacci at $\Lambda=67,71$). We checked the stability of the numerical bounds under increasing $\ell_{\max}$ for representative values of $\Lambda$, for instance by doubling $\ell_{\max}$ from $60$ to $120$ at $\Lambda=27$, and verified that the bounds are unaffected.

Finally, we benchmarked the spectrum extraction on the $SU(3)_1$ WZW model at $c=2$, which saturates the generic bound at $(\Delta_{\rm gap},\tau_{\rm gap})=(2/3,0)$. Minimizing the partition function $Z(i,-i)$ at $\Lambda=23$ and $\ell_{\max}=50$ with $768$-bit precision gives $Z_{\min}/Z_{\rm vac}=1.3062580$, in agreement with the exact $SU(3)_1$ value to about $3.5\times 10^{-6}$ from below. Running \texttt{spectrum} with threshold $10^{-15}$ reproduces every Virasoro primary of $SU(3)_1$ with $\Delta\le 4$ (except one scalar at $\Delta=4$) and produces no spurious zeros below $\Delta=4.2$. The low-lying spectrum shows very good agreement with the exact theory, with scaling dimensions accurate to about $10^{-5}$ for the lightest operators (for example, the lightest scalar is found at $\Delta\approx 0.666674$ with degeneracy $18.0006$ against the exact $\Delta=2/3$ and degeneracy $18$, and the spin-one current at $\Delta\approx 1.000006$ with degeneracy $16.0010$ against $\Delta=1$ and degeneracy $16$), while degeneracies agree to about $10^{-4}$ for $\Delta<2$ and within $4\%$ up to $\Delta=4$. We also verified that lowering the imposed scalar gap below $2/3$ (checked down to $0.5$) yields the same minimum and extracted spectrum.

\section{Details on extrapolation}\label{app:Extrapol}
In this appendix we give the details of the extrapolation to $\Lambda\to\infty$ of the uniform-gap bound of figure \ref{fig:Generic_tGapvsC}, presented in subsection \ref{subsec:Numerical_implementation}, and we discuss how reliable it is.

For each central charge we computed the bound at $\Lambda=35,39,\dots,71$. At fixed $\Lambda$ the bound is located by bisection in $\tau_{\rm gap}$. The value we quote is the midpoint between the largest allowed and the smallest excluded value, and the error, half their difference, is about $10^{-8}$.

\begin{figure}[htbp]
	\centering
	\includegraphics[width=0.48\textwidth]{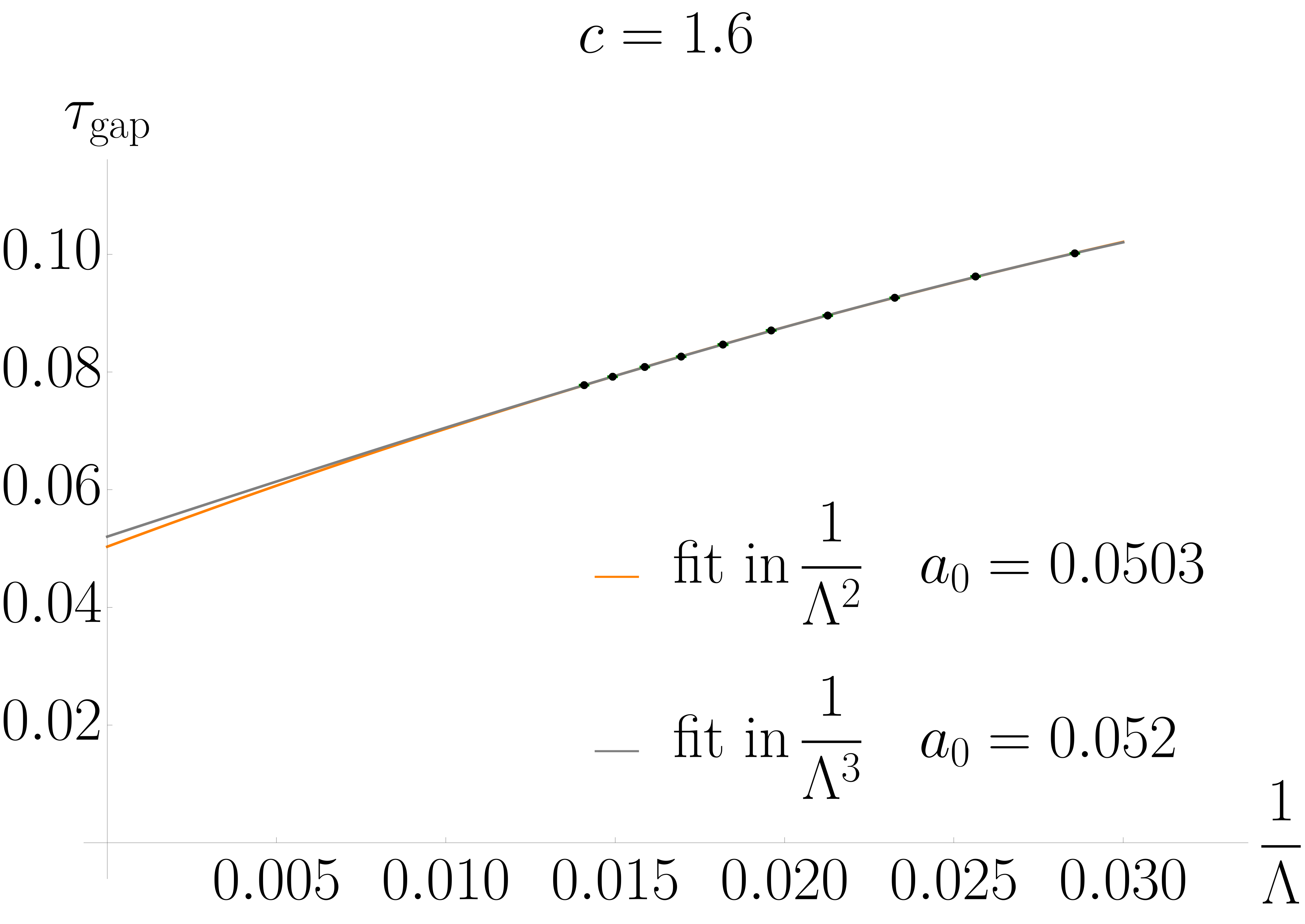}
	\hfill
	\includegraphics[width=0.48\textwidth]{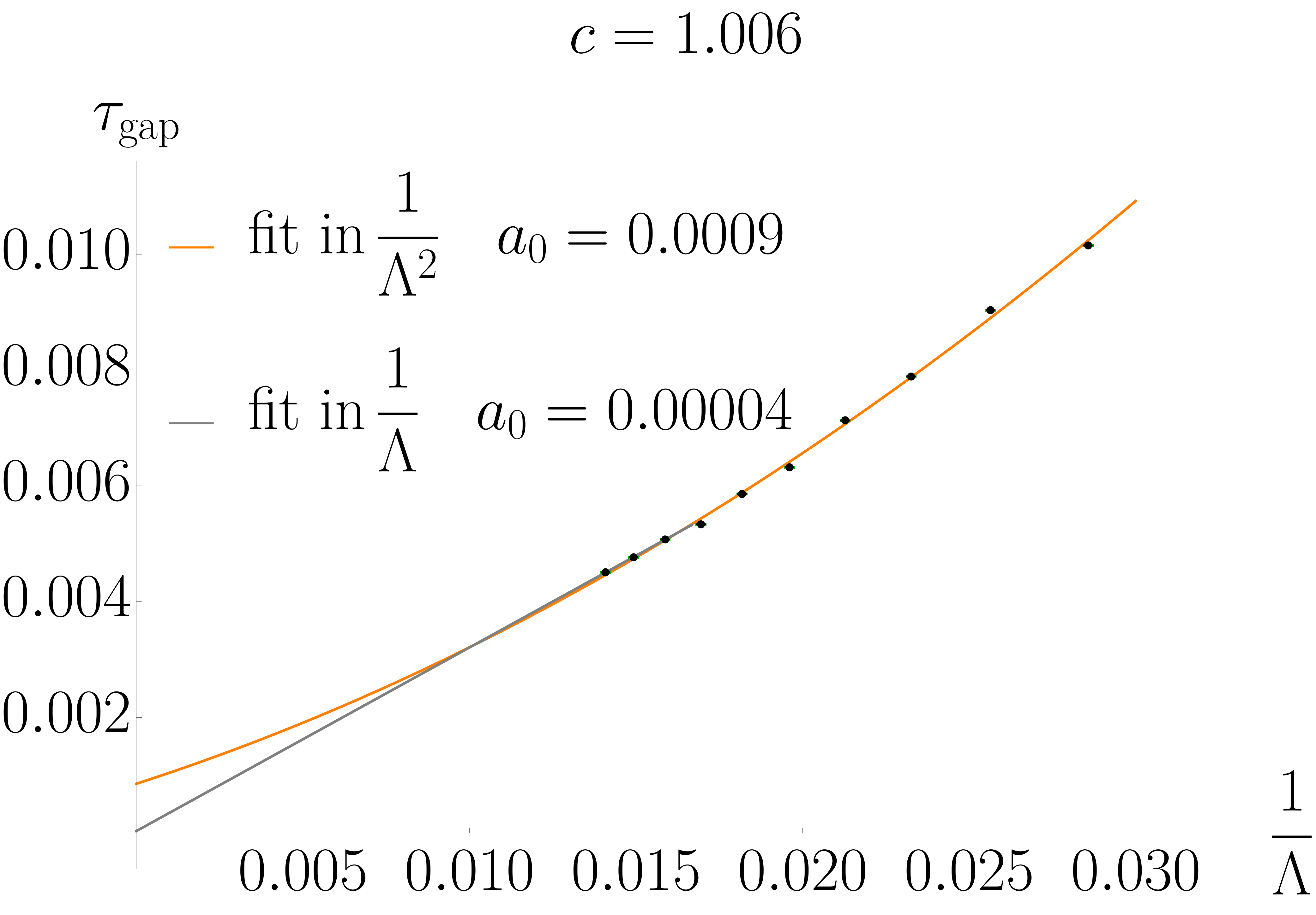}
	\caption{Examples of fits of the form $\tau_{\rm gap}(\Lambda)=a_0+\dots+a_n/\Lambda^n$
		for $c=1.6$ (left) and $c=1.006$ (right). In orange the quadratic fit ($n=2$) used in the
		main text, and in gray an alternative fit also compatible with the data: a cubic fit
		($n=3$) for $c=1.6$, and a linear fit through the three points with the largest
		$\Lambda$, $63\le\Lambda\le71$, for $c=1.006$. The extrapolated values
		$a_0=\tau_{\rm gap}(\Lambda\to\infty)$ are marked at $1/\Lambda=0$.}
	\label{fig:some_extrapol}
\end{figure}

We fit the data with polynomials in $1/\Lambda$,
\begin{equation}
	\tau_{\rm gap}(\Lambda)=a_0+\frac{a_1}{\Lambda}+\dots+\frac{a_n}{\Lambda^n}\,,
\end{equation}
and take $a_0$ as the extrapolated bound. The plots of the main text use $n=2$ and the data for $\Lambda\ge35$. Figure \ref{fig:some_extrapol} shows the data and these fits as functions of $1/\Lambda$ for a central charge above the kink, $c=1.6$, and one below it, $c=1.006$, together with two alternatives that may also describe the data: a cubic fit, $n=3$, for $c=1.6$, and a linear fit through the three points with the largest $\Lambda$, $63\le\Lambda\le71$, for $c=1.006$.

\begin{figure}[htbp]
	\centering
	\begin{subfigure}[t]{0.48\textwidth}
		\centering
		\includegraphics[width=\textwidth]{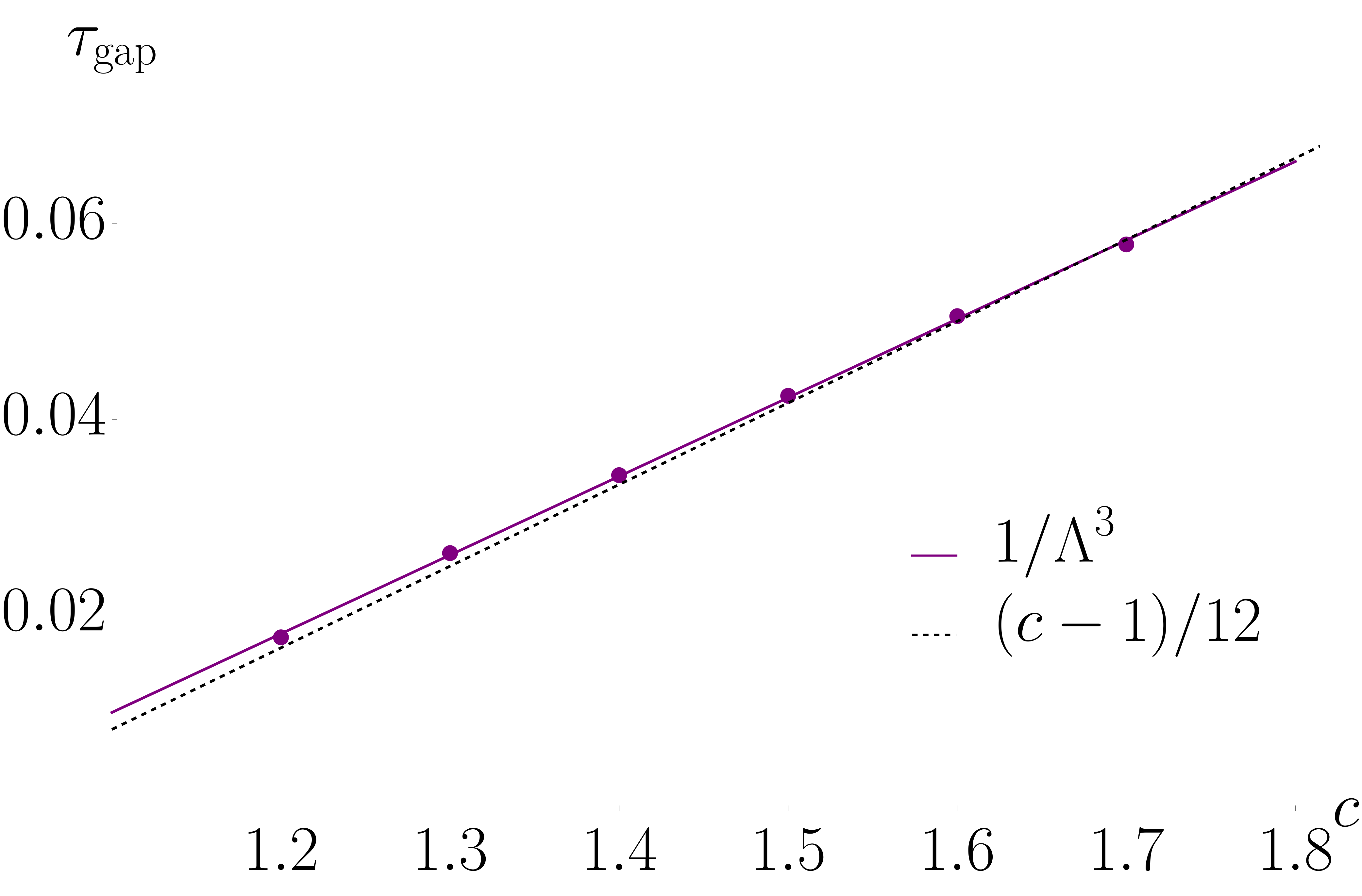}
		\caption{Above the kink, $1.2\le c\le1.7$, cubic fits.}
		\label{fig:ExtrapolationHighc_Cubic}
	\end{subfigure}
	\hfill
	\begin{subfigure}[t]{0.48\textwidth}
		\centering
		\includegraphics[width=\textwidth]{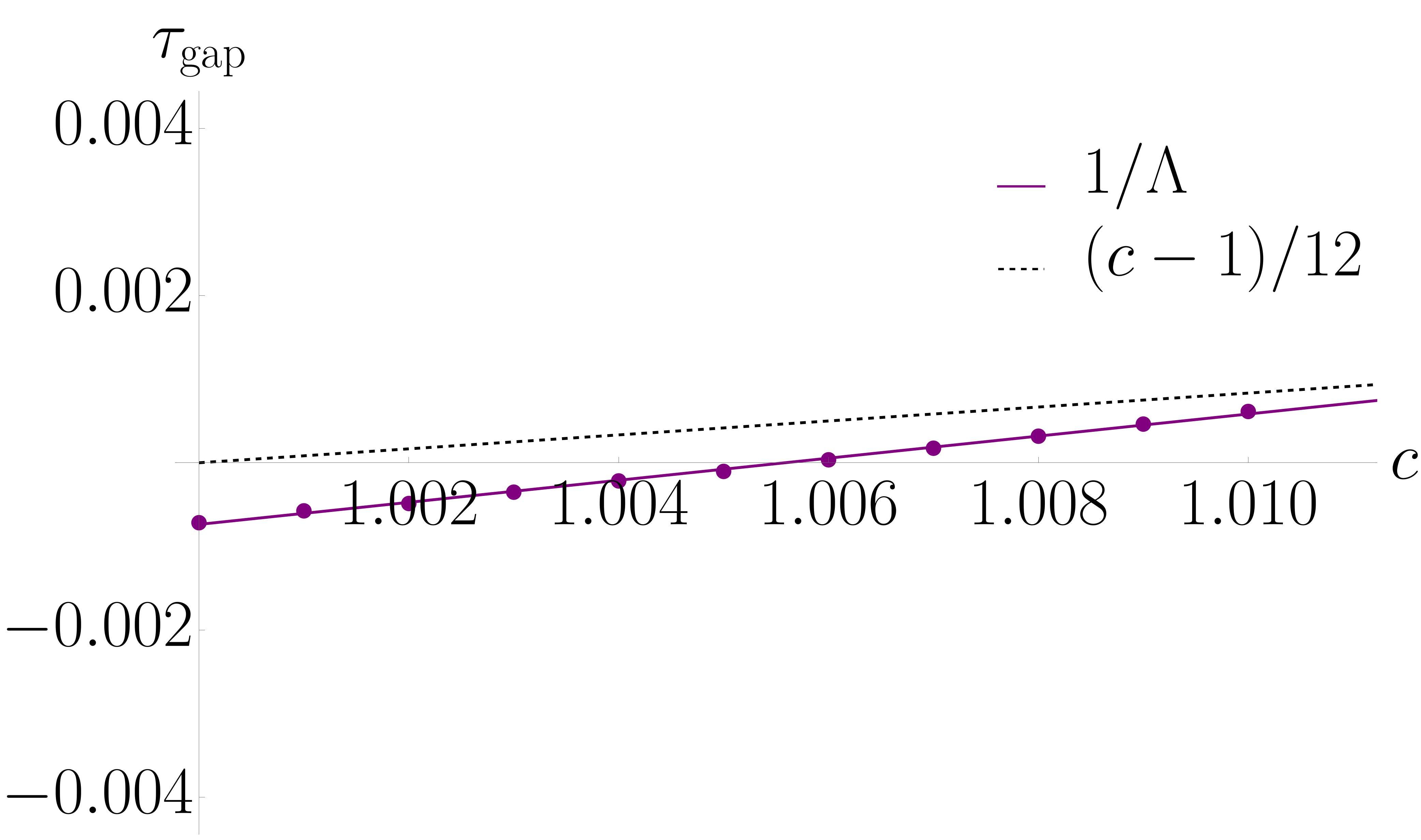}
		\caption{Below the kink, $1\le c\le1.01$, linear fits.}
		\label{fig:ExtrapolationLowc_Linear}
	\end{subfigure}
	\caption{Extrapolation to $\Lambda\to\infty$ of the uniform-gap bound of figure \ref{fig:Generic_tGapvsC} with the alternative fits of figure \ref{fig:some_extrapol}, cubic above the kink (left) and linear below it (right).}
	\label{fig:Extrapolation_alternatives}
\end{figure}

\begin{figure}[htbp]
	\centering
	\includegraphics[width=0.6\textwidth]{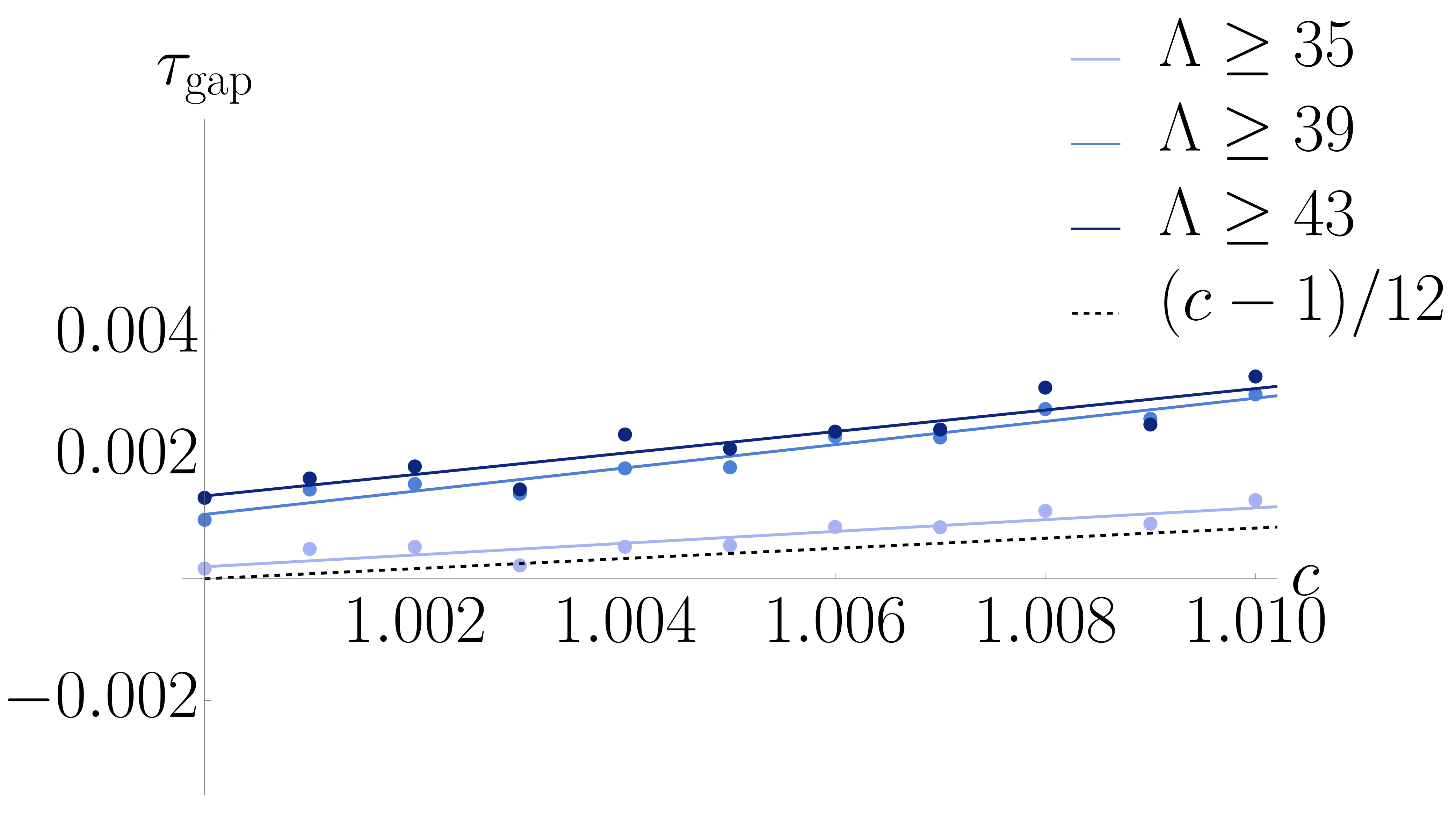}
	\caption{Extrapolation to $\Lambda\to\infty$ of the uniform-gap bound of figure \ref{fig:Generic_tGapvsC} below the kink, $1\le c\le1.01$, using the quadratic fits. Since the points at smallest $\Lambda$ oscillate around the fit (see figure \ref{fig:some_extrapol}), we removed the lower values of $\Lambda$ from the fits and present here the different extrapolations.}
	\label{fig:ExtrapolationLowc_Quadraticdiff}
\end{figure}

Figure \ref{fig:Extrapolation_alternatives} shows the same alternatives for all central charges, and figure \ref{fig:ExtrapolationLowc_Quadraticdiff} shows the quadratic extrapolation below the kink when the points with the smallest $\Lambda$ are progressively removed from the fit.

The comparison shows that the error of the extrapolation cannot be estimated from the quality of a single fit. Above the kink the spread between the quadratic and the cubic fit is a few percent of the extrapolated value, and both lie almost on the line $\frac{c-1}{12}$. Below the kink the situation is less favorable. For example, the data oscillate around the quadratic fit, as can be seen in figure \ref{fig:some_extrapol}, so that the extrapolation depends on which points enter the fit. As a consequence, removing the points with small $\Lambda$ from the quadratic fit moves the extrapolation upward. 

\section{No functional in the presence of a vacuumless solution}\label{app:no-functional}
In this appendix we give the proof of the argument in subsection \ref{subsec:numerics} for a single vacuumless solution. 
A functional with at most $\Lambda$ derivatives that vanishes on at least $\Lambda+1$ scalars, and that is non-negative on the spinning states of condition (ii) there, vanishes identically, and therefore cannot exclude any spectrum. 

In appendix \ref{app:poly} we show that such a functional acts on each state through a polynomial in the weights, so that it is enough to show that this polynomial vanishes. In appendix \ref{app:proof} we prove that it vanishes. We split it into its parts even and odd under $\ell\to-\ell$, use positivity along the large-spin family $\Delta-\frac{c-1}{12}\simeq\kappa\ell^2$ together with the vanishing on the scalars to remove the even part, and positivity on the half-lines to remove the odd one.

\subsection{Derivative functionals}\label{app:poly}
Let $\mathcal{G}^-_{h,\hb}$ be defined as $\mathcal{F}^-_{h,\hb}$ in \eqref{eq:F-def}, but with the non-degenerate expression $q^{h-\frac{c-1}{24}}/\eta(\tau)$ used in place of the character for every $h$. It coincides with $\mathcal{F}^-_{h,\hb}$ whenever $h,\hb>0$, while the vacuum, whose character is $\chi_0=q^{-\frac{c-1}{24}}(1-q)/\eta(\tau)$, is the combination
\begin{equation}\label{eq:vac-nondeg}
	\mathcal{F}^-_{0,0}=\mathcal{G}^-_{0,0}-\mathcal{G}^-_{1,0}-\mathcal{G}^-_{0,1}+\mathcal{G}^-_{1,1}\,.
\end{equation}
A functional of at most $\Lambda$ derivatives acts on it as
\begin{equation}\label{eq:alpha-poly}
	\alpha\left[\mathcal{G}^-_{h,\hb}\right]= 2 \alpha[g] = P_\alpha(h,\hb)\,e^{-2\pi\left(h+\hb-\frac{c-1}{12}\right)}\,,
\end{equation}
where
\begin{equation}
	g(z,\bar z) \colonequals e^{\frac{z+\bar z}{4}}e^{-2\pi\left(h-\frac{c-1}{24}\right)e^{z}-2\pi\left(\hb-\frac{c-1}{24}\right)e^{\bar z}}
\end{equation}
is the first term of $\mathcal{G}^-_{h,\hb}$ appearing in \eqref{eq:F-def} written in terms of $\tau=ie^{z}$, and $P_\alpha$ is a polynomial of degree at most $\Lambda$, for every real $h,\hb$. The factor of two arises because the $S$-transformed term of $\mathcal{G}^-_{h,\hb}$ is $g(-z,-\bar z)$ and $\alpha$ contains only odd derivatives. Note that $g(0,0)$ is the exponential on the right-hand side of \eqref{eq:alpha-poly}.

\subsection{Proof}\label{app:proof}
We begin the proof by splitting $P_\alpha$ into its symmetric and antisymmetric parts under $h\leftrightarrow\hb$,
\begin{equation}\label{eq:SA-def}
	S_\alpha(h,\hb)\colonequals\frac{P_\alpha(h,\hb)+P_\alpha(\hb,h)}{2}\,,\qquad A_\alpha(h,\hb)\colonequals\frac{P_\alpha(h,\hb)-P_\alpha(\hb,h)}{2}\,,
\end{equation}
so that $S_\alpha$ is even and $A_\alpha$ odd under $\ell\to-\ell$. Both are polynomials of degree at most $\Lambda$. On the scalars $A_\alpha(h,h)=0$, so \eqref{eq:fake-crossing} constrains only $S_\alpha$, which must vanish on the diagonal. On the spinning states, positivity of $\alpha$ is imposed at $(h,\hb)$ and $(\hb,h)$ together, and from $P_\alpha(h,\hb)\ge0$ and $P_\alpha(\hb,h)\ge0$ it follows that
\begin{equation}\label{eq:SA-bound}
	|A_\alpha(h,\hb)|=\frac{|P_\alpha(h,\hb)-P_\alpha(\hb,h)|}{2}\le\frac{P_\alpha(h,\hb)+P_\alpha(\hb,h)}{2}=S_\alpha(h,\hb)
\end{equation}
at every spinning state on which positivity is imposed. Our goal is to prove that $S_\alpha=0$, from which $A_\alpha=0$ follows, and this is where positivity on the spinning states enters. For the first step we will need positivity at large spin. For the second step, instead, we will need positivity on finitely many spins. In fact, once $S_\alpha=0$, equation \eqref{eq:SA-bound} gives $A_\alpha=0$ on the allowed spinning states. However, to conclude that $A_\alpha$ vanishes everywhere we need the stronger requirement that these states include the half-lines $\Delta\ge\tau_{\rm gap}+|\ell|$ for more than $\Lambda$ values of $\ell$, since a polynomial of degree at most $\Lambda$ vanishing on them vanishes identically. As discussed in subsection \ref{subsec:numerics}, both requirements hold for the gap assumptions we impose.

The symmetric part $S_\alpha$ originates from the part of $\alpha$ that is symmetric under $z\leftrightarrow\bar z$. In the variables $x=\frac{z+\bar z}{2}$ and $y=\frac{z-\bar z}{2}$, it is a combination of terms $c_{ab}\,\partial_x^a\partial_y^b$ with $b$ even, since it is even under $y\to-y$, and with $a$ odd, since $\alpha$ contains only odd derivatives. In terms of $\Delta$ and $\ell=h-\hb$, the exponent of $g$ reads
\begin{equation}\label{eq:exponent}
	-2\pi\Big(\Delta-\frac{c-1}{12}\Big)e^{x}\cosh y-2\pi\ell\, e^{x}\sinh y=-2\pi\Big(\Delta-\frac{c-1}{12}\Big)\Big(1+x+\frac{y^2}{2}\Big)-2\pi\ell\,y+\ldots\,,
\end{equation}
where the dots denote terms of higher order in $x$ and $y$. Acting with $\partial_x^a\partial_y^b$ on $g$ and setting $x=y=0$ yields $g(0,0)$ times a polynomial in $\Delta-\frac{c-1}{12}$ and $\ell$, each derivative of the exponent contributing one factor.

Let us start by analyzing the positivity of the functional at large spin. One might expect that it is enough to impose positivity on the spinning states that a physical theory must contain at large spin, namely those whose twist approaches $\frac{c-1}{12}$, with $\Delta-|\ell|$ fixed and $|\ell|\to\infty$, but it is not. On such states, for $\ell\to+\infty$, $\hb=\frac{\Delta-\ell}{2}$ stays fixed while $h=\frac{\Delta+\ell}{2}\to\infty$, so that $S_\alpha(h,\hb)=s_\Lambda\,h^{\Lambda}+O(h^{\Lambda-1})$, where $s_\Lambda$ is the coefficient of $h^\Lambda$ in $S_\alpha$. The case $\ell\to-\infty$ is identical with $h\leftrightarrow\hb$. Positivity at large spin and fixed twist thus constrains essentially the single number $s_\Lambda$, whatever the twist, and cannot force $S_\alpha$ to vanish. The opposite regime, large $\Delta$ at fixed spin, does no better: there $S_\alpha$ is dominated by its highest power of $\Delta$, whose coefficient is a polynomial in $\ell$ with only a few free parameters, and positivity constrains only those, whatever the spins on which it is imposed.

To constrain all the coefficients at once we need a family of states along which the leading behavior of $S_\alpha$ involves all of them and depends on a free parameter, so that positivity yields infinitely many conditions. Equation \eqref{eq:exponent} shows what this family must be. A $\partial_x$ acting on the term linear in $x$ gives a factor $\Delta-\frac{c-1}{12}$, a $\partial_y$ acting on the term linear in $y$ a factor $\ell$, and a pair of $\partial_y$ acting on the quadratic term again a factor $\Delta-\frac{c-1}{12}$. When $\Delta-\frac{c-1}{12}\sim\ell^2$ these contributions compete: a pair of $\partial_y$ gives $\ell^2$ in both ways, and so does a single $\partial_x$, so that $\partial_x^a\partial_y^b$ contributes at order $\ell^{2a+b}$. The leading term of $S_\alpha$ thus collects all the coefficients $c_{ab}$ with the same value of $2a+b$, weighted by functions of the ratio $\ell^2/(\Delta-\frac{c-1}{12})$. Large spin at fixed twist and large $\Delta$ at fixed spin are the regimes in which this ratio goes to infinity and to zero respectively, and in each of them one type of derivative dominates, so that only a few coefficients survive at leading order. We therefore consider the family $\Delta-\frac{c-1}{12}=\kappa\ell^2$, with $\kappa>0$ fixed, and let $\ell\to\infty$.

These are not exotic states. Along the family the spin grows like $\sqrt{\Delta}$, and in the regime $\ell\sim\Delta^{1/n}$ with $n>4/3$ the density of Virasoro primaries of a unitary CFT with $c>1$ is given by the Cardy formula \cite{Cardy:1986ie}, with a spin dependence entirely contained in the error term \cite{Pal:2019zzr}. Every unitary CFT with $c>1$ therefore contains, for every $\kappa$ and every large enough $\ell$, spin-$\ell$ primaries with $\Delta-\frac{c-1}{12}$ within an $O(1)$ window around $\kappa\ell^2$, just as it contains large-spin families of bounded twist, and positivity of the functional on them is a legitimate requirement, which holds for our gap assumptions, as discussed in
subsection \ref{subsec:numerics}.

Along the family, derivatives acting on the dots of \eqref{eq:exponent} or on the prefactor $e^{x/2}$ give fewer powers of $\ell$, so at leading order only the three terms displayed in \eqref{eq:exponent} contribute, and their derivatives are Hermite polynomials:
\begin{equation}\label{eq:top}
	\begin{aligned}
		\partial_x^a\partial_y^b\,g\Big|_{x=y=0}&=g(0,0)\Big[\Big(\!-2\pi\Big(\Delta-\frac{c-1}{12}\Big)\Big)^{a}\Big(\pi\Big(\Delta-\frac{c-1}{12}\Big)\Big)^{\frac b2}H_b(\rho)+O(\ell^{2a+b-1})\Big]\,,\\
		\rho&=-\ell\sqrt{\frac{\pi}{\Delta-\frac{c-1}{12}}}=-\sqrt{\frac{\pi}{\kappa}}\,.
	\end{aligned}
\end{equation}
Denoting by $\Lambda'$ the largest value of $2a+b$ among the non-vanishing $c_{ab}$, the symmetric part at large spin is
\begin{equation}\label{eq:large-spin}
	S_\alpha=2\,(\pi\kappa)^{\frac{\Lambda'}{2}}\,\ell^{\Lambda'}\,w(\rho)+O(\ell^{\Lambda'-1})\,,\qquad w(\rho)=\sum_{2a+b=\Lambda'}c_{ab}\,(-2)^a\,H_b(\rho)\,,
\end{equation}
where $w$ is an even polynomial of degree at most $\Lambda' -2$. Positivity of $S_\alpha$ on them requires $w(-\sqrt{\pi/\kappa})\ge0$. Since $\kappa$ is arbitrary and $w$ is even, for all $\rho$ we get
\begin{equation}\label{eq:wpos}
	w(\rho)\ge0\, .
\end{equation}

We now come back to the scalars. By \eqref{eq:fake-crossing}, $S_\alpha(h,h)$ vanishes on the scalars of the vacuumless solution, which are more than $\Lambda$ by assumption, and since it is a polynomial of degree at most $\Lambda$ in $\Delta$ it vanishes identically. In particular, the coefficient of its highest power of $\Delta-\frac{c-1}{12}$ vanishes. At $\ell=0$ the term linear in $y$ of \eqref{eq:exponent} is absent, and the highest power is reached when every $\partial_x$ acts on the term linear in $x$ and the $\partial_y$ act in pairs on the quadratic term, each giving one factor of $\Delta-\frac{c-1}{12}$: this is the first term of \eqref{eq:top} evaluated at $\rho=0$. The terms with $2a+b=\Lambda'$ are the only ones reaching $(\Delta-\frac{c-1}{12})^{\Lambda'/2}$, and their sum is $2\pi^{\Lambda'/2}(\Delta-\frac{c-1}{12})^{\Lambda'/2}\,w(0)$. Hence $w(0)=0$. Together with \eqref{eq:wpos}, this implies $w=0$. To see this, consider the identity
\begin{equation}\label{eq:hermite-int}
	\int_{-\infty}^{\infty}H_b(\rho)\,e^{-\rho^2/2}\,d\rho=\sqrt{2\pi}\,(-1)^{b/2}H_b(0)\, ,
\end{equation}
which holds for even $b$.
Since $a$ is odd, the degrees $b=\Lambda'-2a$ of the Hermite polynomials appearing in $w$ are all congruent modulo four, so the sign $(-1)^{b/2}$ is the same for all of them. Integrating $w$ term by term, this common sign $\varepsilon$ factors out of the sum, and
\begin{equation}\label{eq:fourier}
	\int_{-\infty}^{\infty}w(\rho)\,e^{-\rho^2/2}\,d\rho=\varepsilon\sqrt{2\pi}\,w(0)=0\,.
\end{equation}
The integrand is non-negative by \eqref{eq:wpos}, so it must vanish identically, i.e. $w=0$. Since Hermite polynomials of different degrees are linearly independent, all the $c_{ab}$ with $2a+b=\Lambda'$ vanish. The symmetric part of $\alpha$ then has a smaller maximal value of $2a+b$, and the argument can be repeated until all of its coefficients vanish. Once $S_\alpha=0$, \eqref{eq:SA-bound} and positivity on the half-lines give $A_\alpha=0$, hence $P_\alpha=0$. Consequently, such a functional vanishes on every $\mathcal{G}^-_{h,\hb}$, and is in fact the zero functional, since the polynomials $P_\alpha$ associated with the different derivatives $\partial_z^m\partial_{\bar z}^n$ are linearly independent.

\bibliography{biblio}
\bibliographystyle{utphys}

\end{document}